\pdfoutput=1
\documentclass[a4paper,fleqn]{cas-sc}
\usepackage[T1]{fontenc}
\usepackage[utf8]{inputenc}
\usepackage[numbers,sort&compress]{natbib}
\usepackage{bm}
\usepackage{siunitx}
\usepackage{placeins}
\hypersetup{hypertexnames=false,pdftitle={A pressure-equilibrium-preserving discontinuous Galerkin method with conservative total-energy transport for transcritical real-fluid flows},pdfauthor={Bonan Xu and Chihyung Wen}}
\ExplSyntaxOn
\cs_new_eq:NN \paperOriginalPrintOrcid \printorcid
\RenewDocumentCommand \printorcid {} {\seq_if_empty:NF \g_stm_orcid_seq {\paperOriginalPrintOrcid}}
\ExplSyntaxOff
\newcommand{\pEoS}{p^{\mathrm{EOS}}}
\newcommand{\T}{\mathsf{T}}

\graphicspath{{figures/}}
\begin{document}
\shorttitle{Pressure-equilibrium-preserving DG with conservative energy transport}
\shortauthors{Bonan Xu et al.}
\title[mode=title]{A pressure-equilibrium-preserving discontinuous Galerkin method with conservative total-energy transport for transcritical real-fluid flows}
\author[1]{Bonan Xu}
\author[1]{Chihyung Wen}
\cormark[1]
\ead{chihyung.wen@polyu.edu.hk}
\affiliation[1]{organization={Department of Aeronautical and Aviation Engineering, The Hong Kong Polytechnic University},
  addressline={11 Yuk Choi Road},
  city={Hong Kong SAR},
  country={China}}
\cortext[1]{Corresponding author}
\begin{abstract}
Conservative discretizations of transcritical flows can generate pressure oscillations when they mix states on a curved real-fluid isobar. Extending Klein's finite-volume theorem, we show that two states with parallel, distinct isobar tangents rule out exact pressure equilibrium for locally conservative nodal discontinuous Galerkin (DG) schemes of any polynomial degree that share a finite, consistent two-point face flux and recover nodal pressure from the conserved variables. We develop a DG spectral element method that relaxes this last constraint by advancing pressure and total energy independently. Single-valued fluxes conserve mass, momentum, and total energy over each time step. A node-wise double-flux residual preserves uniform pressure and velocity, and the real-fluid Gr\"uneisen coefficient couples viscous heating and heat conduction to pressure. Within-element redistribution retains the energy integral and leaves a single energy-density offset relative to the carried thermodynamic state in each element. For Peng--Robinson nitrogen the method preserves advected pressure equilibria to round-off, exhibits high-order spatial convergence on smooth profiles, and attains third-order temporal accuracy for the smooth inviscid pressure subsystem. Planar cryogenic jets at a density ratio of 20 sustain shear-layer roll-up over simulations lasting more than thirteen flow-through times.
\end{abstract}
\begin{keywords}
Transcritical flow \sep Pressure equilibrium \sep Double flux \sep Discontinuous Galerkin spectral element method \sep Real-fluid thermodynamics
\end{keywords}
\maketitle
\hypersetup{pdfauthor={Bonan Xu and Chihyung Wen}}
\section{Introduction}\label{sec:intro}

Transcritical flows arise when a fluid at supercritical pressure passes between liquid-like and gas-like states, as during the injection of cryogenic propellants into high-pressure combustion chambers~\cite{chehroudi2012,ma2017}. Above the critical pressure there is no phase boundary, yet the density, heat capacity and speed of sound vary steeply across a narrow temperature interval around the pseudo-boiling point~\cite{banuti2015}. Where liquid-like and gas-like fluids meet, conservative compressible schemes tend to generate spurious pressure oscillations~\cite{ma2017,ching2024}, even in the canonical test of a density interface advected at uniform pressure and velocity.

Low-Mach-number formulations eliminate these oscillations by filtering acoustic waves from the governing equations, rendering the thermodynamic pressure spatially uniform by construction~\cite{battista2014,lapenna2017,ries2017,cavalieri2023}. Because acoustic modes are removed, however, such models are restricted to small Mach numbers and cannot represent compressible wave dynamics. Moreover, the speed of sound passes through a sharp minimum near the pseudo-boiling point, which lowers the flow velocity at which compressibility becomes significant. When the full compressible equations are retained instead, pressure equilibrium must be preserved by the discretization itself.

The root of the oscillations lies in the geometry of the equation of state (EOS). In the $(\rho,\rho e)$ plane of density and volumetric internal energy, an isobar of a calorically perfect gas is a horizontal line, whereas an isobar of a real fluid is curved. Consequently, conservative mass, momentum and total-energy updates that keep pressure constant in a perfect gas generally push discrete states off a curved real-fluid isobar. Klein~\cite{klein2026} proved that this obstruction is fundamental when pressure is evaluated from the conserved variables. Specifically, a consistent, conservative two-point flux preserves pressure equilibrium for arbitrary states only if the tangent lines at every pair of points on an isobar intersect. A pair of parallel, distinct isobar tangents violates this necessary condition. Klein related such pairs to a sign change of the isobar curvature and exhibited one for Peng--Robinson nitrogen at \SI{4}{MPa}. We show that such pairs also occur between 80 and \SI{300}{K}.

Several strategies address this conflict. Pressure-based methods evolve the pressure directly in place of the total energy~\cite{terashima2012,kawai2015,bernades2023}. The double-flux method of Abgrall and Karni~\cite{abgrall2001} evaluates cell-face fluxes using an auxiliary perfect-gas energy with locally frozen thermodynamic coefficients and then overwrites the total energy from the EOS. It has been widely applied to transcritical flows~\cite{ma2017} and extended to discontinuous Galerkin (DG) discretizations~\cite{lv2014,peyvan2022}. Quasi-conservative finite-volume methods from two-phase flow have likewise been adapted to transcritical real fluids~\cite{bai2026}.

For transcritical DG simulations, Ching and Johnson~\cite{ching2024} damp spurious pressure oscillations by combining an $L^2$ projection of primitive variables with over-integration, while Terashima et al.~\cite{terashima2025} design approximately pressure-equilibrium-preserving fluxes for conservative finite-volume schemes. Energy-relaxation methods developed for general pressure laws~\cite{coquel1998,montarnal1999,bongiovanni2003,bongiovanni2004} split the internal energy into a part governed by a simple pressure law and a transported remainder and restore the EOS pressure from the conserved energy after each step.

Specially constructed conservative fluxes preserve pressure equilibrium for compatible states~\cite{degrendele2025,coppola2026,chan2026}. For non-ideal EOS, Chan et al.~\cite{chan2026} study both exact and approximate equilibrium-preserving flux differencing. The tangent-intersection condition restricts the exact conservative construction. For thermally perfect gas mixtures, Ching, Johnson and Kercher~\cite{ching2025,ching2025pep} instead evolve pressure and correct the DG residuals to restore semidiscrete energy conservation.

We develop a high-order DG method that combines pressure-equilibrium preservation with conservative total-energy transport by relaxing the pointwise EOS constraint in the discretization. First, the shared face balance extends Klein's geometric obstruction to locally conservative nodal DG schemes of arbitrary polynomial degree with a finite, consistent two-point face flux and pointwise EOS pressure recovery. The argument uses only the element means and therefore applies across volume discretizations. Second, we advance an independent total-energy equation with a single-valued face flux alongside the pressure equation. At the end of each step, redistribution preserves each element's conserved energy and gives $E_i-E_i^{\rm iso}=d_K$, where $E_i^{\rm iso}$ is the energy reconstructed from the carried density, velocity and pressure. Energy conservation holds through time integration, limiting and redistribution without a correction to the carried pressure. Third, we construct a node-wise double-flux pressure residual in a summation-by-parts DG spectral element method~\cite{fisher2013,gassner2016}. Updating the thermodynamic coefficients at every Runge--Kutta stage retains third-order time accuracy for the smooth inviscid pressure subsystem. The real-fluid Gr\"uneisen coefficient supplies the pressure response to viscous dissipation and heat conduction.

The formulation targets shock-free flow on a single-phase EOS branch, including the strong property variations at supercritical ambient pressure. At subcritical pressures a pure fluid can remain single phase. Equilibrium liquid--vapor coexistence requires the saturation conditions.

The remainder of the paper is organized as follows. Section~\ref{sec:governing} summarizes the governing equations and real-fluid thermodynamics, and Section~\ref{sec:conflict} analyzes the conflict between conservation and pressure equilibrium, including its extension to DG schemes. Section~\ref{sec:method} presents the numerical method, whose conservation, equilibrium and accuracy properties are established in Section~\ref{sec:properties}. Section~\ref{sec:results} reports one- and two-dimensional verification tests culminating in a transcritical nitrogen jet. Section~\ref{sec:discussion} examines the role of the energy defect and the operating regime of the method, and Section~\ref{sec:conclusions} concludes. Thermodynamic derivatives, numerical flux formulas and a linear stability comparison are provided in Appendices~\ref{app:thermo}--\ref{app:stability}, and boundary conditions are detailed in the Supplementary Material.
\section{Governing equations and thermodynamics}\label{sec:governing}

\subsection{Navier--Stokes equations}\label{sec:ns}

We consider shock-free, viscous and heat-conducting transcritical flows of a single-component fluid at a nominal pressure above its critical value. The compressible Navier--Stokes equations for mass, momentum and total energy read
\begin{subequations}\label{eq:ns}
\begin{align}
\frac{\partial\rho}{\partial t}+\nabla\cdot\bm{m} &= 0, \label{eq:ns-mass}\\
\frac{\partial\bm{m}}{\partial t}+\nabla\cdot\left(\bm{m}\otimes\bm{u}+p\,\bm{I}\right) &= \nabla\cdot\bm{\tau}+\bm{f}, \label{eq:ns-mom}\\
\frac{\partial E}{\partial t}+\nabla\cdot\big((E+p)\,\bm{u}\big) &= \nabla\cdot\left(\bm{\tau}\bm{u}-\bm{q}\right)+\bm{f}\cdot\bm{u}, \label{eq:ns-energy}
\end{align}
\end{subequations}
where $\rho$ is the density, $\bm{u}\in\mathbb{R}^d$ the velocity, $\bm{m}=\rho\bm{u}$ the momentum, $p$ the pressure, $\bm{I}$ the identity tensor and $\bm{f}$ a body force per unit volume. The total energy per unit volume is $E=\rho e+\tfrac12\rho|\bm{u}|^2$, with $e$ the specific internal energy. Assuming a Newtonian fluid under Stokes' hypothesis of zero bulk viscosity and Fourier's law of heat conduction, the viscous stress tensor and heat flux take the form
\begin{equation}\label{eq:constitutive}
\bm{\tau}=\mu\left(\nabla\bm{u}+(\nabla\bm{u})^{\T}-\tfrac23(\nabla\cdot\bm{u})\,\bm{I}\right),\qquad
\bm{q}=-\lambda\,\nabla T,
\end{equation}
where $\mu$ is the dynamic viscosity, $\lambda$ the thermal conductivity and $T$ the temperature.

Thermodynamic closure is provided by an equation of state together with correlations for the transport coefficients $\mu(T,\rho)$ and $\lambda(T,\rho)$. Expressing the pressure and temperature in terms of density and specific internal energy,
\begin{equation}\label{eq:closure}
p=\pEoS(\rho,e),\qquad T=T(\rho,e),\qquad e=\frac{E}{\rho}-\frac12|\bm{u}|^2,
\end{equation}
determines both $p$ and $T$ pointwise from the conserved variables $(\rho,\bm{m},E)$.

\subsection{Equation of state and transport properties}\label{sec:eos}

Although the numerical method applies to general single-phase equations of state, we adopt the cubic Peng--Robinson equation of state~\cite{peng1976} throughout this work. Written per unit mass, it reads
\begin{equation}\label{eq:pr}
p=\frac{\rho RT}{1-b\rho}-\frac{a(T)\,\rho^{2}}{1+2b\rho-b^{2}\rho^{2}},
\end{equation}
where $R$ is the specific gas constant. The attraction and covolume parameters follow from the critical temperature $T_c$, critical pressure $p_c$ and acentric factor $\omega$ of the fluid,
\begin{equation}\label{eq:pr-ab}
\begin{aligned}
&a(T)=0.457236\,\frac{R^{2}T_c^{2}}{p_c}\,\alpha(T),\qquad
b=0.077796\,\frac{RT_c}{p_c},\\
&\alpha(T)=\Big[1+\kappa\big(1-\sqrt{T/T_c}\big)\Big]^{2},
\end{aligned}
\end{equation}
with $\kappa=0.37464+1.54226\,\omega-0.26992\,\omega^{2}$. Combining the ideal-gas internal energy $e^{\mathrm{ig}}(T)$ with the departure function implied by Eq.~\eqref{eq:pr} gives the specific internal energy
\begin{equation}\label{eq:pr-e}
e(T,\rho)=e^{\mathrm{ig}}(T)+\frac{a(T)-T\,a'(T)}{2\sqrt{2}\,b}\,\ln\frac{1+(1-\sqrt{2})\,b\rho}{1+(1+\sqrt{2})\,b\rho},
\end{equation}
where $a'=\mathrm{d}a/\mathrm{d}T$ and $e^{\mathrm{ig}}(T)$ is evaluated from the NASA ideal-gas heat-capacity polynomial for nitrogen of McBride et al.~\cite{mcbride1993}. With the isochoric specific heat $c_v=(\partial e/\partial T)_\rho$, the thermodynamic speed of sound is given by
\begin{equation}\label{eq:sound}
c^{2}=\left(\frac{\partial p}{\partial\rho}\right)_{s}
=\left(\frac{\partial p}{\partial\rho}\right)_{T}+\frac{T}{\rho^{2}c_v}\left(\frac{\partial p}{\partial T}\right)_{\rho}^{2}.
\end{equation}

The dynamic viscosity $\mu(T,\rho)$ and thermal conductivity $\lambda(T,\rho)$ are evaluated from the dense-fluid correlations of Chung et al.~\cite{chung1988} using the collision integral of Neufeld et al.~\cite{neufeld1972}. Appendix~\ref{app:thermo} collects the molecular constants of nitrogen, the ideal-gas polynomial coefficients, the closed-form thermodynamic derivatives, the Newton iterations for temperature inversion and the transport formulas.

\subsection{Effective specific-heat ratio, Gr\"uneisen coefficient and pressure equation}\label{sec:pressure-eq}

Two dimensionless thermodynamic coefficients govern how compression and heating change the pressure, namely the effective specific-heat ratio $\gamma^*$ and the Gr\"uneisen coefficient $G$,
\begin{equation}\label{eq:gamma-G}
\gamma^*=\frac{\rho c^{2}}{p},\qquad
G=\left(\frac{\partial p}{\partial(\rho e)}\right)_{\rho}=\frac{1}{\rho c_v}\left(\frac{\partial p}{\partial T}\right)_{\rho}.
\end{equation}
Here $\gamma^*$ measures the isentropic bulk modulus $\rho c^2$ relative to the pressure, whereas $G$ measures the pressure rise produced by adding internal energy at constant density. For a calorically perfect gas, $p=(\gamma-1)\rho e$ yields $\gamma^*=\gamma$ and $G=\gamma-1$, locking the two coefficients together. In a real fluid they vary independently, and in liquid-like nitrogen at \SI{100}{K} and \SI{4}{MPa} the ratio $(\gamma^*-1)/G$ reaches 44.1 (Fig.~\ref{fig:properties}(d)).

To obtain the continuous pressure evolution equation, let $D/Dt=\partial_t+\bm{u}\cdot\nabla$ denote the material derivative and $\Phi=\bm{\tau}:\nabla\bm{u}$ the viscous dissipation rate. Subtracting the kinetic-energy equation implied by Eqs.~\eqref{eq:ns-mass} and~\eqref{eq:ns-mom} from Eq.~\eqref{eq:ns-energy} yields the volumetric internal-energy balance
\begin{equation}\label{eq:internal-energy}
\frac{D(\rho e)}{Dt}=-(\rho e+p)\,\nabla\cdot\bm{u}+\Phi-\nabla\cdot\bm{q}.
\end{equation}
Along an isentrope, $\mathrm{d}(\rho e)=(\rho e+p)\,\mathrm{d}\rho/\rho$, which implies the identity $c^2=(\partial p/\partial\rho)_{\rho e}+G\,(\rho e+p)/\rho$. Differentiating $p(\rho,\rho e)$ along particle paths and substituting this identity together with Eqs.~\eqref{eq:ns-mass} and~\eqref{eq:internal-energy} gives
\begin{equation}\label{eq:pressure}
\frac{Dp}{Dt}=-\rho c^{2}\,\nabla\cdot\bm{u}+G\,(\Phi-\nabla\cdot\bm{q})
=-\gamma^{*}p\,\nabla\cdot\bm{u}+G\,(\Phi-\nabla\cdot\bm{q}).
\end{equation}
An equivalent form appears in Bernades et al.~\cite{bernades2023}, where the dissipative source terms carry the prefactor $\beta_v/(\rho c_v\beta_T)$ formed from the volume expansivity $\beta_v$ and the isothermal compressibility $\beta_T$. Because $(\partial p/\partial T)_\rho=\beta_v/\beta_T$, that prefactor is identically $G$. Viscous dissipation and heat conduction therefore drive pressure changes through $G$ rather than through $\gamma^*-1$, a distinction that proves essential in dense transcritical states.

Wherever $(\partial p/\partial e)_\rho=\rho G\ne0$, the EOS locally determines $e$ from $(\rho,p)$, so for smooth solutions on that thermodynamic branch the system~\eqref{eq:ns-mass}, \eqref{eq:ns-mom} and~\eqref{eq:pressure} is equivalent to the conservation laws~\eqref{eq:ns}. Equation~\eqref{eq:pressure} is nonconservative. A discretization that evolves pressure alone requires an additional construction to enforce discrete total-energy conservation or the conservative jump conditions at shocks.

\subsection{Properties of nitrogen}\label{sec:states}

\begin{figure}[pos=htbp]
\centering
\includegraphics[width=\textwidth]{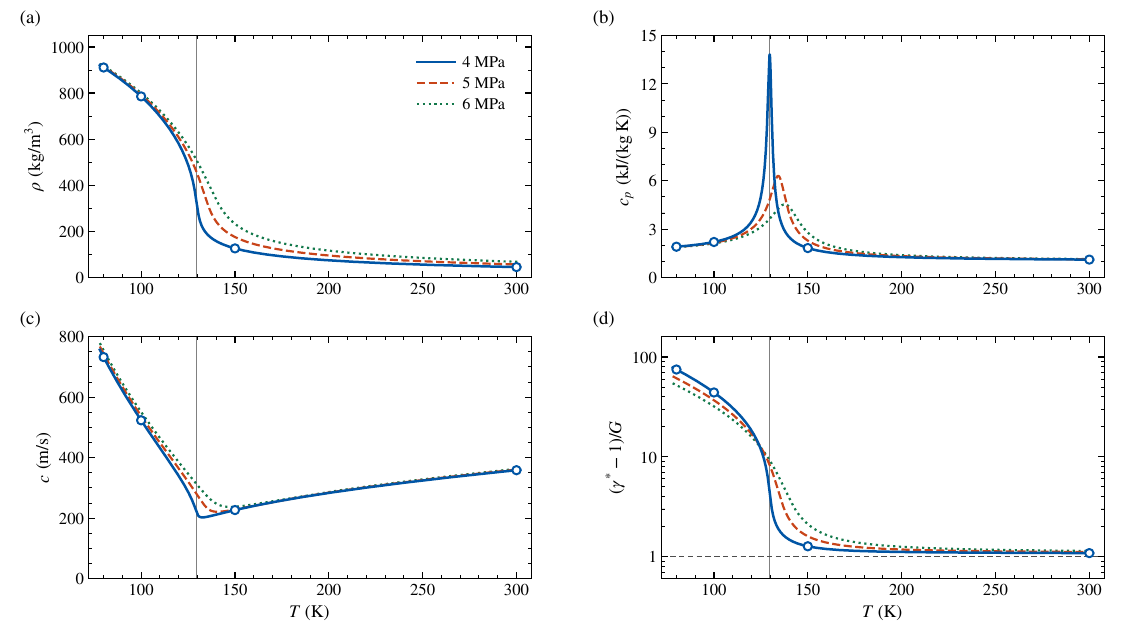}
\caption{Properties of nitrogen along the isobars at 4, 5 and \SI{6}{MPa}, computed with the Peng--Robinson equation of state. (a) Density, (b) isobaric specific heat, (c) speed of sound and (d) ratio of $\gamma^*-1$ to the Gr\"uneisen coefficient $G$. The gray vertical line marks the pseudo-boiling temperature at $p_0=\SI{4}{MPa}$, and the circles mark the reference states of Table~\ref{tab:states}.}
\label{fig:properties}
\end{figure}

The working fluid in all numerical tests is nitrogen, with critical temperature $T_c=\SI{126.19}{K}$, critical pressure $p_c=\SI{3.3958}{MPa}$ and acentric factor $\omega=0.0372$. At the nominal operating pressure $p_0=\SI{4}{MPa}$, the critical pressure corresponds to $p_c=0.849\,p_0$. Figure~\ref{fig:properties} displays key thermodynamic properties along the 4, 5 and \SI{6}{MPa} isobars, and Table~\ref{tab:states} lists four representative states spanning the liquid-like to gas-like transition at $p_0$.

\begin{table}[pos=htbp]
\caption{Reference states of nitrogen at $p_0=\SI{4}{MPa}$, computed with the Peng--Robinson equation of state.}
\label{tab:states}
\centering
\begin{tabular}{S[table-format=3.0] S[table-format=3.1] S[table-format=3.0] S[table-format=3.2] S[table-format=1.3]}
\toprule
{$T$ (K)} & {$\rho$ (\si{kg/m^3})} & {$c$ (\si{m/s})} & {$\gamma^*$} & {$G$} \\
\midrule
 80 & 910.9 & 732 & 122    & 1.617 \\
100 & 785.5 & 524 &  53.8  & 1.197 \\
150 & 126.4 & 227 &   1.63 & 0.495 \\
300 &  45.5 & 359 &   1.46 & 0.426 \\
\bottomrule
\end{tabular}
\end{table}

At $p_0=\SI{4}{MPa}$, the isobaric specific heat peaks at the pseudo-boiling temperature of \SI{129.7}{K} (Fig.~\ref{fig:properties}(b)). Across this temperature, nitrogen transitions rapidly from a dense liquid-like fluid to a light gas-like fluid, and the property gradients steepen markedly as the pressure approaches $p_c$. At $p_0=\SI{4}{MPa}$, the density drops by \SI{103}{kg/m^3} over the narrow interval from \SI{128}{K} to \SI{130}{K} alone (Fig.~\ref{fig:properties}(a)), meaning that a temperature field that looks well resolved on a given mesh can still conceal an under-resolved density front. Just above this transition, the speed of sound passes through a sharp minimum at \SI{132.7}{K} (Fig.~\ref{fig:properties}(c)). Meanwhile, the ratio $(\gamma^*-1)/G$ remains near unity on the gas-like side, as in a perfect gas, but rises by nearly two orders of magnitude on the liquid-like side (Fig.~\ref{fig:properties}(d)). In what follows, any layer across which the temperature crosses the pseudo-boiling point is termed an interface, although above $p_c$ it is a continuous single-phase gradient rather than a phase boundary.
\section{The conflict between conservation and pressure equilibrium}\label{sec:conflict}

This section establishes two results that motivate the numerical method developed below. First, when nodal pressures are evaluated from the conserved variables through the EOS, no locally conservative nodal DG scheme with a finite, consistent two-point face flux can preserve pressure equilibrium for every admissible jump on a domain containing two states with parallel, distinct tangents on the same regular isobar. Second, for the nitrogen states considered here, conservative averaging can give negative EOS pressures and loss of hyperbolicity. Holding the mixed state on the isobar gives a volumetric energy offset relative to the conservative average.

In the absence of heat conduction and body forces, any density profile advected at uniform pressure $p_0$ and uniform velocity $\bm{u}_0$ is an exact solution of Eqs.~\eqref{eq:ns}, because velocity gradients and hence viscous stresses vanish identically. We call a scheme pressure-equilibrium preserving if uniform pressure and velocity remain uniform to round-off error for every admissible density profile. Standard conservative schemes satisfy this property for a calorically perfect gas, but lose it in multicomponent mixtures~\cite{abgrall1996} and real fluids~\cite{ma2017}, generating spurious pressure oscillations across advected interfaces.

\subsection{Klein's theorem}\label{sec:klein}

Klein~\cite{klein2026} analyzed conservative semi-discretizations of the one-dimensional Euler equations that evolve one state per cell with a consistent two-point numerical flux and recover the pressure from $(\rho,m,E)$ through the EOS. Across a density jump between two states sharing a common pressure and a nonzero velocity, conservation requires both adjacent cells to use the same face flux, which defines a single flux point in the $(\rho,\rho e)$ plane. In each cell, the initial time derivative of $(\rho,\rho e)$ points along the line connecting the cell state to this shared flux point. Keeping the pressure stationary in both cells therefore requires the flux point to lie simultaneously on the isobar tangents of both states.

From this geometry, Klein proved that a consistent conservative two-point flux satisfying the algebraic pressure-equilibrium condition exists if and only if the tangent lines intersect for every pair of states along each regular isobar in the state domain. Tangent intersection is consequently a necessary condition for any such semi-discretization to preserve pressure equilibrium. Even a single pair of states with parallel, distinct tangents rules out exact pressure equilibrium on any domain containing that pair. Moreover, when two tangents are nearly parallel, their intersection moves far from the two states, producing large unphysical flux excursions~\cite{klein2026}.

\subsection{Extension to discontinuous Galerkin schemes}\label{sec:klein-dg}

Klein's analysis applies to finite-volume schemes with one state per cell and notes split-form discretizations as a natural high-order extension. Although a nodal DG element carries multiple degrees of freedom and permits general split-form volume terms, local conservation alone ties the element mean to the shared face flux and imposes the same geometric obstruction at any polynomial degree.

Consider a locally conservative nodal DG semi-discretization of the one-dimensional Euler equations on a fixed mesh. Neighboring elements share a finite, consistent two-point face flux $\hat{\bm{F}}$, and each node evaluates its pressure from its conserved variables through the EOS. Let $\bm{U}_{k,j}=(\rho,m,E)_{k,j}$ denote node $j$ of element $k$, of width $h_k$. With normalized quadrature weights satisfying $\sum_jW_j=1$, summing the nodal updates over element $k$ yields the element conservation balance
\begin{equation}\label{eq:dg-mean}
h_k\sum_jW_j\frac{\mathrm{d}\bm{U}_{k,j}}{\mathrm{d}t}+\hat{\bm{F}}\big(\bm{U}_k^{\rm R},\bm{U}_{k+1}^{\rm L}\big)-\hat{\bm{F}}\big(\bm{U}_{k-1}^{\rm R},\bm{U}_k^{\rm L}\big)=0,
\end{equation}
where $\bm{U}_k^{\rm L}$ and $\bm{U}_k^{\rm R}$ are the left and right boundary traces of the element solution. Now initialize a jump at the face between elements $k$ and $k+1$, setting all elements up to $k$ to a constant state $A$ and all elements from $k+1$ onward to a constant state $B$, both at pressure $P$ and velocity $V\ne0$. Because constant element data produce constant traces, consistency reduces the outer face fluxes of elements $k$ and $k+1$ to the physical fluxes $\bm{F}(A)$ and $\bm{F}(B)$, while both elements share $\hat{\bm{F}}(A,B)$ at the jump face.

To project this balance onto the $(\rho,\rho e)$ plane at velocity $V$, introduce the linear map
\begin{equation}\label{eq:projection}
\Pi_V(\bm{U})=\big(\rho,\;E-Vm+\tfrac12V^2\rho\big).
\end{equation}
At any state with velocity $V$, this map returns $\Pi_V(\bm{U})=\bm{z}=(\rho,\rho e)$. Differentiating $\rho e=E-m^2/(2\rho)$ at velocity $V$ likewise gives $\mathrm{d}(\rho e)=\mathrm{d}E-V\,\mathrm{d}m+\tfrac12V^2\,\mathrm{d}\rho$, so $\Pi_V\dot{\bm{U}}=\dot{\bm{z}}$ for every nodal time derivative. Furthermore, the Euler flux at pressure $P$ and velocity $V$ is $\bm{F}(\bm{U})=V\bm{U}+(0,P,VP)$, which satisfies $\Pi_V(\bm{F}(\bm{U}))=V\bm{z}$. Applying $\Pi_V$ to Eq.~\eqref{eq:dg-mean} in elements $k$ and $k+1$ at $t=0$ therefore gives
\begin{equation}\label{eq:dg-means-AB}
\begin{aligned}
h_k\sum_jW_j\frac{\mathrm{d}\bm{z}_{k,j}}{\mathrm{d}t}&=-V\big(\bm{z}_{AB}-\bm{z}_A\big),\\
h_{k+1}\sum_jW_j\frac{\mathrm{d}\bm{z}_{k+1,j}}{\mathrm{d}t}&=-V\big(\bm{z}_B-\bm{z}_{AB}\big),
\end{aligned}
\end{equation}
where $\bm{z}_A$ and $\bm{z}_B$ are the two initial states in the $(\rho,\rho e)$ plane and $\bm{z}_{AB}=\Pi_V(\hat{\bm{F}}(A,B))/V$ is the single point determined by the shared face flux.

Assume that the EOS pressure $p(\bm{z})$ is continuously differentiable near $\bm{z}_A$ and $\bm{z}_B$ with a nonzero gradient at both points. At $t=0$, all nodes of element $k$ sit at $\bm{z}_A$, so the chain rule gives $\dot p_{k,j}=\nabla_{\bm{z}}p(\bm{z}_A)\cdot\dot{\bm{z}}_{k,j}$ at every node. If $\dot p_{k,j}=0$ holds at all nodes of element $k$, then $\nabla_{\bm{z}}p(\bm{z}_A)$ is orthogonal to their weighted sum in Eq.~\eqref{eq:dg-means-AB}. Repeating the argument in element $k+1$ yields
\begin{equation*}
\nabla_{\bm{z}}p(\bm{z}_\alpha)\cdot(\bm{z}_{AB}-\bm{z}_\alpha)=0,\qquad \alpha\in\{A,B\}.
\end{equation*}
Hence $\bm{z}_{AB}$ must lie on the isobar tangent lines at both $\bm{z}_A$ and $\bm{z}_B$. Whenever those two tangents are parallel and distinct, no finite flux can satisfy both orthogonality relations, and at least one node in the two adjacent elements must have $\dot p\ne0$ at $t=0$. Because the argument uses only the element balance~\eqref{eq:dg-mean}, the obstruction holds at any polynomial degree and for any volume discretization, including conservative split forms. Where the tangents do intersect, this condition remains necessary, while full nodal preservation of pressure and velocity additionally depends on the volume terms and face flux.

The same conclusion carries over to a straight-sided two-dimensional mesh when the initial jump lies along a straight line of element faces with unit normal $\bm{n}$ pointing from $A$ to $B$ and normal velocity $V_n=\bm{V}\cdot\bm{n}\ne0$. Defining
\begin{equation*}
\Pi_{\bm{V}}(\bm{U})=\big(\rho,\;E-\bm{V}\cdot\bm{m}+\tfrac12\rho|\bm{V}|^2\big)
\end{equation*}
gives $\Pi_{\bm{V}}(\bm{F}_{\bm{n}}(\bm{U}))=V_n\bm{z}$ for the normal Euler flux $\bm{F}_{\bm{n}}$ at either state. Because a constant physical flux integrates to zero around any closed element boundary, subtracting the interior physical flux from the element balance leaves only the flux jump across the interface faces, and both isobar tangents must again contain $\bm{z}_{AB}=\Pi_{\bm{V}}(\hat{\bm{F}}_{\bm{n}}(A,B))/V_n$.

\subsection{Inflection points of the isobars of nitrogen}\label{sec:isobar}

\begin{figure}[pos=htbp]
\centering
\includegraphics[width=\textwidth]{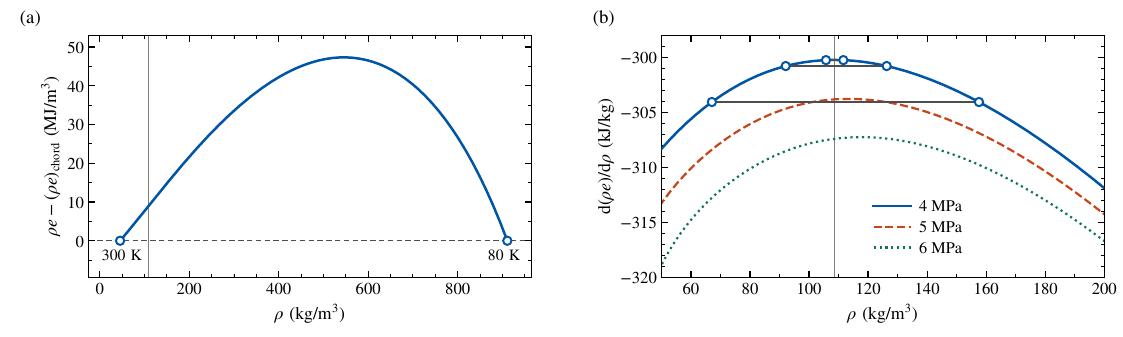}
\caption{Nitrogen isobars in the $(\rho,\rho e)$ plane. (a) Energy per unit volume on the \SI{4}{MPa} isobar minus that on the chord joining the 80 and \SI{300}{K} states. (b) Isobar slopes at 4, 5 and \SI{6}{MPa}. Each maximum marks an inflection point. The gray vertical lines mark the \SI{4}{MPa} inflection point, and the horizontal segments join the equal-slope pairs in Table~\ref{tab:pairs}.}
\label{fig:isobar}
\end{figure}

Klein~\cite{klein2026} showed that an isobar carries parallel, distinct tangents exactly when its curvature in the $(\rho,\rho e)$ plane changes sign. For Peng--Robinson nitrogen at \SI{4}{MPa}, Klein reported one such pair that joins a gas-like state at \SI{699.7}{K} to a liquid-like state at \SI{129.4}{K}. We locate the inflection points and the pairs that fall inside the 80--\SI{300}{K} range. Every Peng--Robinson isobar examined for nitrogen between 3.5 and \SI{10}{MPa} exhibits an inflection point, seen as a local maximum of the slope $\mathrm{d}(\rho e)/\mathrm{d}\rho$ in Fig.~\ref{fig:isobar}(b). On the \SI{4}{MPa} isobar, this maximum occurs at \SI{160.1}{K} ($\rho=\SI{108.7}{kg/m^3}$), on the gas-like side of the pseudo-boiling region. Any slope slightly below this peak is attained at two densities on opposite sides of the inflection point. Because $\mathrm{d}(\rho e)/\mathrm{d}\rho$ is strictly larger between those two densities than at either endpoint, the secant connecting the two states is steeper than their common tangent slope, ensuring that the two parallel tangent lines are distinct. Table~\ref{tab:pairs} lists three representative equal-slope pairs on the \SI{4}{MPa} isobar within the 80--\SI{300}{K} range, together with the nonzero separation of their intercepts on the $\rho e$ axis. On any state domain containing one of these pairs, the necessary condition for a finite, consistent two-point flux fails.

\begin{table}[pos=htbp]
\caption{Pairs of nitrogen states with parallel tangents on the \SI{4}{MPa} isobar. The last column gives the absolute difference between their intercepts on the $\rho e$ axis.}
\label{tab:pairs}
\centering
\begin{tabular}{ccc}
\toprule
State 1, $\rho$ (\si{kg/m^3}) & State 2, $\rho$ (\si{kg/m^3}) & Intercept difference (\si{MJ/m^3}) \\
\midrule
111.6 (\SI{158.1}{K}) & 105.7 (\SI{162.2}{K}) & $6.5\times10^{-5}$ \\
126.3 (\SI{150.1}{K}) & \phantom{0}92.1 (\SI{174.8}{K}) & 0.013 \\
157.5 (\SI{140.1}{K}) & \phantom{0}67.1 (\SI{216.5}{K}) & 0.23 \\
\bottomrule
\end{tabular}
\end{table}

\subsection{Two numerical mixing paths}\label{sec:mixing}

Across an under-resolved interface, numerical fluxes mix neighboring states within a cell or element, leaving two ways to close the thermodynamic state of the mixture. On the conservative path, the mixture retains its conservatively averaged internal energy and recovers its pressure from the EOS. On the pressure-equilibrium path, it instead retains the ambient pressure and evaluates its internal energy from the EOS.

To compare the two paths quantitatively, consider a liquid-like state $\ell$ and a gas-like state $g$ at equal pressure $p_0$ and equal velocity. Mixing a volume fraction $\phi\in[0,1]$ of state $\ell$ with $1-\phi$ of state $g$ places the conservatively averaged density and volumetric internal energy on the chord
\begin{equation}\label{eq:chord}
\big(\rho_{\rm mix},(\rho e)_{\rm mix}\big)=\phi\,\big(\rho_\ell,(\rho e)_\ell\big)+(1-\phi)\,\big(\rho_g,(\rho e)_g\big).
\end{equation}
Along the conservative path, the specific internal energy $e_{\rm mix}=(\rho e)_{\rm mix}/\rho_{\rm mix}$ determines the temperature $T_e=T(\rho_{\rm mix},e_{\rm mix})$ and pressure $\pEoS(\rho_{\rm mix},e_{\rm mix})$. Along the pressure-equilibrium path, keeping $\rho_{\rm mix}$ at the ambient pressure $p_0$ fixes $T_p=T(\rho_{\rm mix},p_0)$ and leaves a volumetric internal-energy difference relative to the chord,
\begin{equation}\label{eq:mix-defect}
\delta E_{\rm mix}=(\rho e)_{\rm mix}-\rho_{\rm mix}\,e\big(T_p,\rho_{\rm mix}\big).
\end{equation}
For a calorically perfect gas, the straight isobar $\rho e=p_0/(\gamma-1)$ coincides with the chord, so both paths give the same state and $\delta E_{\rm mix}=0$. For supercritical nitrogen, by contrast, the \SI{4}{MPa} isobar arches well above the chord joining the 80 and \SI{300}{K} states (Fig.~\ref{fig:isobar}(a), whose ordinate equals $-\delta E_{\rm mix}$). Both paths represent cell-level numerical averaging rather than physical molecular mixing, since constant-pressure thermal equilibration changes the total volume whereas Eq.~\eqref{eq:chord} averages volume fractions directly.

\begin{figure}[pos=htbp]
\centering
\includegraphics[width=\textwidth]{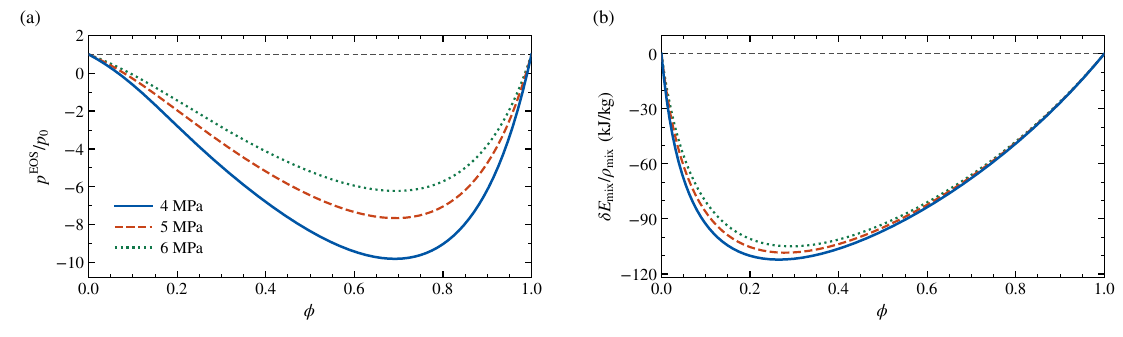}
\caption{Two-state volume averages of nitrogen at 80 and \SI{300}{K} on the isobars $p_0=4$, 5 and \SI{6}{MPa}, as a function of the volume fraction $\phi$ of the \SI{80}{K} fluid. (a) EOS pressure on the conservative path divided by $p_0$. (b) Specific energy mismatch $\delta E_{\rm mix}/\rho_{\rm mix}$ on the pressure-equilibrium path. The dashed lines mark pressure equilibrium in (a) and zero energy mismatch in (b).}
\label{fig:mixing}
\end{figure}

Figure~\ref{fig:mixing} contrasts the two paths across $\phi\in[0,1]$ for the 80 and \SI{300}{K} nitrogen states at $p_0=4$, 5 and \SI{6}{MPa}. On the conservative path (Fig.~\ref{fig:mixing}(a)), the EOS pressure at \SI{4}{MPa} turns negative between $\phi\simeq0.067$ and $0.990$ and plunges to $-9.8\,p_0$. On this chord the isothermal pressure derivative $(\partial p/\partial\rho)_T$ is negative for $0.0508\lesssim\phi\lesssim0.8488$, indicating mechanical instability of the homogeneous state. The adiabatic sound-speed square in Eq.~\eqref{eq:sound} becomes negative over the narrower range $0.0649\lesssim\phi\lesssim0.7509$, where the single-phase Euler equations lose hyperbolicity. On the pressure-equilibrium path (Fig.~\ref{fig:mixing}(b)), keeping the mixture at $p_0$ preserves positive sound speeds throughout, at the cost of a negative specific energy difference $\delta E_{\rm mix}/\rho_{\rm mix}$. At \SI{4}{MPa}, this difference reaches about \SI{-112}{kJ/kg}, roughly one-third of the specific internal-energy difference between the two pure states.

When a smooth density profile is progressively resolved by the mesh, neighboring states on the isobar approach one another and the separation $\Delta\rho=\rho_\ell-\rho_g$ shrinks. Provided $\mathrm{d}^2(\rho e)/\mathrm{d}\rho^2$ is bounded along the isobar and the EOS is smooth, both the chord deviation $\delta E_{\rm mix}$ and the conservative pressure error scale as $O((\Delta\rho)^2)$. To maintain exact pressure equilibrium and hyperbolicity across under-resolved interfaces while retaining this high-order consistency on resolved profiles, the method introduced next advances the pressure and the total energy as separate variables.
\section{Numerical method}\label{sec:method}

\subsection{Pressure evolution and conservative energy transport}\label{sec:outline}

Section~\ref{sec:conflict} showed that when nodal pressures are computed from the conserved variables through the EOS, a shared finite, consistent two-point flux cannot preserve pressure equilibrium for a pair of nitrogen states with parallel, distinct isobar tangents in a locally conservative nodal DG scheme. To overcome this obstruction in shock-free transcritical flows, we decouple pressure equilibrium from energy conservation at the discrete level by advancing the carried pressure $p$ alongside the density $\rho$, momentum $\bm{m}=\rho\bm{u}$ and total energy $E$ at each DG node according to
\begin{subequations}\label{eq:system}
\begin{align}
\frac{\partial\rho}{\partial t}+\nabla\cdot\bm{m}&=0,\label{eq:system-mass}\\
\frac{\partial\bm{m}}{\partial t}+\nabla\cdot\left(\bm{m}\otimes\bm{u}+p\,\bm{I}\right)&=\nabla\cdot\bm{\tau}+\bm{f},\label{eq:system-mom}\\
\frac{\partial p}{\partial t}+\bm{u}\cdot\nabla p+\rho c^2\,\nabla\cdot\bm{u}&=G\,(\Phi-\nabla\cdot\bm{q}),\label{eq:system-p}\\
\frac{\partial E}{\partial t}+\nabla\cdot\big((E+p)\,\bm{u}\big)&=\nabla\cdot\left(\bm{\tau}\bm{u}-\bm{q}\right)+\bm{f}\cdot\bm{u}.\label{eq:system-E}
\end{align}
\end{subequations}
For a smooth solution on an invertible single-phase EOS branch, write $e_p=e(T(\rho,p),\rho)$ for the specific internal energy implied by the carried pressure. With $G\ne0$, the chain rule used in Section~\ref{sec:pressure-eq} gives $\rho\,De_p/Dt=-p\,\nabla\cdot\bm{u}+\Phi-\nabla\cdot\bm{q}$ from Eq.~\eqref{eq:system-p}. Subtracting the kinetic-energy balance from Eq.~\eqref{eq:system-E} gives the same specific-energy equation for $e=E/\rho-\tfrac12|\bm u|^2$, with the same stresses and heat flux. Define the volumetric offset $\mathcal D=\rho(e-e_p)$. Subtraction and continuity give
\begin{equation}\label{eq:continuous-offset}
\partial_t\mathcal D+\nabla\cdot(\mathcal D\bm u)=0,\qquad
\frac{D}{Dt}\left(\frac{\mathcal D}{\rho}\right)=0 .
\end{equation}
Thus EOS-consistent initial and inflow data preserve $\mathcal D=0$ for as long as the solution remains smooth on that branch. On this invariant set the augmented system recovers Eqs.~\eqref{eq:ns}.

\begin{figure}[pos=htbp]
\centering
\includegraphics[width=\textwidth]{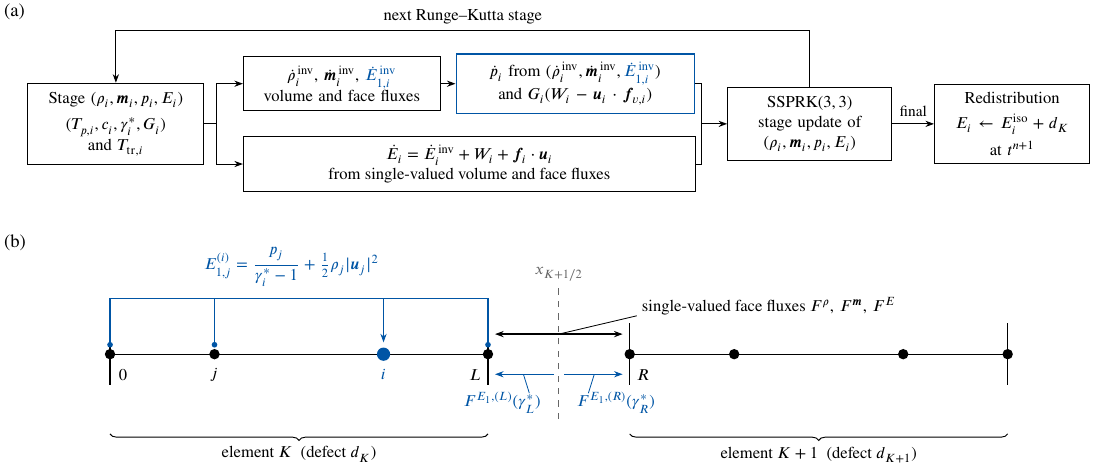}
\caption{Structure of the scheme. (a) Operations of one time step, split into the pressure subsystem $(\rho,\bm{m},p)$ and the conserved total energy $E$, followed by within-element energy redistribution after the final Runge--Kutta stage. (b) Inviscid DG fluxes on two neighboring elements for $N=3$. Node $i$ evaluates every contributing state $j$ in its auxiliary-energy volume flux with its own $\gamma_i^*$ (blue). Across the shared face $x_{K+1/2}$, the mass, momentum and total-energy fluxes are single-valued (black), whereas each adjacent node evaluates its auxiliary-energy flux with its own $\gamma^*$ (blue).}
\label{fig:scheme}
\end{figure}

In the discretization (Fig.~\ref{fig:scheme}(a)), $(\rho,\bm m,p)$ form a closed inviscid subsystem with $c$ and $G$ evaluated at $T_p=T(\rho,p)$. The independent update for $E$ uses single-valued fluxes. In viscous flow the conserved energy feeds back through the bounded transport temperature $T_{\rm tr}$ formed from $T_p$ and $T_e=T(\rho,e)$.

To discretize the inviscid part of Eq.~\eqref{eq:system-p} while preserving uniform pressure and velocity across density jumps, we adopt the auxiliary perfect-gas energy $E_1$ of the double-flux method~\cite{abgrall2001,ma2017},
\begin{equation}\label{eq:E1}
E_1=\frac{p}{\gamma^*-1}+\frac12\rho|\bm{u}|^2,
\qquad \gamma^*_i=\frac{\rho_i c_i^2}{p_i}.
\end{equation}
Choosing $\gamma_i^*$ by Eq.~\eqref{eq:E1} matches the perfect-gas acoustic modulus $\gamma_i^*p_i$ to the real-fluid isentropic bulk modulus $\rho_i c_i^2$ at node $i$. Unlike in standard double-flux or energy-relaxation schemes, $E_1$ is never advanced across Runge--Kutta stages and is rebuilt from $(\rho,\bm{m},p)$ and $\gamma^*$ before each residual evaluation. When forming the residual at node $i$, every contributing state $j$ in the volume and face stencils is evaluated with the receiving node's own $\gamma_i^*$ (Fig.~\ref{fig:scheme}(b)),
\begin{equation}\label{eq:E1-row}
E_{1,j}^{(i)}=\frac{p_j}{\gamma_i^*-1}+\frac12\rho_j|\bm{u}_j|^2.
\end{equation}
Applying the same flux-differencing DG operator to $(\rho,\bm{m},E_1)$ and differentiating Eq.~\eqref{eq:E1} at fixed $\gamma_i^*$ yields the inviscid pressure rate
\begin{equation}\label{eq:prate}
\dot p_i=(\gamma^*_i-1)\Big(\dot E_{1,i}-\bm{u}_i\cdot\dot{\bm{m}}_i+\tfrac12|\bm{u}_i|^2\dot\rho_i\Big),
\end{equation}
which enters the Runge--Kutta update of $p_i$ directly before $\gamma_i^*$ is refreshed from $(\rho_i,p_i)$ at the next stage.

Existing quasi-conservative methods that evolve nonconservative variables can restore conservation through a state correction~\cite{abgrall2018,gaburro2024,ching2025}. Here, instead of feeding an energy correction back into the carried pressure, Eq.~\eqref{eq:system-E} advances $E$ independently across element faces. After the final Runge--Kutta stage, a within-element redistribution aligns the nodal profile of $E$ with the EOS energy of the carried state $(\rho_i,\bm{m}_i,p_i)$ up to a single element-wise constant $d_K$ (Fig.~\ref{fig:scheme}(a)), preserving the element integral of $E$ while leaving $(\rho_i,\bm{m}_i,p_i)$ unchanged. The subsections below detail the DGSEM operators, the inviscid volume and face discretizations, the dissipative pressure coupling, the time integration, the energy redistribution and interface limiter, and the complete time-step algorithm.

\subsection{Discontinuous Galerkin spectral element framework}\label{sec:dgsem}

We build the spatial discretization on a Cartesian nodal DGSEM in flux-differencing form~\cite{kopriva2009,gassner2016}. In one space dimension, each element $K$ of width $h$ is mapped onto $[-1,1]$ and equipped with $N+1$ Legendre--Gauss--Lobatto (LGL) nodes $\xi_i$ that serve for both Lagrange interpolation and quadrature, yielding a diagonal mass matrix with reference weights $w_i$. The nodal derivative matrix $D_{ij}=\ell'_j(\xi_i)$ satisfies the summation-by-parts (SBP) identity and differentiates constants exactly~\cite{kopriva2009,gassner2013},
\begin{equation}\label{eq:sbp}
w_iD_{ij}+w_jD_{ji}=\delta_{iN}\delta_{jN}-\delta_{i0}\delta_{j0},\qquad \sum_{j=0}^{N}D_{ij}=0.
\end{equation}
For each component $\phi\in\{\rho,\bm{m},E_1,E\}$, the inviscid semi-discrete rate at node $i$ takes the flux-differencing form~\cite{fisher2013,gassner2016}
\begin{equation}\label{eq:fd}
\dot\phi_i=-\frac{2}{h}\bigg[\sum_{j=0}^{N}2D_{ij}\,f^{\phi}_{ij}+\frac{\delta_{iN}}{w_N}\big(F^{\phi}_{K+1/2}-f^{\phi}_{i}\big)-\frac{\delta_{i0}}{w_0}\big(F^{\phi}_{K-1/2}-f^{\phi}_{i}\big)\bigg],
\end{equation}
where $f^\phi_{ij}$ is a two-point volume flux, $f^\phi_i=f^\phi_{ii}$ is the local physical flux, and $F^\phi_{K\pm1/2}$ are the numerical fluxes at the right and left element faces. For $\phi=E_1$, both volume and face fluxes in row $i$ are evaluated with $\gamma_i^*$ via Eq.~\eqref{eq:E1-row}. On a two-dimensional element of size $h_x\times h_y$, Eq.~\eqref{eq:fd} is applied line by line in each coordinate direction. In any two-dimensional element sum $\sum_{i\in K}w_i a_i$, the index $i$ denotes a node pair and $w_i$ denotes the product of the two one-dimensional LGL weights.

\subsection{Volume terms and the discrete pressure equation}\label{sec:volume}

Writing $\{a\}=\tfrac12(a_i+a_j)$ for the two-point arithmetic mean, the volume fluxes in the $x$-direction are
\begin{equation}\label{eq:twopoint}
\begin{aligned}
f^{\rho}_{ij}&=\{\rho\}\{u\},\\
f^{m}_{ij}&=f^{\rho}_{ij}\{u\}+\{p\},\\
f^{E_1,(i)}_{ij}&=\tfrac12 f^{\rho}_{ij}\,u_iu_j+\frac{\{p\}\{u\}}{\gamma^*_i-1}+\tfrac12\big(p_iu_j+p_ju_i\big),\\
f^{E}_{ij}&=\tfrac12 f^{\rho}_{ij}\,u_iu_j+\{\rho e\}\{u\}+\tfrac12\big(p_iu_j+p_ju_i\big),
\end{aligned}
\end{equation}
where $\rho e=E-\tfrac12\rho|\bm{u}|^2$ is obtained from the conserved total energy. The mass, momentum and total-energy fluxes are symmetric and consistent, following the kinetic-energy-preserving split form of Shima et al.~\cite{shima2021}, which preserves pressure equilibrium for a calorically perfect gas. Here $f^E_{ij}$ serves solely to conserve total energy, whereas $f^{E_1,(i)}_{ij}$ replaces the internal-energy term with $\{p\}\{u\}/(\gamma_i^*-1)$ evaluated at the receiving node's $\gamma_i^*$, so $f^{E_1,(i)}_{ij}$ and $f^{E_1,(j)}_{ji}$ generally differ.

When Eq.~\eqref{eq:twopoint} is substituted into the pressure residual~\eqref{eq:prate}, the kinetic-energy terms cancel pairwise because $\tfrac12u_iu_j-u_i\{u\}+\tfrac12u_i^2=0$, leaving
\begin{equation*}
f^{E_1,(i)}_{ij}-u_if^{m}_{ij}+\tfrac12u_i^2f^{\rho}_{ij}=\frac{\{p\}\{u\}}{\gamma^*_i-1}+\tfrac12p_i\big(u_j-u_i\big).
\end{equation*}
Because $\sum_jD_{ij}=0$, the $-u_i$ shift in $u_j-u_i$ drops out upon summation over $j$. Multiplying by $\gamma_i^*-1$ in Eq.~\eqref{eq:fd} cancels the denominator and yields the discrete volume pressure rate
\begin{equation}\label{eq:pvol}
\dot p_i^{\,\rm vol}=-\frac{2}{h}\Big[\sum_{j=0}^{N}2D_{ij}\{p\}\{u\}+(\gamma^*_i-1)\,p_i\sum_{j=0}^{N}D_{ij}u_j\Big],
\end{equation}
which is a split-form approximation to $-u\,\partial_xp-\rho c^2\,\partial_xu$ with the local isentropic bulk modulus $\gamma_i^*p_i=\rho_ic_i^2$. In two dimensions, tangential velocity contributions cancel identically in each coordinate direction (Appendix~\ref{app:twopoint}).

At uniform pressure and velocity, both sums in Eq.~\eqref{eq:pvol} vanish for arbitrary nodal densities. This cancellation relies on evaluating every neighbor $j$ in row $i$ with $\gamma_i^*$, since using each neighbor's own $\gamma_j^*$ would leave nonzero derivatives of $p/(\gamma_j^*-1)$ even at constant pressure. Freezing a single $\gamma^*$ per element, as done in DG double-flux schemes for multicomponent gases~\cite{lv2014,peyvan2022}, also achieves this cancellation. Across transcritical interfaces where $\gamma^*$ varies by orders of magnitude, however, keeping $\gamma_i^*$ node-wise retains the local bulk modulus $\rho_i c_i^2$ and substantially reduces the growth rates found for an element-frozen variant of the present scheme (Appendix~\ref{app:stability}).

\subsection{Face fluxes}\label{sec:interface}

At each interior element face, the adjacent left and right nodes $L$ and $R$ share a single HLLC wave structure~\cite{toro1994,toro2009}. Its wave-speed estimates use the physical sound speed $c_K=(\gamma^*_Kp_K/\rho_K)^{1/2}$ on each side $K\in\{L,R\}$ rather than imposing a common $\gamma^*$ across the face. For the 80 and \SI{300}{K} nitrogen states of Table~\ref{tab:states}, imposing the larger $\gamma^*$ on both sides would inflate the gas-side acoustic impedance by $(\gamma^*_{\max}/\gamma^*_{\min})^{1/2}\approx9$. Writing $\mathcal{H}[X]$ for the HLLC energy flux applied to left and right values of an energy-like variable $X$, both elements share the single-valued mass, momentum and total-energy fluxes, including $F^E=\mathcal{H}[E]$. For the pressure update, the same wave speeds define two auxiliary face fluxes,
\begin{equation}\label{eq:double-flux}
F^{E_1,(L)}=\mathcal{H}\big[E_1^{(L)}\big],\qquad F^{E_1,(R)}=\mathcal{H}\big[E_1^{(R)}\big],
\end{equation}
where $E_{1,K}^{(M)}=p_K/(\gamma^*_M-1)+\tfrac12\rho_K|\bm{u}_K|^2$. Each receiving face node $M\in\{L,R\}$ constructs both face states with its own $\gamma^*_M$ and subtracts its own physical auxiliary flux in Eq.~\eqref{eq:fd}, matching the thermodynamic coefficient used in its volume residual. Complete HLLC formulas are given in Appendix~\ref{app:interfaceflux}.

Non-periodic boundaries are enforced weakly through exterior ghost states evaluated with the interior boundary node's $\gamma^*$ on both sides of the face, preserving equilibrium whenever the ghost and interior states share the same pressure and velocity. At inflows, the ghost state prescribes temperature, velocity and pressure. At outlets and open lateral boundaries, it pairs a prescribed pressure with the interior density and velocity during outflow, and switches to an ambient state during inflow. At solid walls, it copies the interior thermodynamic state while reversing the normal velocity. Complete ghost-state formulas and the viscous boundary traces and penalties are given in Section~S1 of the Supplementary Material.

\subsection{Dissipative terms in the pressure}\label{sec:viscous}

Viscous stresses and heat conduction are discretized with the first method of Bassi and Rebay (BR1)~\cite{bassi1997}, stabilized by an interior penalty~\cite{arnold1982} that damps a non-decaying BR1 mode on periodic meshes (Appendix~\ref{app:viscous}). This operator supplies the viscous force $\bm{f}_v$ in the momentum equation and the flux divergence $W$ approximating $\nabla\cdot(\bm{\tau}\bm{u}-\bm{q})$ in the total-energy equation.

In the continuous equations, subtracting mechanical work from the total dissipative energy transfer isolates the thermal heating rate $\nabla\cdot(\bm{\tau}\bm{u}-\bm{q})-\bm{u}\cdot(\nabla\cdot\bm{\tau})=\Phi-\nabla\cdot\bm{q}$. Accordingly, at node $i$ we increment the inviscid pressure residual by
\begin{equation}\label{eq:pvisc}
\dot p_i\mathrel{+}=G_i\,\big(W_i-\bm{u}_i\cdot\bm{f}_{v,i}\big),
\end{equation}
where $G_i$ is evaluated at $(\rho_i,T_{p,i})$. Adding $W_i$ directly to $\dot E_{1,i}$ in Eq.~\eqref{eq:prate} would instead multiply this heating by the perfect-gas factor $\gamma_i^*-1$, overpredicting the pressure response in liquid-like nitrogen at \SI{100}{K} and \SI{4}{MPa} by a factor of 44 (Section~\ref{sec:pressure-eq}). Bongiovanni et al.~\cite{bongiovanni2003} similarly recover $G$ as the dissipative heating coefficient in their energy-relaxation scheme for thermally perfect gases. When a body force $\bm{f}$ is present, its mechanical work enters $\dot E$ and $\bm{u}\cdot\dot{\bm{m}}$ equally and cancels from $\dot p$. Appendix~\ref{app:derivatives} gives an algebraically equivalent implementation through $\dot E_1$.

\subsection{Time integration of the carried pressure}\label{sec:time}

Combining the inviscid and dissipative residuals defines the semi-discrete operator $\mathcal{L}=(\dot\rho,\dot{\bm{m}},\dot p,\dot E)$ for the nodal state vector $\bm{U}=(\rho,\bm{m},p,E)$, which we advance with the three-stage, third-order strong-stability-preserving Runge--Kutta method~\cite{shu1988,gottlieb2011},
\begin{equation}\label{eq:rk}
\begin{aligned}
\bm{U}^{(1)}&=\bm{U}^{n}+\Delta t\,\mathcal{L}\big(\bm{U}^{n}\big),\\
\bm{U}^{(2)}&=\tfrac34\bm{U}^{n}+\tfrac14\Big(\bm{U}^{(1)}+\Delta t\,\mathcal{L}\big(\bm{U}^{(1)}\big)\Big),\\
\bm{U}^{n+1}&=\tfrac13\bm{U}^{n}+\tfrac23\Big(\bm{U}^{(2)}+\Delta t\,\mathcal{L}\big(\bm{U}^{(2)}\big)\Big).
\end{aligned}
\end{equation}
At the start of the second and third stages, a Newton solve recovers $T_p=T(\rho,p)$ at each node (Appendix~\ref{app:temperature}) so that $c$, $\gamma^*$, $G$ and $E_1$ reflect the current stage thermodynamics, whereas the first stage reuses the values already available at $t^n$.

Because the stage combinations in Eq.~\eqref{eq:rk} act directly on $p$ with refreshed stage values of $\gamma^*$, the smooth inviscid subsystem $(\rho,\bm{m},p)$ achieves formal third-order accuracy in time. In viscous computations, Fourier's law uses the stage value of $T_{\rm tr}$, whereas $\mu$ and $\lambda$ are held at their $t^n$ values across the three stages to avoid repeated dense-fluid transport evaluations, making the viscous update formally first-order in time. The accuracy analysis of the next section establishes these rates and shows why two alternative time integrations formulated in $E_1$ drop to first order even in inviscid flow.

Denoting the smallest nodal spacings in the mesh by $\Delta x_{\min}$ and $\Delta y_{\min}$, the two-dimensional convective and diffusive step limits are
\begin{equation}\label{eq:dt}
\Delta t_{\rm c}=\frac{\mathrm{CFL}}{\max(|u|+c)/\Delta x_{\min}+\max(|v|+c)/\Delta y_{\min}},\qquad
\Delta t_{\rm d}=C_{\rm d}\frac{\min(\Delta x_{\min},\Delta y_{\min})^2}{\max\big(\tfrac43\mu/\rho,\ \lambda/(\rho c_{\rm ref})\big)},
\end{equation}
where all maxima are taken globally over the nodes (reducing to the $x$-direction in one dimension) and viscous runs use $\Delta t=\min(\Delta t_{\rm c},\Delta t_{\rm d})$. The choice $c_{\rm ref}=\SI{700}{J/(kg\,K)}$ bounds $\lambda/(\rho c_v)$ from above wherever $c_v\ge c_{\rm ref}$. The sampled nitrogen states on the 3--\SI{6}{MPa} isobars between 75 and \SI{330}{K} satisfy $c_v\ge\SI{752}{J/(kg\,K)}$. Section~S2 of the Supplementary Material checks the step estimate separately on the saved jet fields.

\subsection{Conserved total energy and the element energy defect}\label{sec:defect}

After the final Runge--Kutta stage, the updated total energy is redistributed within each element $K$ relative to the EOS total energy of the carried state,
\begin{equation*}
E^{\rm iso}_i=\rho_i\,e(T_{p,i},\rho_i)+\tfrac12\rho_i|\bm{u}_i|^2.
\end{equation*}
Taking the quadrature-weighted element mean of the nodal offsets defines the element energy defect $d_K$ and the redistributed nodal energy,
\begin{equation}\label{eq:redistribution}
d_K=\frac{\sum_{i\in K}w_i\big(E_i-E^{\rm iso}_i\big)}{\sum_{i\in K}w_i},\qquad E_i\leftarrow E^{\rm iso}_i+d_K .
\end{equation}
This projection preserves the element integral of $E$, leaves the nodal densities, velocities and carried pressures untouched, and aligns the sub-element variation of $E_i$ with $E_i^{\rm iso}$ up to the uniform offset $d_K$. Across an under-resolved transcritical interface, numerical mixing contributes directly to $d_K$ through the chord-to-isobar offset illustrated in Eq.~\eqref{eq:mix-defect}.

In viscous flows, the conserved energy enters the momentum and pressure updates only through the temperature used for heat conduction and transport properties. Across under-resolved mixing layers, a strongly negative $d_K$ can drive $T_e=T(\rho,e)$ far below $T_p$, or even below the EOS inversion floor where the solver returns its lower temperature bound (Appendix~\ref{app:temperature}). To prevent numerical-mixing artifacts from corrupting Fourier heat fluxes, we evaluate heat conduction and end-of-step transport properties with the clamped transport temperature
\begin{equation}\label{eq:Ttr}
T_{\rm tr}=\min\big(\max(T_e,\,0.99\,T_p),\,1.01\,T_p\big).
\end{equation}
Wherever $T_e$ and $T_p$ agree to within 1\,\%, as on resolved smooth profiles, $T_{\rm tr}=T_e$ and the conserved energy drives heat conduction directly. Where under-resolved mixing separates the two temperatures further, Eq.~\eqref{eq:Ttr} keeps $T_{\rm tr}$ within 1\,\% of $T_p$.

\subsection{Limiter for under-resolved interfaces}\label{sec:limiter}

Steep, under-resolved density fronts can excite spurious nodal oscillations, yet applying a slope or bound-preserving limiter directly to $\rho$ would clip physical acoustic compressions in pure liquid. Along an isentrope, $D\rho/Dt=c^{-2}Dp/Dt$, so a passing pressure wave legitimately shifts $\rho$ outside its initial local bounds. In nitrogen at \SI{80}{K} and \SI{4}{MPa}, for example, a 5\,\% pressure rise increases the density by about 0.04\,\%. To separate contact-front overshoots from acoustic compression, we instead detect and limit oscillations in the density referred isentropically to a fixed reference pressure $p_{\rm ref}$,
\begin{equation}\label{eq:sigma}
\sigma_i=f_i\rho_i,\qquad f_i=\Big(\frac{p_{\rm ref}}{p_i}\Big)^{1/\gamma_i^{*,n}},
\end{equation}
where $p_i$ is the current stage pressure (guarded from below at $10^{-6}p_{\rm ref}$ when evaluating $f_i$) and $\gamma_i^{*,n}$ is held at its start-of-step value. Along the local model isentrope $p/\rho^{\gamma_i^{*,n}}=\mathrm{const}$, $\sigma$ remains constant and equals the density at $p_{\rm ref}$. Along true Peng--Robinson nitrogen isentropes starting from $p_{\rm ref}=\SI{4}{MPa}$ with fixed initial exponent, $\sigma$ varies by less than 0.1\,\% for pressure excursions within $\pm10\,\%$ of $p_{\rm ref}$, and by at most 3.5\,\% even down to $0.5\,p_{\rm ref}$ (attained on the \SI{135}{K} isentrope).

After each Runge--Kutta stage combination, let $s_w=\sum_{i\in K}w_i$ and define for every element $K$ the mass-consistent referred density, mass-weighted velocity and element-mean pressure
\begin{equation}\label{eq:lim-means}
\sigma^*_K=\frac{\sum_{i\in K}w_i\rho_i}{\sum_{i\in K}w_i/f_i},\qquad
\bar{\bm{u}}_K=\frac{\sum_{i\in K}w_i\bm{m}_i}{\sum_{i\in K}w_i\rho_i},\qquad
\bar p_K=\frac{1}{s_w}\sum_{i\in K}w_i p_i .
\end{equation}
Over the immediate element neighborhood $\mathcal N(K)$ (the three-element stencil in one dimension and the $3\times3$ element patch in two dimensions, truncated at non-periodic boundaries and augmented by prescribed exterior data at inflows, walls and open lateral boundaries as detailed in Section~S1 of the Supplementary Material), let $[\sigma^{\min}_K,\sigma^{\max}_K]$, $[u^{\min}_{\beta,K},u^{\max}_{\beta,K}]$ ($\beta=1,\dots,d$) and $[p^{\min}_K,p^{\max}_K]$ denote the minimum and maximum of the neighbor averages $(\sigma^*_J,\bar u_{\beta,J},\bar p_J)$. With the dimensionless mesh scale $h_{\rm rel}^2=K^{-2}$ in one dimension and $\tfrac12(K_x^{-2}+K_y^{-2})$ in two dimensions, we define the scale-invariant total-variation-bounded (TVB) tolerance $\tau_K=C_{\rm tvb}\,\sigma^*_K\,h_{\rm rel}^2$ with $C_{\rm tvb}=10$. Any element with positive nodal $\sigma$ whose combined neighborhood-and-nodal variation satisfies $\max(\sigma^{\max}_K,\max_{i\in K}\sigma_i)-\min(\sigma^{\min}_K,\min_{i\in K}\sigma_i)\le\max(\tau_K,\,5\times10^{-4}\sigma^*_K)$ is skipped by the indicator.

Outside this nearly uniform referred-density region, an element $K$ is flagged for limiting if any of three criteria holds. First, along any coordinate direction $\alpha\in\{1,\dots,d\}$, either face-averaged trace jump $\bar\sigma_{K,+\alpha}-\sigma^*_K$ or $\sigma^*_K-\bar\sigma_{K,-\alpha}$ is modified by Cockburn and Shu's TVB minmod function~\cite{cockburn1998} tested against $1.5\,\Delta_{-\alpha}\sigma^*$ and $1.5\,\Delta_{+\alpha}\sigma^*$ with tolerance $\tau_K$, where $\Delta_{\pm\alpha}$ denote forward and backward neighbor differences along direction $\alpha$. Second, $\min_{i\in K}\sigma_i\le0$ or a nodal value $\sigma_i$ falls outside $[\sigma^{\min}_K,\sigma^{\max}_K]$ (strictly up to $10^{-12}\sigma^*_K$ away from extrema, or beyond tolerance $\tau_K$ whenever $\mathcal N(K)$ contains a strict directional cell-average extremum satisfying $\Delta_{-\alpha}\sigma^*\,\Delta_{+\alpha}\sigma^*<0$). Third, when $\mathcal N(K)$ contains no strict cell-average extremum, $\sigma$ changes monotonicity along a coordinate LGL line while $\max_{i\in K}\sigma_i-\min_{i\in K}\sigma_i>\tau_K$.

Within each flagged element, high-order polynomial modes in $(p,\sigma,\bm u)$ are projected onto bounded affine profiles in the reference coordinates $\bm\xi\in[-1,1]^d$ using van Leer's monotonized-central (MC) slope limiter~\cite{vanleer1977} with second moment $s_r=\sum_{i\in K}w_i\xi_{1,i}^2$. First, modal pressure slopes $s_{p,\alpha}=s_r^{-1}\sum_{i\in K}w_i\xi_{\alpha,i}(p_i-\bar p_K)$ are limited via $\tilde s_{p,\alpha}=\mathrm{minmod}(s_{p,\alpha},\,2\Delta_{-\alpha}\bar p,\,2\Delta_{+\alpha}\bar p)$ and scaled uniformly toward zero if $\|\tilde{\bm s}_p\|_1>\min(p^{\max}_K-\bar p_K,\,\bar p_K-p^{\min}_K)$, yielding $p_i\leftarrow\bar p_K+\tilde{\bm s}_p\cdot\bm\xi_i$ and updated referral factors $f_i=(p_{\rm ref}/p_i)^{1/\gamma_i^{*,n}}$. Second, modal slopes $s_{\sigma,\alpha}=s_r^{-1}\sum_{i\in K}w_i\xi_{\alpha,i}(\sigma_i-\sigma^*_K)$ are limited via $\tilde s_{\sigma,\alpha}=\mathrm{minmod}(s_{\sigma,\alpha},\,2\Delta_{-\alpha}\sigma^*,\,2\Delta_{+\alpha}\sigma^*)$, and each velocity component $u_\beta$ ($\beta=1,\dots,d$) is limited analogously via $\tilde s_{u_\beta,\alpha}=\mathrm{minmod}(s_{u_\beta,\alpha},\,2\Delta_{-\alpha}\bar u_\beta,\,2\Delta_{+\alpha}\bar u_\beta)$, giving the reconstructed state
\begin{equation}\label{eq:limiter}
\rho_i\leftarrow\frac{c_{0,K}+\tilde{\bm s}_\sigma\cdot\bm\xi_i}{f_i},\qquad
m_{\beta,i}\leftarrow\rho_i\big(u_{\beta,0,K}+\tilde{\bm s}_{u_\beta}\cdot\bm\xi_i\big),
\end{equation}
where the intercepts
\begin{equation}\label{eq:lim-intercepts}
c_{0,K}=\frac{\sum_{i\in K}w_i\rho_i-\tilde{\bm s}_\sigma\cdot\sum_{i\in K}w_i\bm\xi_i/f_i}{\sum_{i\in K}w_i/f_i},\qquad
u_{\beta,0,K}=\bar u_{\beta,K}-\frac{\tilde{\bm s}_{u_\beta}\cdot\sum_{i\in K}w_i\bm\xi_i\rho_i^{\rm new}}{\sum_{i\in K}w_i\rho_i}
\end{equation}
enforce exact element mass and momentum conservation, and $\tilde{\bm s}_\sigma$ and $\tilde{\bm s}_{u_\beta}$ are scaled uniformly toward zero whenever needed to keep $c_{0,K}\pm\|\tilde{\bm s}_\sigma\|_1\in[\sigma^{\min}_K,\sigma^{\max}_K]$ and $u_{\beta,0,K}\pm\|\tilde{\bm s}_{u_\beta}\|_1\in[u^{\min}_{\beta,K},u^{\max}_{\beta,K}]$. Reconstructing $p$, $\sigma$ and $\bm u$ jointly suppresses sub-element pressure bubbles and velocity staircases when acoustic waves cross sharp contacts, while leaving uniform pressure, uniform velocity, element mass, element momentum and $E_i$ invariant. Any resulting change in $E_i^{\rm iso}$ enters the end-of-step redistribution~\eqref{eq:redistribution}.

In two dimensions, an additional positivity safeguard contracts $\rho$ or $p$ linearly toward its element mean if any node falls below 1\,\% of the element-mean density or 10\,\% of the element-mean pressure, respectively. Its density contraction preserves uniform velocity, and its pressure contraction remains inactive at uniform positive pressure.

\subsection{Algorithm summary}\label{sec:algorithm}

Entering time step $n$ with the nodal state $(\rho,\bm{m},p,E)^n$, the thermodynamic fields $(T_p,T_e,c,\gamma^*,G)^n$, the auxiliary energy $E_1^n$ and, in viscous flows, the transport coefficients $(\mu,\lambda)^n$, one step $t^n\to t^{n+1}$ proceeds in four phases:
\begin{enumerate}
\item \textbf{Step size and frozen exponent.} Compute $\Delta t$ from Eq.~\eqref{eq:dt} and store $(p^n,\gamma^{*,n})$ for the stage updates and isentropic referral~\eqref{eq:sigma}.
\item \textbf{Runge--Kutta stages ($s=1,2,3$).} For each stage of Eq.~\eqref{eq:rk}:
\begin{enumerate}
\item \textbf{Inviscid and viscous residuals.} Evaluate the inviscid rates $(\dot\rho,\dot{\bm{m}},\dot E_1,\dot E)$ from Eq.~\eqref{eq:fd}, using stage inflow data at open boundaries. In viscous flows, invert $T_e(\rho,e)$ from the stage state to form $T_{\rm tr}$ via Eq.~\eqref{eq:Ttr} and add $\bm{f}_v$ to $\dot{\bm{m}}$ and $W$ to $\dot E$ using $(\mu,\lambda)^n$. Add any prescribed body force $\bm{f}$ to $\dot{\bm{m}}$ and its work $\bm{f}\cdot\bm{u}$ to $\dot E$. Form $\dot p$ from Eqs.~\eqref{eq:prate} and~\eqref{eq:pvisc}.
\item \textbf{Stage combination and limiting.} Update $(\rho,\bm{m},p,E)$ by stage $s$ of Eq.~\eqref{eq:rk}, apply the positivity safeguard where enabled in two dimensions, and if interface limiting is active evaluate the stage cell averages~\eqref{eq:lim-means} (with inflow data updated to the new stage time) and apply the planar reconstruction~\eqref{eq:limiter} in flagged elements.
\item \textbf{Inter-stage thermodynamics ($s=1,2$ only).} Solve for $T_p(\rho,p)$ at each node and refresh $c$, $\gamma^*$, $G$ and $E_1$ for the next stage.
\end{enumerate}
\item \textbf{Energy redistribution.} After stage $s=3$, solve for $T_p(\rho,p)$ on the post-stage state, evaluate $E^{\rm iso}$ and redistribute $E$ within each element via Eq.~\eqref{eq:redistribution}.
\item \textbf{End-of-step refresh.} Invert $T_p(\rho,p)$ and $T_e(\rho,e)$ at $t^{n+1}$, update $c$, $\gamma^*$, $G$ and $E_1$, and in viscous flows evaluate $T_{\rm tr}$, $\mu^{n+1}$ and $\lambda^{n+1}$ for the next step.
\end{enumerate}

Table~\ref{tab:parameters} summarizes the default algorithmic parameters. Both discrete conservation and exact pressure-equilibrium preservation hold independently of these parameter values for all admissible stage states.

\begin{table}[pos=htbp]
\caption{Default time-step and algorithmic parameters (used unless stated otherwise).}
\label{tab:parameters}
\centering
\small
\begin{tabular}{lll}
\toprule
Parameter & Value & Role in the scheme \\
\midrule
CFL number & 0.4 & Convective step limit, Eq.~\eqref{eq:dt} \\
Diffusive coefficient $C_{\rm d}$ & 0.15 (1D), 0.08 (2D) & Diffusive step limit, Eq.~\eqref{eq:dt} \\
Reference heat capacity $c_{\rm ref}$ & \SI{700}{J/(kg\,K)} & Thermal step estimate, Eq.~\eqref{eq:dt} \\
Interior-penalty coefficient $\eta$ & 2 & BR1 stabilization, Eq.~\eqref{eq:penalty} \\
Limiter TVB coefficient $C_{\rm tvb}$ & 10 & Scale-invariant troubled-cell threshold \\
Safeguard thresholds ($\rho$, $p$) & 0.01, 0.10 (2D) & Fractions of the element means \\
Reference pressure $p_{\rm ref}$ & $p_0$ & Isentropic density referral, Eq.~\eqref{eq:sigma} \\
Transport-temperature clamp & $\pm1\,\%$ of $T_p$ & Heat-flux temperature bound, Eq.~\eqref{eq:Ttr} \\
\bottomrule
\end{tabular}
\end{table}
\section{Properties}\label{sec:properties}

This section establishes four discrete properties of the scheme defined in Section~\ref{sec:method}. First, mass, momentum and total energy are conserved discretely, regardless of the time step, interface limiting or within-element energy redistribution. Second, uniform pressure and velocity are preserved across arbitrary density and energy profiles at every polynomial degree $N\ge1$. Third, for smooth single-phase solutions the spatial discretization is consistent and the inviscid pressure subsystem achieves formal third-order accuracy in time, whereas two alternative time integrations formulated in $E_1$ degrade to first order. Fourth, redistribution makes the volumetric energy difference $E_i-E_i^{\rm iso}=d_K$ constant on each element. The leading EOS pressure discrepancy is $G_i d_K$ and can vary between its nodes.

Throughout the derivations below, we assume exact arithmetic and admissible stage states satisfying $\rho_i>0$, $p_i>0$ and $c_i^2>0$ at every node. Section~\ref{sec:conservation} includes any prescribed volume sources in the balance. The equilibrium and accuracy analyses below concern the unforced system unless otherwise specified. Once $E_1$ is eliminated, the pressure residual extends continuously across $\gamma^*=1$, so the identities proved below hold for all $\gamma^*>0$. Because the present solver forms $E_1$ and $G/(\gamma^*-1)$ explicitly, however, computations enforce $\gamma^*>1$ (Appendix~\ref{app:derivatives}).

\subsection{Conservation}\label{sec:conservation}

For each conserved variable $\phi\in\{\rho,\bm m,E\}$, its discrete integral changes by the Runge--Kutta weighted sum of the inward numerical boundary flux and the integrated volume source. We define the discrete domain integral of a nodal field $a$ by
\begin{equation}\label{eq:integral}
\mathcal I(a)=\sum_K\frac{|K|}{\sum_{i\in K}w_i}\sum_{i\in K}w_i a_i ,
\end{equation}
where $|K|$ is the element length $h$ in one dimension or area $h_xh_y$ in two dimensions, and $w_i$ is the corresponding one-dimensional or tensor-product LGL quadrature weight.

Consider first the inviscid residual~\eqref{eq:fd} along a one-dimensional element of width $h$. Because the two-point fluxes of $\rho$, $\bm m$ and $E$ in Eq.~\eqref{eq:twopoint} are symmetric ($f^\phi_{ij}=f^\phi_{ji}$) and consistent ($f^\phi_{ii}=f^\phi_i$), exchanging $i$ and $j$ in half of the volume sum and applying the summation-by-parts identity~\eqref{eq:sbp} yields
\[
\sum_{i,j}2w_iD_{ij}f^\phi_{ij}
=\sum_{i,j}(w_iD_{ij}+w_jD_{ji})f^\phi_{ij}=f^\phi_N-f^\phi_0 .
\]
These boundary physical fluxes cancel the $-f^\phi_N$ and $f^\phi_0$ terms in Eq.~\eqref{eq:fd}, leaving only the numerical face fluxes,
\begin{equation}\label{eq:cons-face}
\frac h2\sum_i w_i\dot\phi_i^{\,\rm inv}
=-\big(F^\phi_{K+1/2}-F^\phi_{K-1/2}\big).
\end{equation}
The viscous contributions telescope in the same way. For any nodal viscous flux $a$, summing the lifted derivative~\eqref{eq:lifted} against $\tfrac h2 w_i$ yields $a^*_{K+1/2}-a^*_{K-1/2}$, and the interior penalties on stress, heat flux and penalty-stress work augment these traces by single-valued face increments shared by both adjacent elements (Appendix~\ref{app:viscous}). In two dimensions, weighting each grid-line sum by the transverse LGL quadrature produces the surface quadrature of the normal inviscid and viscous fluxes around $\partial K$. Summing over all elements cancels every interior face pairwise and leaves
\begin{equation}\label{eq:cons-B}
\mathcal I\big(\mathcal L_\phi(\bm U,t)\big)=B_\phi(\bm U,t),
\end{equation}
where $B_\phi=B_\phi^{\partial\Omega}+\mathcal I(s_\phi)$ is the total input rate. Here $B_\phi^{\partial\Omega}$ is the net inward numerical boundary flux, including viscous and penalty traces, and $s_\phi$ is the prescribed volumetric source. A body force contributes $\bm f$ to momentum and $\bm f\cdot\bm u$ to energy. The outlet buffer contributes $S_p/G$ to energy within the buffer only (Supplementary Material, Section~S1.5).

Neither the stage limiters nor the end-of-step energy redistribution alters the element totals. In Eqs.~\eqref{eq:limiter}--\eqref{eq:lim-intercepts}, the intercepts $c_{0,K}$ and $u_{\beta,0,K}$ satisfy $c_{0,K}\sum_{i\in K}w_i/f_i+\tilde{\bm s}_\sigma\cdot\sum_{i\in K}w_i\bm\xi_i/f_i=\sum_{i\in K}w_i\rho_i$ and $u_{\beta,0,K}\sum_{i\in K}w_i\rho_i^{\rm new}+\tilde{\bm s}_{u_\beta}\cdot\sum_{i\in K}w_i\bm\xi_i\rho_i^{\rm new}=\sum_{i\in K}w_i m_{\beta,i}$ (since $\sum_{i\in K}w_i\rho_i^{\rm new}=\sum_{i\in K}w_i\rho_i$), so for any limited slopes $(\tilde{\bm s}_p,\tilde{\bm s}_\sigma,\tilde{\bm s}_{\bm u})$,
\begin{equation}\label{eq:cons-lim}
\sum_{i\in K}w_i\rho_i^{\rm new}=\sum_{i\in K}w_i\rho_i,\qquad
\sum_{i\in K}w_i\bm m_i^{\rm new}=\sum_{i\in K}w_i\bm m_i .
\end{equation}
The two-dimensional density safeguard preserves the same element sums, the pressure reconstruction and pressure safeguard modify only $p$, and none of these stage operations touches $E$. After the third stage, the definition of $d_K$ in Eq.~\eqref{eq:redistribution} ensures
\begin{equation}\label{eq:cons-redis}
\sum_{i\in K} w_i(E_i^{\rm new}-E_i)
=d_K\sum_{i\in K}w_i-\sum_{i\in K}w_i(E_i-E_i^{\rm iso})=0 .
\end{equation}

Applying the linear functional $\mathcal I$ across the three stages of Eq.~\eqref{eq:rk} therefore accumulates the input rates $B_\phi^{(0)}$, $B_\phi^{(1)}$ and $B_\phi^{(2)}$ evaluated at the stage states and stage times $t^n$, $t^n+\Delta t$ and $t^n+\tfrac12\Delta t$, giving
\begin{equation}\label{eq:cons-rkB}
\mathcal I(\phi^{n+1})-\mathcal I(\phi^n)
=\Delta t\big(\tfrac16B_\phi^{(0)}+\tfrac16B_\phi^{(1)}+\tfrac23B_\phi^{(2)}\big).
\end{equation}
On a periodic mesh without volume sources, $B_\phi=0$ at every stage, so $\mathcal I(\rho)$, $\mathcal I(\bm m)$ and $\mathcal I(E)$ are invariant over each admissible step for any explicit Runge--Kutta method.

\subsection{Preservation of pressure and velocity equilibrium}\label{sec:pep}

Consider a state with uniform pressure $p_i=\bar p$ and uniform velocity $\bm u_i=\bar{\bm u}$ ($\bm m_i=\rho_i\bar{\bm u}$) at all nodes, together with arbitrary admissible densities $\rho_i$ and conserved energies $E_i$. Assuming zero thermal conductivity and boundary data compatible with $(\bar p,\bar{\bm u})$, the semi-discrete residuals satisfy
\begin{equation}\label{eq:pep-rates}
\dot p_i=0,\qquad \dot{\bm m}_i=\bar{\bm u}\,\dot\rho_i
\end{equation}
at every node, so density interfaces advect without disturbing the uniform pressure or velocity.

Along each coordinate direction $\bm n$ with normal velocity $\bar u_n=\bar{\bm u}\cdot\bm n$, both sums in the volume pressure residual~\eqref{eq:pvol} vanish because $\sum_j D_{ij}=0$. Likewise, the two-point momentum flux reduces to $\bar{\bm u}f^\rho_{ij}+\bar p\,\bm n$, and differentiating out the constant $\bar p\,\bm n$ yields $\dot{\bm m}^{\,\rm vol}_i=\bar{\bm u}\,\dot\rho^{\,\rm vol}_i$ in each coordinate direction.

At any interior face, the HLLC wave-speed estimates~\eqref{eq:hllc-speeds} bracket $\bar u_n$, and setting $p_L=p_R=\bar p$ and $\bm u_L=\bm u_R=\bar{\bm u}$ reduces the HLLC contact speed $S^*$ (Appendix~\ref{app:interfaceflux}) to $S^*=\bar u_n$. Every star state then coincides with its own side's state, and all numerical face fluxes collapse to the physical flux evaluated at the upwind state (denoted by the subscript $\mathrm{up}$). For either receiving face node $M\in\{L,R\}$, the face flux corrections $\delta F_M^\phi=F^\phi-f^\phi_M$ (with $F^{E_1,(M)}$ for the auxiliary energy) become
\begin{equation}\label{eq:pep-face}
\begin{aligned}
\delta F_M^\rho &=\bar u_n(\rho_{\rm up}-\rho_M),\\
\delta F_M^{\bm m} &=\bar{\bm u}\,\delta F_M^\rho,\\
\delta F_M^{E_1} &=\bar u_n\big(E_{1,\rm up}^{(M)}-E_{1,M}^{(M)}\big)
=\tfrac12|\bar{\bm u}|^2\,\delta F_M^\rho .
\end{aligned}
\end{equation}
The last equality relies directly on forming both face auxiliary energies with the receiving node's $\gamma_M^*$, so that their common internal-energy term $\bar p/(\gamma_M^*-1)$ cancels in the difference. Substituting Eq.~\eqref{eq:pep-face} into Eqs.~\eqref{eq:fd} and~\eqref{eq:prate} gives zero face contribution to $\dot p_i$ and preserves $\dot{\bm m}_i=\bar{\bm u}\,\dot\rho_i$. Standard HLL and local Lax--Friedrichs fluxes~\cite{toro2009} satisfy the same proportionality relations because their numerical dissipation acts with scalar wave-speed weights on state jumps satisfying $\Delta\bm m=\bar{\bm u}\,\Delta\rho$ and $\Delta E_1^{(M)}=\tfrac12|\bar{\bm u}|^2\Delta\rho$.

The same face cancellation holds at domain boundaries whenever the exterior ghost state carries $(\bar p,\bar{\bm u})$ and uses the interior node's $\gamma^*$. At an impermeable wall, compatibility with equilibrium requires $\bar{\bm u}\cdot\bm n=0$ (and $\bar{\bm u}=\bm 0$ at a viscous no-slip wall), so the mirrored ghost state shares $(\bar p,\bar{\bm u})$ as well. Under uniform velocity, all lifted velocity gradients, viscous stresses and velocity penalties vanish, preserving Eq.~\eqref{eq:pep-rates} whenever $\lambda=0$. When heat conduction is active at uniform velocity, Eq.~\eqref{eq:pvisc} reduces to the physical thermal-expansion rate $\dot p_i=G_iW_i$, which vanishes if the heat flux $-\bm q$ is spatially constant with matching boundary traces.

A forward-Euler step with the rates~\eqref{eq:pep-rates} preserves the affine relations $p_i=\bar p$ and $\bm m_i=\rho_i\bar{\bm u}$, and therefore every convex Runge--Kutta stage combination in $(\rho,\bm m,p)$ preserves them as well. Refreshing $\gamma_i^*$ between stages alters neither relation. At uniform pressure $\bar p$ and uniform velocity $\bar{\bm u}$ (with compatible boundary data), all neighbor differences $\Delta_{\pm\alpha}\bar p$ and $\Delta_{\pm\alpha}\bar{\bm u}$ vanish, so the MC slopes in Section~\ref{sec:limiter} satisfy $\tilde{\bm s}_p=\bm 0$ and $\tilde{\bm s}_{u_\beta}=\bm 0$ identically. Consequently $p_i^{\rm new}=\bar p$, $u_{\beta,0,K}=\bar u_\beta$ and Eq.~\eqref{eq:limiter} gives
\begin{equation}\label{eq:pep-lim}
\bm m_i^{\rm new}
=\bar{\bm u}\,\frac{c_{0,K}+\tilde{\bm s}_\sigma\cdot\bm\xi_i}{f_i}
=\bar{\bm u}\,\rho_i^{\rm new}
\end{equation}
while leaving $p_i=\bar p$ unchanged. The density safeguard preserves the same proportionality, the pressure safeguard is inactive at uniform positive pressure, and the end-of-step redistribution modifies only $E$. Consequently, pressure and velocity remain at $(\bar p,\bar{\bm u})$ across every stage and complete step for any polynomial degree $N\ge1$ and any explicit Runge--Kutta method formulated in $(\rho,\bm m,p)$. Exact equilibrium rests on five structural elements of the discretization, namely (i) $\sum_j D_{ij}=0$, (ii) evaluating all volume and face $E_1$ fluxes in row $i$ with the receiving node's $\gamma_i^*$, (iii) $S^*=\bar u_n$ at uniform pressure and velocity, (iv) Runge--Kutta stage combinations acting directly on $p$ rather than $E_1$, and (v) limiting and redistribution operators that leave uniform pressure and uniform velocity untouched.

\subsection{Formal accuracy}\label{sec:accuracy}

For smooth single-phase flows where the limiter and safeguards remain inactive and $T_e$ lies within the clamp~\eqref{eq:Ttr} ($T_{\rm tr}=T_e$), the spatial operator has nodal truncation error $O(h^N)$ for the inviscid terms and $O(h^{N-1})$ for the viscous terms. In time, advancing $p$ directly with stage-refreshed $\gamma^*$ achieves formal third-order accuracy for the inviscid $(\rho,\bm m,p)$ subsystem, whereas two natural $E_1$-based alternatives and the frozen-transport viscous update are first-order accurate.

To evaluate the spatial truncation error, insert the exact smooth solution at the LGL nodes on periodic domains (or with exact boundary traces) and write $(Da)_i=\sum_jD_{ij}a_j$. On an element of width $h$, polynomial differentiation of the degree-$N$ interpolant satisfies $\tfrac2h(Da)_i=\partial_xa(x_i)+O(h^N)$. By symmetry and consistency of the two-point fluxes~\eqref{eq:twopoint}, the volume flux derivatives of $\rho$, $\bm m$ and $E$ inherit this $O(h^N)$ nodal accuracy~\cite{fisher2013,chen2017}. Although $f^{E_1,(i)}_{ij}$ is not symmetric, expanding $\{p\}\{u\}$ in the resulting split-form pressure rate~\eqref{eq:pvol} and using $\sum_jD_{ij}=0$ gives
\begin{equation}\label{eq:acc-p}
\begin{aligned}
\dot p_i^{\,\rm vol}
&=-\frac2h\Big[\tfrac12D(pu)+\tfrac12u\,Dp+\big(\gamma_i^*-\tfrac12\big)p\,Du\Big]_i\\
&=-\big(u\,\partial_x p+\rho c^2\,\partial_xu\big)(x_i)+O(h^N),
\end{aligned}
\end{equation}
via the product rule and $\gamma_i^*p_i=\rho_i c_i^2$. At interior faces, the left and right LGL endpoint values of the exact smooth state coincide (including $\gamma^*$), so flux consistency eliminates all inviscid face corrections, and summing over coordinate directions recovers $-(\bm u\cdot\nabla p+\rho c^2\,\nabla\cdot\bm u)$ to $O(h^N)$. For the viscous operator, the first lifted derivative acts on continuous exact nodal data and approximates the velocity and temperature gradients to $O(h^N)$. Because the resulting stress and heat-flux errors can jump across element faces, applying the lifted derivative a second time scales them by $O(h^{-1})$, yielding an $O(h^{N-1})$ bound on the nodal viscous truncation error. As usual for collocation DG methods~\cite{chen2017}, these estimates bound the residual on the exact solution rather than proving global solution convergence, which we verify numerically under mesh refinement in Section~\ref{sec:results}.

To analyze temporal accuracy, fix the mesh and consider inviscid flow first. Because $c$ and $\gamma^*$ depend only on $(\rho,p)$ and $E$ enters only the conservative energy flux, the variables $\bm Y=(\rho,\bm m,p)$ form the closed semi-discrete ODE system
\begin{equation}\label{eq:acc-Y}
\dot{\bm Y}=\mathcal L_{\bm Y}(\bm Y,t),
\end{equation}
where $t$ enters solely through time-dependent inflow data. On any smooth EOS branch with $(\partial p/\partial T)_\rho>0$, $T_p$, $c$ and $\gamma^*$ depend smoothly on $\bm Y$. Refreshing $\gamma^*$ at each stage and combining the stages linearly in $p$ applies the three-stage Runge--Kutta scheme~\eqref{eq:rk} directly to Eq.~\eqref{eq:acc-Y}, while the end-of-step energy redistribution leaves $\bm Y$ untouched. Over time intervals where no face switches HLLC wave branch or min/max wave-speed argument, the local truncation error is $O(\Delta t^4)$, giving formal third-order accuracy in time for $(\rho,\bm m,p)$.

Both components of this pressure time integration are essential for high-order temporal accuracy. First, suppose one advances $E_1$ with $\gamma_i^*$ frozen at $\gamma_i^{*,n}$ across all three stages, as in classical double-flux time stepping. At the same nodal state, the frozen volume pressure rate differs from Eq.~\eqref{eq:pvol} by
\begin{equation}\label{eq:frozen-error}
\begin{aligned}
\dot p_{i,\rm frozen}^{\,\rm vol}-\dot p_i^{\,\rm vol}
&=\big(\gamma_i^*(t)-\gamma_i^{*,n}\big)p_i\,\frac{2}{h}(Du)_i\\
&=(t-t^n)(\partial_t\gamma^*)_i^n\,p_i^n(\partial_xu)_i^n
  +O\big((t-t^n)^2\big)+O\big((t-t^n)h^N\big),
\end{aligned}
\end{equation}
where $\partial_t\gamma^*$ is taken at the fixed node. Whenever acoustic compression ($\partial_x u\neq0$) coincides with a time-varying $\gamma^*$, this $O(t-t^n)$ lag produces an $O(\Delta t^2)$ local pressure error per step and degrades the global temporal accuracy to $O(\Delta t)$ regardless of the Runge--Kutta order. Under uniform-velocity advection ($\partial_x u=0$), the leading term vanishes identically. Second, suppose one refreshes $\gamma^*$ at each stage, advances $E_1$ over each forward-Euler substep, and converts back to pressure before combining stages. Writing primes for updated substep values, the nonlinear kinetic-energy shift yields
\[
p'=p+\Delta t\,\dot p-\tfrac12(\gamma^*-1)\rho'|\bm u'-\bm u|^2 ,
\]
with $\dot p$ from Eq.~\eqref{eq:prate}. Because $|\bm u'-\bm u|=O(\Delta t)$, the spurious quadratic term introduces an $O(\Delta t^2)$ local error per substep and again reduces the scheme to first order, whereas integrating $\dot p$ directly gives $p'=p+\Delta t\,\dot p$.

When viscous terms are present, temporal accuracy reduces to first order for two reasons. Freezing $\mu$ and $\lambda$ at $t^n$ introduces an $O(t-t^n)$ lag in the viscous residual whenever the transport coefficients vary in time, yielding an $O(\Delta t^2)$ local step error. In addition, heat conduction in smooth regions ($T_{\rm tr}=T_e$) couples $(\rho,\bm m,p)$ back to $E$, which is modified once per step outside the Runge--Kutta loop by the redistribution~\eqref{eq:redistribution}.

\subsection{Carried pressure and conserved energy}\label{sec:carried}

After the end-of-step redistribution~\eqref{eq:redistribution}, every node of element $K$ shares the same volumetric energy offset $d_K$ relative to the carried state. Writing $e_i=E_i/\rho_i-\tfrac12|\bm u_i|^2$ and $T_{p,i}=T(\rho_i,p_i)$, Eq.~\eqref{eq:redistribution} gives
\begin{equation}\label{eq:carried-e}
E_i-E_i^{\rm iso}=\rho_i\big[e_i-e(T_{p,i},\rho_i)\big]=d_K,\qquad i\in K .
\end{equation}
When both $e_i$ and $e(T_{p,i},\rho_i)$ lie on a single-phase EOS branch satisfying $c_v>0$ and $(\partial p/\partial T)_\rho>0$, the EOS pressure increases strictly with $\rho e$ at fixed density because $(\partial p/\partial(\rho e))_\rho=G>0$. Consequently, the pressure discrepancy $\pEoS(\rho_i,e_i)-p_i$ shares the strict sign of $d_K$ at every node of $K$, so either all nodes in $K$ satisfy the EOS simultaneously ($d_K=0$) or none does. For small $d_K$, Taylor expansion at fixed $\rho_i$ about the carried state yields
\begin{equation}\label{eq:carried-p}
\pEoS(\rho_i,e_i)-p_i=G_i\,d_K+O(d_K^2),
\end{equation}
with $G_i$ evaluated at $(\rho_i,T_{p,i})$, while the energy identity~\eqref{eq:carried-e} itself remains valid even if $e_i$ falls below the invertible range of the EOS.

Even starting from $d_K=0$ everywhere, advection across a curved real-fluid isobar generally produces $d_K\neq0$. In inviscid flow at uniform pressure and velocity (with the limiter inactive), $\rho$ and $\rho e$ are advanced prior to redistribution by the exact same linear advection operator. As illustrated by the two-state conservative mixing path in Section~\ref{sec:mixing}, affine combinations of states lying on a curved $(\rho,\rho e)$ isobar depart from that isobar and yield a nonzero element-mean offset $d_K$. Advancing $p$ independently of $E$ relaxes the pointwise EOS closure $\pEoS(\rho_i,e_i)=p_i$ assumed in Section~\ref{sec:conflict}, which is precisely how the present scheme bypasses the tangent-intersection obstruction while conserving $E$. In purely inviscid flow, $(\rho,\bm m,p)$ evolve identically to a pressure-based scheme built from the same subsystem residual.

Finally, applying the discrete integral~\eqref{eq:integral} to Eq.~\eqref{eq:carried-e} links the global EOS energy of the carried state to the conserved total energy,
\begin{equation}\label{eq:carried-global}
\mathcal I(E)=\mathcal I(E^{\rm iso})+\sum_K |K|d_K .
\end{equation}
Denoting the increment over one complete time step by $\Delta$ and substituting Eq.~\eqref{eq:cons-rkB} for $\Delta\mathcal I(E)$ yields the global step energy budget
\begin{equation}\label{eq:carried-balance}
\Delta\mathcal I(E^{\rm iso})
=\Delta t\big(\tfrac16 B_E^{(0)}+\tfrac16 B_E^{(1)}+\tfrac23 B_E^{(2)}\big)
-\sum_K |K|\,\Delta d_K .
\end{equation}
Whenever the combined boundary and source input of energy over the step vanishes, any change in the global energy $\mathcal I(E^{\rm iso})$ implied by the carried state is balanced identically by $-\sum_K|K|\,\Delta d_K$.
\section{Numerical results}\label{sec:results}

This section evaluates the scheme across a hierarchy of one- and two-dimensional benchmarks. Section~\ref{sec:res-1d} verifies pressure equilibrium, discrete conservation, high-order convergence, and finite-amplitude acoustic wave transmission across sharp interfaces in one dimension. Section~\ref{sec:res-viscous} validates the viscous and heat-conduction operators in periodic and wall-bounded flows, Section~\ref{sec:res-2d} examines two-dimensional interfaces, open boundaries, baroclinic wave--droplet interaction, and transcritical shear layers, and Section~\ref{sec:jet} applies the method to a planar cryogenic nitrogen jet. Two baseline formulations implemented in the same solver provide direct comparisons throughout. The fully conservative DGSEM advances $(\rho,\bm{m},E)$ without a limiter using the EOS pressure $\pEoS(\rho,e)$ and thermodynamic sound speed $c$ while sharing all conservative numerical fluxes with the present scheme. The frozen form advances $E_1$ with $\gamma^*$ held fixed at its start-of-step value $\gamma^{*,n}$ across all three Runge--Kutta stages (Section~\ref{sec:accuracy}) and is otherwise identical to the present scheme.

Unless stated otherwise, the working fluid is Peng--Robinson nitrogen at nominal pressure $p_0=\SI{4}{MPa}$, the polynomial degree is $N=3$, time integration uses Eq.~\eqref{eq:rk} at $\mathrm{CFL}=0.4$, and all algorithmic parameters follow Table~\ref{tab:parameters}. Multiplying the physical viscosity $\mu$ and thermal conductivity $\lambda$ by a constant factor $F$ in viscous verification tests is dynamically equivalent, at fixed velocities, to scaling all lengths and times down by $F$ with unscaled transport properties. Pressure and velocity equilibrium errors are reported through the maximum nodal deviations from $p_0$ and $\bm{u}_0$. Solution errors are evaluated as LGL-weighted $L^2$ norms over all nodes, except in the polynomial-interpolated reference comparisons of Sections~\ref{sec:convergence} and~\ref{sec:conduction}, which use unweighted root-mean-square (RMS) norms over the interior nodes of each element. In source-free periodic tests, drifts are relative changes in the discrete integrals~\eqref{eq:integral} of mass, momentum, and total energy. For tests with physical boundaries or volume sources, we subtract the net inward boundary flux and the integral of the volume source, both accumulated with the Runge--Kutta weights in Eq.~\eqref{eq:cons-rkB}, from each integral change. Mass and energy residuals are normalized by the magnitudes of their respective initial totals. The two-dimensional positivity safeguard of Section~\ref{sec:limiter} never activates in any periodic or slot-aligned simulation below, acting only four times during the initial inflow ramp when the intermediate $90\times48$ jet mesh places the discontinuous slot edges inside element interiors.

\subsection{One-dimensional verification}\label{sec:res-1d}

\subsubsection{Advected transcritical droplet}\label{sec:advection}

We begin with the one-dimensional transcritical nitrogen droplet of Xu et al.~\cite{xu2026}, which admits an exact periodic solution and isolates pressure-equilibrium preservation alongside total-energy conservation. On the periodic domain $[0,1]$\,m at uniform pressure $p_0=\SI{4}{MPa}$ and velocity $u_0=\SI{100}{m/s}$, the initial temperature profile is
\begin{equation}\label{eq:droplet}
T(x)=T_g-\frac{T_g-T_l}{2}\Big[\tanh\Big(\frac{x-0.25}{\delta}\Big)+\tanh\Big(\frac{0.75-x}{\delta}\Big)\Big],
\end{equation}
with $T_g=\SI{200}{K}$ and $T_l=\SI{100}{K}$. The exact state translates uniformly at $u_0$ and returns to its initial profile after every period $T_0=\SI{0.01}{s}$. We integrate the Euler equations for $100\,T_0$ on uniform meshes of $K=32$, 64, and 128 elements using the present scheme with the interface limiter active throughout. Alongside the fully conservative DGSEM, we track the implied total energy $\mathcal{I}(E^{\rm iso})$ of a pressure-evolution scheme that advances only $(\rho,\bm{m},p)$ with the discrete pressure equation of the present scheme. Because $(\rho,\bm{m},p)$ decouple from $E$ in inviscid flow (Section~\ref{sec:accuracy}), such a scheme produces identical density, velocity, and pressure fields, whereas its total energy $\mathcal{I}(E^{\rm iso})$ departs from the conserved total $\mathcal{I}(E)$ by $\sum_K|K|d_K$ according to Eq.~\eqref{eq:carried-global}.

\begin{figure}[pos=htbp]
\centering
\includegraphics[width=\textwidth]{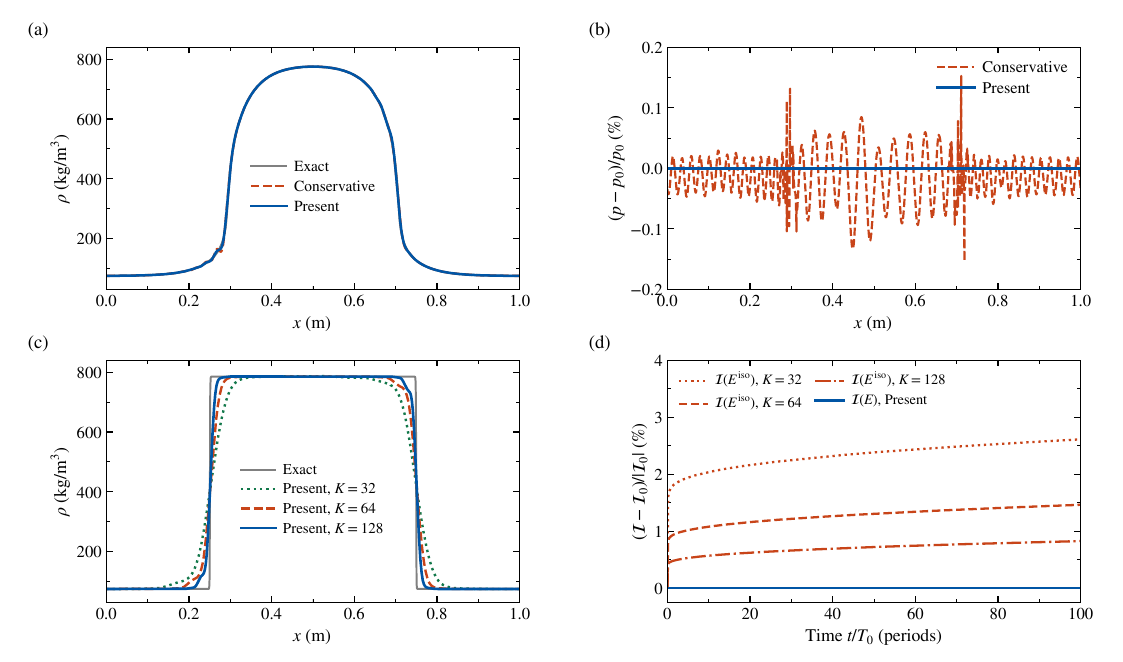}
\caption{Advected transcritical nitrogen droplet at $p_0=\SI{4}{MPa}$ (\SI{100}{K} core inside \SI{200}{K} gas, $u_0=\SI{100}{m/s}$, $N=3$, period $T_0=\SI{0.01}{s}$). (a) Density and (b) normalized pressure deviation after $10\,T_0$ on $K=128$ elements for the smooth interface ($\delta=\SI{0.1}{m}$). (c) Density after $100\,T_0$ on $K=32$, 64, and 128 elements and (d) relative change in total energy over $100\,T_0$ for the sharp interface ($\delta=\SI{0.001}{m}$), comparing the conserved total energy $\mathcal{I}(E)$ of the present scheme against the carried-state energy $\mathcal{I}(E^{\rm iso})$ of a $(\rho,\bm{m},p)$-only formulation.}
\label{fig:droplet}
\end{figure}

For the smooth interface ($\delta=\SI{0.1}{m}$), the initial density rises from \SI{75.1}{kg/m^3} in the gas to \SI{775.3}{kg/m^3} in the droplet core, with its steepest gradient crossing the pseudo-boiling locus at \SI{129.7}{K}. Across all 100 periods on $K=32$, 64, and 128 elements, the present scheme maintains uniform pressure to within $1.5\times10^{-12}\,p_0$, uniform velocity to within $2.9\times10^{-10}$\,m/s, and total energy $\mathcal{I}(E)$ to within $1.9\times10^{-12}$, while the limiter acts on at most $4\times10^{-4}$ elements per step on $K=64$ and $K=128$. On $K=128$ after ten periods, the present scheme follows the exact density profile without disturbing the uniform pressure, whereas the fully conservative DGSEM exhibits spurious pressure oscillations of $\pm0.15\,\%$ and velocity fluctuations of \SI{0.15}{m/s} concentrated near the two pseudo-boiling fronts (Fig.~\ref{fig:droplet}(a), (b)). Over 100 periods, these conservative pressure errors reach $3.6\,\%$ on $K=64$ and $1.0\,\%$ on $K=128$, and on $K=32$ they amplify until negative EOS pressures terminate the run after 27 periods.

Reducing the thickness to $\delta=\SI{0.001}{m}$ creates a sub-element discontinuity ($\delta/h\le0.13$ on all three meshes) across which the density jumps between \SI{74.74}{kg/m^3} and \SI{785.54}{kg/m^3}. On every mesh, the fully conservative DGSEM fails during the very first time step as numerical mixing across the jump drives $\pEoS(\rho,e)$ negative along the isochoric chord of Section~\ref{sec:mixing}, while disabling the limiter in the present scheme causes polynomial undershoots to drive nodal densities nonphysical within three steps. With the interface limiter of Section~\ref{sec:limiter}, the present scheme completes all 100 periods ($7.2\times10^5$ time steps on $K=128$) with smooth transitions (Fig.~\ref{fig:droplet}(c)). The final densities lie in $[74.60,786.78]$, $[74.70,786.04]$, and $[74.72,785.65]$\,kg/m$^3$ on $K=32$, 64, and 128. They leave the initial range $[74.74,785.54]$\,kg/m$^3$ by at most $0.19\,\%$, $0.06\,\%$, and $0.03\,\%$ of the respective bound, which is within the tolerance $\tau_K$ of the indicator. Because the limiter preserves uniform pressure and velocity as well as element mass and momentum, pressure and velocity remain uniform to $5.8\times10^{-12}\,p_0$ and $3.9\times10^{-10}$\,m/s, and $\mathcal{I}(E)$ is conserved to $3.7\times10^{-12}$. In contrast, a $(\rho,\bm{m},p)$-only scheme suffers a systematic upward drift in $\mathcal{I}(E^{\rm iso})$ reaching $2.61\,\%$, $1.46\,\%$, and $0.83\,\%$ after 100 periods on $K=32$, 64, and 128 elements (Fig.~\ref{fig:droplet}(d)), compared with $0.36\,\%$, $0.049\,\%$, and $0.011\,\%$ for $\delta=\SI{0.1}{m}$. In the present scheme, this negative isobaric mixing offset $\delta E_{\rm mix}$ (Section~\ref{sec:mixing}) is absorbed into the element energy defects $d_K<0$, leaving the conserved total energy unaffected.

\subsubsection{Convergence on a smooth transcritical profile}\label{sec:convergence}

We next verify formal spatial and temporal accuracy on a smooth periodic wave, first under pure advection and then with propagating acoustic waves across a spatially and temporally varying $\gamma^*$ field. On $[-1,1]$\,m at initial pressure $p_0=\SI{4}{MPa}$, the temperature $T(x,0)=125+20\sin(\pi x)$\,K crosses the pseudo-boiling temperature twice, spanning densities between \SI{139.3}{kg/m^3} and \SI{745.4}{kg/m^3}, with initial velocity $u(x,0)=u_0+\delta u\sin(\pi x)$ at $u_0=\SI{100}{m/s}$. Enabling the interface limiter on these smooth runs triggers zero limited elements on every mesh $K\ge32$, leaving all convergence rates below identical to the unlimited discretization.

\begin{figure}[pos=htbp]
\centering
\includegraphics[width=\textwidth]{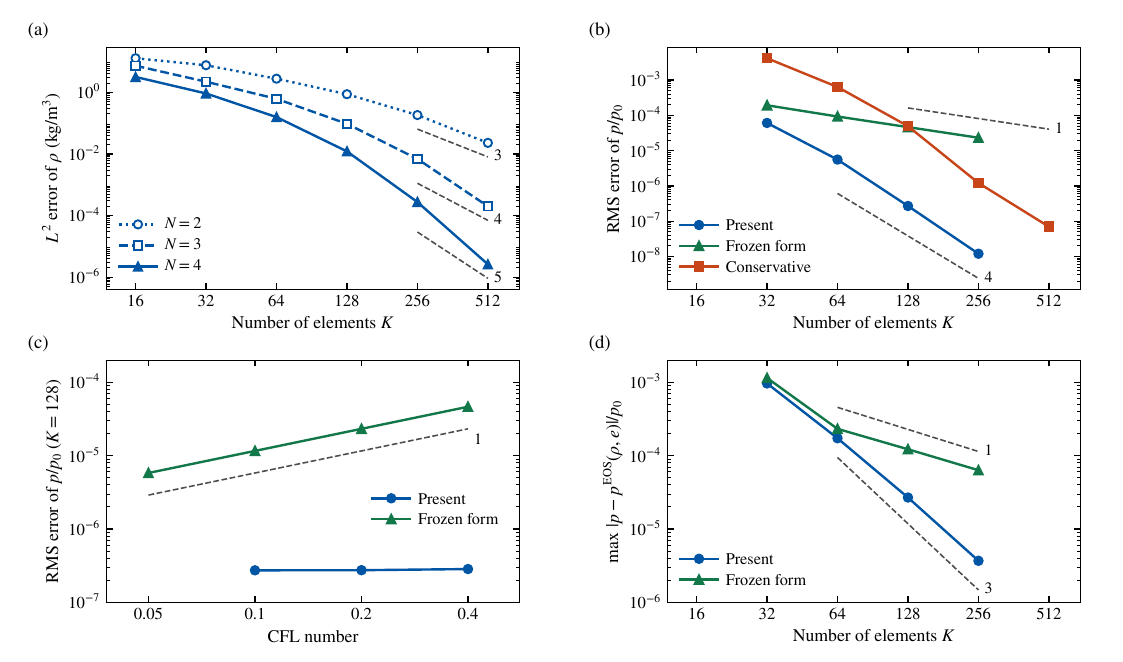}
\caption{Convergence on the smooth transcritical profile $T=125+20\sin(\pi x)$\,K at \SI{4}{MPa} ($u_0=\SI{100}{m/s}$). (a) $L^2$ density error after one advection period ($\delta u=0$) for polynomial degrees $N=2$, 3, and 4, with dashed reference slopes $N+1$. (b) Interior-node RMS pressure error at $t=\SI{0.004}{s}$ in the acoustic test ($\delta u=\SI{5}{m/s}$, $N=3$) relative to the $K=1024$ present-scheme reference (for the conservative baseline on $K=32$ and 64, relative to its own $K=512$ solution). (c) RMS pressure error at $K=128$ versus CFL number. (d) Maximum normalized gap $\max_i|\pEoS(\rho_i,e_i)-p_i|/p_0$ at $t=\SI{0.004}{s}$.}
\label{fig:conv1d}
\end{figure}

For pure advection ($\delta u=0$), the exact solution returns to its initial profile after one period of \SI{0.02}{s}, and pressure and velocity stay uniform to $O(10^{-13}\,p_0)$ and $O(10^{-11}\,\mathrm{m/s})$ on every mesh. Figure~\ref{fig:conv1d}(a) plots the $L^2$ density error for $N=2$, 3, and 4. Coarse meshes show pre-asymptotic rates of 1 to 3 until the steep density gradient near pseudo-boiling is resolved around $K=128$--256, beyond which the convergence rates reach 3.0, 5.1, and 6.7 between $K=256$ and $K=512$, meeting or exceeding $N+1$.

Adding $\delta u=\SI{5}{m/s}$ excites nonlinear acoustic waves across the heterogeneous $\gamma^*$ field, driving pressure variations between $0.956\,p_0$ and $1.054\,p_0$ by $t=\SI{0.004}{s}$. Measured against the $K=1024$ present-scheme reference, the $K=512$ conservative solution agrees to within $2.5\times10^{-6}$\,m/s in velocity and $7\times10^{-8}\,p_0$ in pressure, showing close agreement between the two resolved calculations at this time. Under mesh refinement at fixed $\mathrm{CFL}=0.4$, the present scheme achieves convergence rates of 3.0 to 4.7 in velocity and pressure, with errors 40 to 180 times smaller than those of the fully conservative DGSEM on the same mesh (Fig.~\ref{fig:conv1d}(b)). Conversely, the frozen form degrades to first-order convergence because $\Delta t\propto h$ exposes the $O(\Delta t)$ coefficient-freezing error of Eq.~\eqref{eq:frozen-error}, rendering its $K=256$ error 19 to 32 times larger than even the conservative baseline. Halving the CFL number from 0.4 to 0.1 at fixed $K=128$ confirms the temporal origin of this error (Fig.~\ref{fig:conv1d}(c)), as the frozen-form error halves repeatedly from $4.6\times10^{-5}\,p_0$ to $1.2\times10^{-5}\,p_0$ while the present scheme remains at its spatial error floor of $2.8\times10^{-7}\,p_0$. Isolating temporal errors directly on a uniform-in-$y$ $64\times2$ mesh up to $t=\SI{0.002}{s}$ against a $\mathrm{CFL}=0.05$ reference yields temporal orders of 3.0 to 3.2 for the present scheme, matching the third-order Runge--Kutta integrator, versus first order for the frozen form. Figure~\ref{fig:conv1d}(d) shows that the maximum pressure discrepancy $\max_i|\pEoS(\rho_i,e_i)-p_i|/p_0$, governed to leading order by $|G_i d_K|$ in Eq.~\eqref{eq:carried-p}, decays at rates of 2.5 to 2.9 for the present scheme and at first order for the frozen form, while mass, momentum, and total energy are conserved to within $2\times10^{-14}$ in both.

\subsubsection{Transcritical density wave}\label{sec:densitywave}

To connect directly with conservative pressure-equilibrium flux constructions, we compute the nitrogen density wave that Chan et al.~\cite{chan2026} adapted from Ma et al.~\cite{ma2017}, in which $\rho(x,0)$ varies sinusoidally between 56.9 and \SI{739.1}{kg/m^3} at $p_0=\SI{5}{MPa}$ and $u_0=\SI{100}{m/s}$. On this benchmark, the exact pressure-equilibrium conservative fluxes of Ref.~\cite{chan2026} diverge and require approximate relaxation. Integrating ten periods on $[-1,1]$\,m at $\mathrm{CFL}=0.4$ with $N=3$ ($K=16$, 32) and $N=7$ ($K=8$, 16, matching the resolution of Ref.~\cite{chan2026} on the coarser mesh of each pair), the present scheme holds pressure uniform to $6.3\times10^{-13}\,p_0$, velocity to $2.0\times10^{-11}$\,m/s, and mass and total energy to $1.2\times10^{-13}$ across all four runs, with relative $L^2$ density errors of $1.5\times10^{-5}$ and $9.2\times10^{-7}$ for $N=3$ and $6.8\times10^{-8}$ and $8.5\times10^{-9}$ for $N=7$. Because uniform-pressure advection has $\nabla\cdot\bm{u}=0$, however, a stringent test of compressible wave dynamics requires finite-amplitude pressure disturbances impinging directly on a sharp transcritical interface.

\subsubsection{Acoustic pulse interaction with a sharp transcritical slab}\label{sec:wave-slab}

Inspired by acoustic--interface interaction benchmarks for transcritical real fluids~\cite{ma2017}, we examine the head-on collision of a finite-amplitude compression pulse with a discontinuous cryogenic nitrogen slab at $p_0=\SI{4}{MPa}$ on the periodic domain $[-1,1]$\,m. A stationary liquid-like slab at $T_l=\SI{80}{K}$ ($\rho_l=\SI{910.9}{kg/m^3}$, $\gamma_l^*=122.1$, $c_l=\SI{732}{m/s}$) occupies $x\in(0,0.375)$\,m inside warm nitrogen gas at $T_g=\SI{300}{K}$ ($\rho_g=\SI{45.5}{kg/m^3}$, $\gamma_g^*=1.46$, $c_g=\SI{358}{m/s}$). These two states match the inlet and ambient conditions of the cryogenic jet in Section~\ref{sec:jet}, establishing a density ratio of $20$, a $\gamma^*$ ratio of $84$, and an acoustic impedance ratio $Z_l/Z_g=(\rho_l c_l)/(\rho_g c_g)=41$. Centered at $x_p=\SI{-0.25}{m}$ in the left gas region, a smooth right-going simple compression wave of half-width $\ell_p=\SI{0.06}{m}$ and peak overpressure $0.05\,p_0$,
\begin{equation}\label{eq:wave-slab}
p(x,0)=p_0\left[1+0.05\exp\!\left(-\left(\frac{x-x_p}{\ell_p}\right)^2\right)\right],
\end{equation}
is initialized with $(\rho,u)$ integrated along the exact Peng--Robinson right-going characteristic $\mathrm{d}\rho=c^{-2}\mathrm{d}p$ and $\mathrm{d}u=(\rho c)^{-1}\mathrm{d}p$ from $(p_0,T_g,0)$, yielding a peak velocity perturbation of \SI{12.3}{m/s}. Aligning the initial slab boundaries $x=0$ and $x=\SI{0.375}{m}$ with element faces on dyadic meshes $K\in\{64,128,256,512,2048\}$ isolates the wave--interface collision from start-up projection transients and allows the fully conservative baseline to survive long enough on $K=128$ to reveal its wave-transmission errors (whereas shifting the initial discontinuity into an element interior causes the conservative scheme to fail with negative pressure upon front-interface impact at $t\approx\SI{0.65}{ms}$).

\begin{figure}[pos=htbp]
\centering
\includegraphics[width=\textwidth]{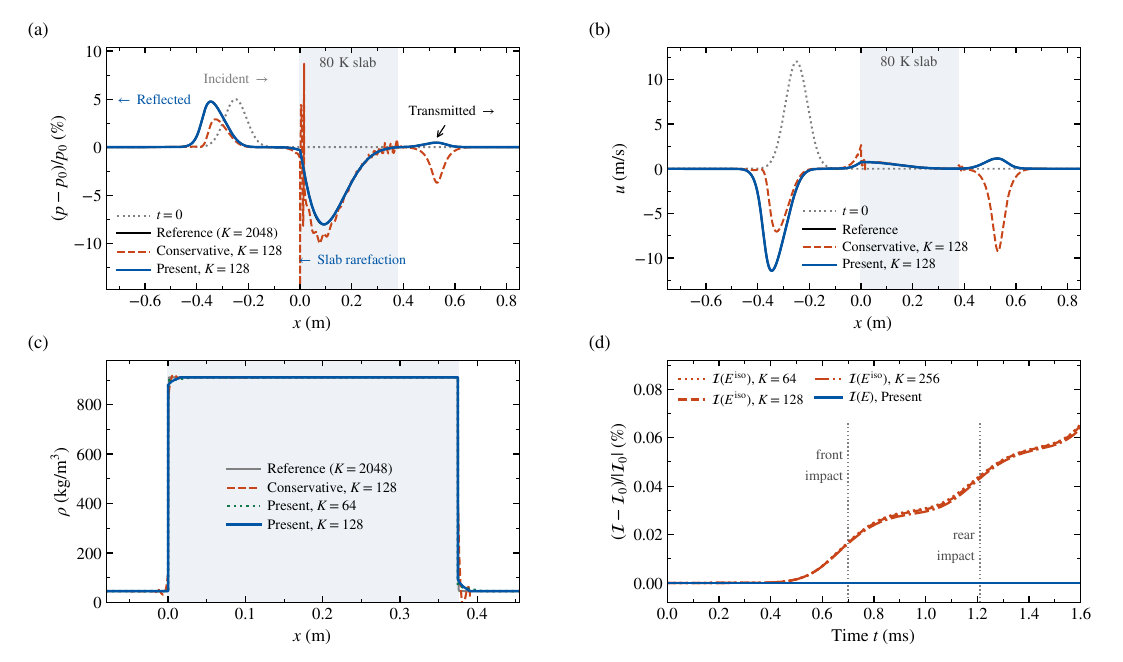}
\caption{Interaction of a right-going $5\,\%$ acoustic compression pulse with a stationary \SI{80}{K} nitrogen slab (shaded, $x\in(0,0.375)$\,m) inside \SI{300}{K} nitrogen at $p_0=\SI{4}{MPa}$ (density ratio 20, impedance ratio 41, $N=3$). (a) Normalized pressure perturbation, (b) velocity, and (c) slab density profile at $t=\SI{1.6}{ms}$, comparing the present scheme and the fully conservative DGSEM against the $K=2048$ reference ($\mathrm{CFL}=0.2$). (d) Relative change in total energy over $[0,1.6]$\,ms, contrasting the conserved total energy $\mathcal{I}(E)$ of the present scheme with the carried-state energy $\mathcal{I}(E^{\rm iso})$ across the front ($t\approx\SI{0.70}{ms}$) and rear ($t\approx\SI{1.21}{ms}$) wave--interface impacts.}
\label{fig:waveslab}
\end{figure}

Figure~\ref{fig:waveslab}(a)--(c) compares the solutions at $t=\SI{1.6}{ms}$, after both primary interface interactions have occurred without periodic wrap-around. When the incident compression pulse strikes the front gas-to-liquid interface $x=0$ at $t\approx\SI{0.70}{ms}$, the 41-fold impedance jump reflects most of the pulse leftward as a steepening compression wave ($+4.75\,\%$ peak at $x\approx\SI{-0.34}{m}$, $u=\SI{-11.4}{m/s}$) while transmitting an amplified compression wave into the dense slab. Upon reaching the rear liquid-to-gas interface $x=\SI{0.375}{m}$ at $t\approx\SI{1.21}{ms}$, the high-to-low impedance jump inverts the internal wave into a leftward-propagating rarefaction ($-8.04\,\%$ trough at $x\approx\SI{0.08}{m}$, remaining safely above $p_c=0.849\,p_0$) and transmits a $+0.48\,\%$ compression pulse ($\SI{1.16}{m/s}$) into the right-hand gas at $x\approx\SI{0.52}{m}$. Already on $K=128$, the present scheme is visually indistinguishable from the $K=2048$ reference across all three wave packets, achieving RMS pressure errors of $1.3\times10^{-4}\,p_0$ on $K=128$ and $1.8\times10^{-5}\,p_0$ on $K=256$ while preserving monotone slab bounds $[45.38,910.92]$\,kg/m$^3$ with fewer than $0.2$ limited elements per step. In stark contrast, isochoric numerical mixing at $x=0$ in the fully conservative DGSEM on $K=128$ triggers nonphysical interface pressure spikes ($+8.7\,\%$ to $-14.4\,\%$) and a $42\,\%$ density undershoot down to \SI{26.2}{kg/m^3}, attenuates the reflected wave amplitude by nearly $40\,\%$, and radiates a spurious wrong-sign rarefaction ($-3.7\,\%$) accompanied by a \SI{-9.2}{m/s} backward suction velocity on the transmitted side. Across the run, the carried-state energy $\mathcal{I}(E^{\rm iso})$ remains flat prior to arrival of the pulse and undergoes two distinct upward steps during the front and rear interface impacts to reach $+0.065\,\%$ at $t=\SI{1.6}{ms}$, whereas the present scheme conserves $\mathcal{I}(E)$ to within $4.5\times10^{-15}$ on all meshes (Fig.~\ref{fig:waveslab}(d)).

\subsection{Viscous validation}\label{sec:res-viscous}

\subsubsection{Interface with heat conduction}\label{sec:conduction}

To verify how Fourier heat conduction drives the carried pressure through the Gr\"uneisen coefficient $G$ in Eq.~\eqref{eq:pvisc}, together with the transport-temperature clamp~\eqref{eq:Ttr} and energy redistribution~\eqref{eq:redistribution}, we advect a transcritical nitrogen slab on $[-1,1]$\,m with viscosity and thermal conductivity active and without interface limiting. Starting from $T(x,0)=125+25\tanh\big(10(|x|-0.5)\big)$\,K (\SI{100}{K} inside $|x|<\SI{0.5}{m}$ and \SI{150}{K} outside) at uniform pressure $p_0=\SI{4}{MPa}$ and velocity $u_0=\SI{50}{m/s}$, the transport coefficients are scaled by $F=10^6$, corresponding by similarity to a \SI{2}{\micro m} domain with physical nitrogen properties. Over $t\in[0,0.02]$\,s, heat conduction across the two pseudo-boiling fronts warms the cold slab and induces thermal expansion with relative velocities $|u-u_0|$ reaching \SI{0.389}{m/s}. We measure interior-node RMS errors against the $K=512$ fully conservative DGSEM reference, which agrees with a $K=1024$ conservative run to within \SI{0.03}{kg/m^3} in density and $3\times10^{-4}$\,K in temperature.

\begin{figure}[pos=htbp]
\centering
\includegraphics[width=\textwidth]{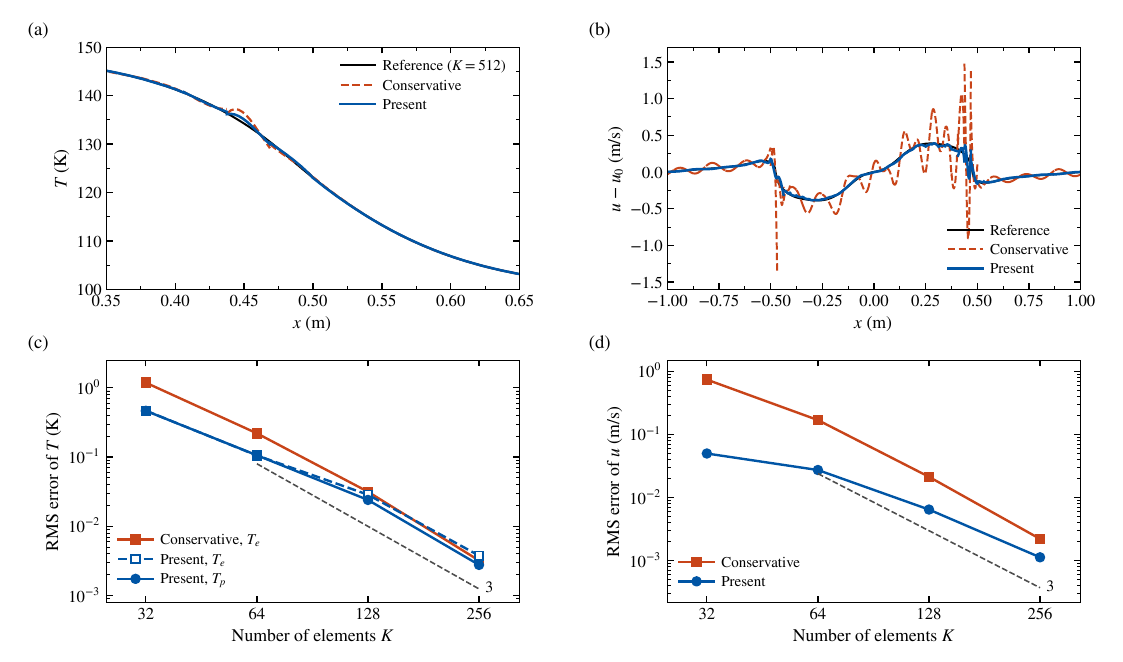}
\caption{Advected transcritical nitrogen slab with viscosity and heat conduction ($F=10^6$, $u_0=\SI{50}{m/s}$, $t=\SI{0.02}{s}$, $N=3$). (a) Temperature near the $x=\SI{0.5}{m}$ interface and (b) thermal-expansion velocity $u-u_0$ on $K=64$ elements ($T_p$ for the present scheme and $T_e$ for the conservative baseline). (c) Interior-node RMS temperature error and (d) RMS velocity error versus element count $K$ relative to the $K=512$ conservative reference, with dashed third-order reference slopes.}
\label{fig:conduction}
\end{figure}

On $K=64$ elements, the present scheme tracks both the reference temperature profile and the \SI{0.39}{m/s} thermal-expansion wave smoothly, whereas the fully conservative DGSEM develops localized thermal wiggles across the pseudo-boiling layer and spurious velocity oscillations up to \SI{1.5}{m/s}, nearly four times the physical expansion speed (Fig.~\ref{fig:conduction}(a), (b)). Under mesh refinement from $K=32$ to $K=256$, both schemes converge toward the reference at approximately third order (Fig.~\ref{fig:conduction}(c), (d)). Across $K=32$ to $K=128$, the temperature errors of the present scheme are 1.1 to 2.5 times smaller than those of the conservative baseline, while its velocity errors are smaller by factors of 15, 6, 3, and 2 across the four meshes ($K=32$--256). The maximum discrepancy $\max_i|T_{p,i}-T_{e,i}|$ decays from \SI{0.82}{K} on $K=32$ to \SI{0.021}{K} on $K=256$, confirming that resolved diffusive mixing generates negligible element energy defects, and total energy is conserved to $O(10^{-14})$. Removing the transport-temperature clamp~\eqref{eq:Ttr} leaves every solution unchanged because $T_e$ remains well within $\pm1\,\%$ of $T_p$, whereas omitting the interior penalty ($\eta=0$) increases the $T_e$ errors by 1.6 to 2.8\,\% on $K=32$--128.

\subsubsection{Heated laminar channel}\label{sec:channel}

The closed heated channel validates isothermal no-slip wall boundary conditions and fixed-volume thermal pressurization against a steady one-dimensional reference. On a two-dimensional domain of height $H=\SI{1}{m}$ between isothermal walls at $y=0$ and $y=H$, periodic in $x$ and discretized with $2\times K_y$ elements ($K_y\in\{8,16,32\}$, $F=10^8$, no limiter), nitrogen is initialized at rest at $p_0=\SI{4}{MPa}$ along the steady conduction profile between \SI{100}{K} ($y=0$) and \SI{140}{K} ($y=H$). At $t=0$, the upper wall temperature is raised impulsively to \SI{150}{K}. Because the channel is closed, conductive heating expands the fluid at fixed total mass and raises the thermodynamic pressure to $1.47\,p_0$ by $t=\SI{0.3}{s}$, spanning densities from \SI{226}{kg/m^3} to \SI{799}{kg/m^3} and directly testing the thermal pressure-rate coupling $G\,W$ in Eq.~\eqref{eq:pvisc}. A second configuration applies a uniform streamwise body force $f=\SI{4e5}{N/m^3}$ to drive variable-property shear flow with viscous heating. Steady reference profiles on 1601 finite-volume points solve $(\mu u')'=-f$ and $(\lambda T')'=-\mu(u')^2$ under the exact initial mass constraint to a relative pressure accuracy of $2\times10^{-6}$.

\begin{figure}[pos=htbp]
\centering
\includegraphics[width=\textwidth]{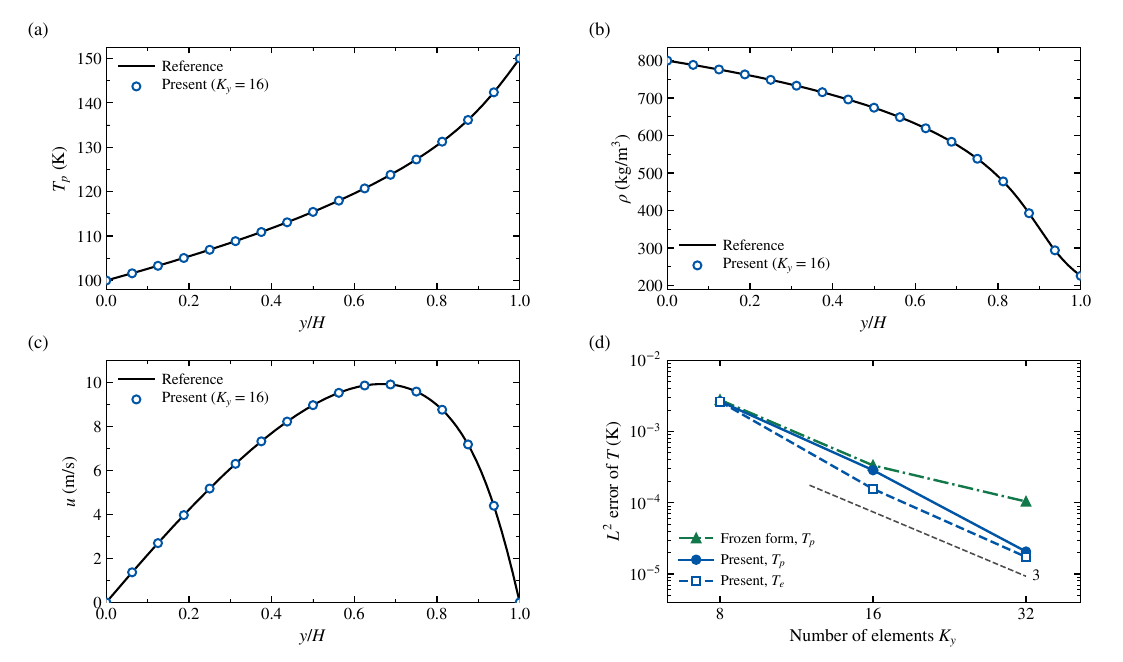}
\caption{Heated laminar transcritical nitrogen channel between isothermal walls at \SI{100}{K} and \SI{150}{K} ($F=10^8$, $t=\SI{0.3}{s}$, $N=3$). (a) Temperature $T_p$ and (b) density across the channel without body force, and (c) streamwise velocity $u$ with body force $f=\SI{4e5}{N/m^3}$, comparing element-boundary nodal values on $K_y=16$ (markers) with the 1601-point steady reference (lines). (d) $L^2$ temperature error without body force versus $K_y$, comparing $T_p$ and $T_e$ of the present scheme against $T_p$ of the frozen form.}
\label{fig:channel}
\end{figure}

Without body force, the $K_y=16$ temperature and density profiles match the steady reference closely (Fig.~\ref{fig:channel}(a), (b)), and both $T_p$ and $T_e$ converge in the $L^2$ norm at rates of 3.2 to 4.1 across $K_y=8$, 16, and 32 (Fig.~\ref{fig:channel}(d)), exceeding the conservative $O(h^{N-1})$ truncation-error bound of Section~\ref{sec:accuracy}. The steady pressure agrees with the reference to within $3.0\times10^{-6}$ on all three meshes, $\max_i|T_{p,i}-T_{e,i}|$ drops from $1.2\times10^{-3}$\,K on $K_y=8$ to $3.4\times10^{-5}$\,K on $K_y=32$, wall heat fluxes match the reference within $1.5\times10^{-5}$, and the wall-flux-compensated mass and energy residuals on $K_y=32$ remain at $7\times10^{-13}$ and $5\times10^{-14}$. Because $\gamma^*$ evolves substantially as the channel pressurizes from $p_0$ to $1.47\,p_0$, the frozen form exhibits noticeable accuracy loss on the finest mesh, where its $L^2$ error in $T_p$ stalls at $1.0\times10^{-4}$\,K (five times larger than the present scheme, Fig.~\ref{fig:channel}(d)) and $\max_i|T_{p,i}-T_{e,i}|$ reaches $6.2\times10^{-4}$\,K, eighteen times that of the present scheme.

With the streamwise body force $f=\SI{4e5}{N/m^3}$, lower viscosity near the heated upper wall skews the velocity peak toward $y/H\approx0.67$ (Fig.~\ref{fig:channel}(c)). Peak velocities of \SI{9.8973}{m/s} on $K_y=8$ and \SI{9.9186}{m/s} on $K_y=16$ agree closely with the reference values (\SI{9.8992}{m/s} and \SI{9.9195}{m/s}), while the $L^2$ velocity error drops by a factor of 19 from $1.7\times10^{-3}$ to $9.1\times10^{-5}$\,m/s. Integrated wall shear stresses balance $-fH$ to within $3\times10^{-5}$, net wall heat losses balance the body-force power $f\int_0^H u\,\mathrm{d}y$, and conservation residuals accounting for wall fluxes and body-force work remain below $2\times10^{-13}$ for mass and energy and $8\times10^{-12}$ for momentum. Finally, disabling the interior penalty ($\eta=0$) causes $L^2$ temperature errors to grow under refinement from $K_y=8$ to $K_y=16$ in both the fully conservative DGSEM ($5.1\times10^{-3}$ to $9.1\times10^{-3}$\,K) and the present scheme ($4.5\times10^{-3}$ to $1.15\times10^{-2}$\,K) due to a stationary \SI{0.02}{K} even--odd sawtooth mode inherent to unpenalized BR1 diffusion on even-degree interfaces (Appendix~\ref{app:viscous}).

\subsection{Two-dimensional verification}\label{sec:res-2d}

\subsubsection{Droplet advection and open boundaries}\label{sec:interfaces2d}

We first verify two-dimensional pressure and velocity equilibrium during curved-interface advection and passage through open boundaries. On the periodic unit square $[0,1]^2$\,m discretized with $16\times16$ elements, a circular nitrogen droplet $T(x,y)=125+25\tanh\big((r-0.25)/\delta\big)$\,K centered at $(0.5,0.5)$\,m (\SI{100}{K} inside radius \SI{0.25}{m} and \SI{150}{K} outside, density ratio 6.2) is advected inviscidly at $p_0=\SI{4}{MPa}$ with interface limiting active. For a smooth rim ($\delta=\SI{0.05}{m}$) advected at $\bm{u}_0=(100,60)$\,m/s to $t=\SI{0.02}{s}$ and at $(250,150)$\,m/s to $t=\SI{0.01}{s}$, pressure stays uniform to $1.6\times10^{-13}\,p_0$ and $8.3\times10^{-13}\,p_0$, velocity to $1.9\times10^{-11}$\,m/s, and mass and energy to $1.0\times10^{-14}$. At $(250,150)$\,m/s, the flow speed of \SI{292}{m/s} exceeds the sound speed of the ambient gas (\SI{227}{m/s}) while remaining subsonic relative to the dense core (\SI{524}{m/s}). Sharpening $\delta$ to $10^{-5}$\,m creates a discontinuous circular jump that causes the unlimited discretization to fail with negative stage pressure or density at the third step for $(100,60)$\,m/s and at the first step for $(250,150)$\,m/s. With the two-dimensional TVB-MC limiter of Section~\ref{sec:limiter}, both runs complete cleanly with zero positivity-safeguard activations, final densities bounded within $[125.9,788.5]$\,kg/m$^3$ (against $[126.4,785.5]$\,kg/m$^3$ initially) with only 2.1 to 4.3 limited elements per step, pressure uniform to $1.5\times10^{-13}\,p_0$ and $8.6\times10^{-13}\,p_0$, and conservation drifts below $7.3\times10^{-15}$.

To test inflow, outflow, and open lateral boundary treatments (Section~S1 of the Supplementary Material), the circular droplet is initialized at $(0.5,0.5)$\,m on $[0,2]\times[0,1]$\,m ($32\times16$ elements) and convected completely out of the domain by $t=\SI{0.03}{s}$. With periodic $y$-boundaries, prescribed \SI{150}{K} inflow at $x=0$ with $\bm{u}_0=(100,0)$\,m/s, and $p_{\rm out}=p_0$ at $x=\SI{2}{m}$, both the smooth ($\delta=\SI{0.05}{m}$) and limited sharp ($\delta=10^{-5}$\,m) droplets exit through the outlet with pressure perturbations no larger than $1.1\times10^{-13}\,p_0$. Imposing oblique flow $\bm{u}_0=(100,60)$\,m/s with open lateral boundaries at $y=0$ and $y=\SI{1}{m}$ directs incoming \SI{150}{K} stream across the left and bottom faces while sweeping the droplet across both the upper open boundary and the right-hand outlet. For both smooth and sharp droplets, pressure stays uniform to $1.6\times10^{-13}\,p_0$, velocity to $4.7\times10^{-12}$\,m/s, and boundary-compensated mass and energy residuals remain below $7.1\times10^{-15}$, leaving pure \SI{150}{K} fluid (\SI{126.44}{kg/m^3}) at every node once the droplet has exited. These equilibrium-interface tests verify pressure and velocity preservation for the open-boundary treatment of Section~\ref{sec:pep}.

\subsubsection{Acoustic wave interaction with a circular droplet}\label{sec:wavedroplet}

Extending the one-dimensional pulse--slab test of Section~\ref{sec:wave-slab} to two dimensions introduces curved wave refraction, diffraction, and baroclinic vorticity production $(\nabla\rho\times\nabla p)/\rho^2$ along oblique density gradients~\cite{terashima2012,ma2017}. On the periodic domain $[0,1.5]\times[0,1.0]$\,m at $p_0=\SI{4}{MPa}$, a circular nitrogen droplet of radius $R_d=\SI{0.15}{m}$ centered at $(0.65,0.50)$\,m is initialized with $T_{\rm drop}(x,y)=\tfrac12(T_g+T_l)+\tfrac12(T_g-T_l)\tanh\big((r-R_d)/\delta\big)$ between $T_l=\SI{100}{K}$ ($\rho_l=\SI{785.5}{kg/m^3}$, $c_l=\SI{523.7}{m/s}$, $\gamma_l^*=53.9$) and $T_g=\SI{200}{K}$ ($\rho_g=\SI{74.7}{kg/m^3}$, $c_g=\SI{290.8}{m/s}$, $\gamma_g^*=1.58$) across a smooth pseudo-boiling rim $\delta=\SI{0.018}{m}$, giving a density ratio of $10.5$ and an impedance ratio of $18.9$. Upstream of the droplet at $x_p=\SI{0.22}{m}$, a planar right-going simple compression wave of half-width $\ell_p=\SI{0.07}{m}$ and amplitude $0.10\,p_0$, $p(x,y,0)=p_0\big[1+0.10\exp\big(-((x-x_p)/\ell_p)^2\big)\big]$, is superposed with its isentropic velocity and temperature perturbations integrated along the gas characteristic from $(p_0,T_g,0)$, producing an initial peak velocity of \SI{18.1}{m/s}. Because the circular transition is resolved smoothly on Cartesian grids without polygonal staircasing, we integrate the inviscid system without interface limiting to $t=\SI{2.10}{ms}$ on $96\times64$ and $192\times128$ elements.

\begin{figure}[pos=htbp]
\centering
\includegraphics[width=\textwidth]{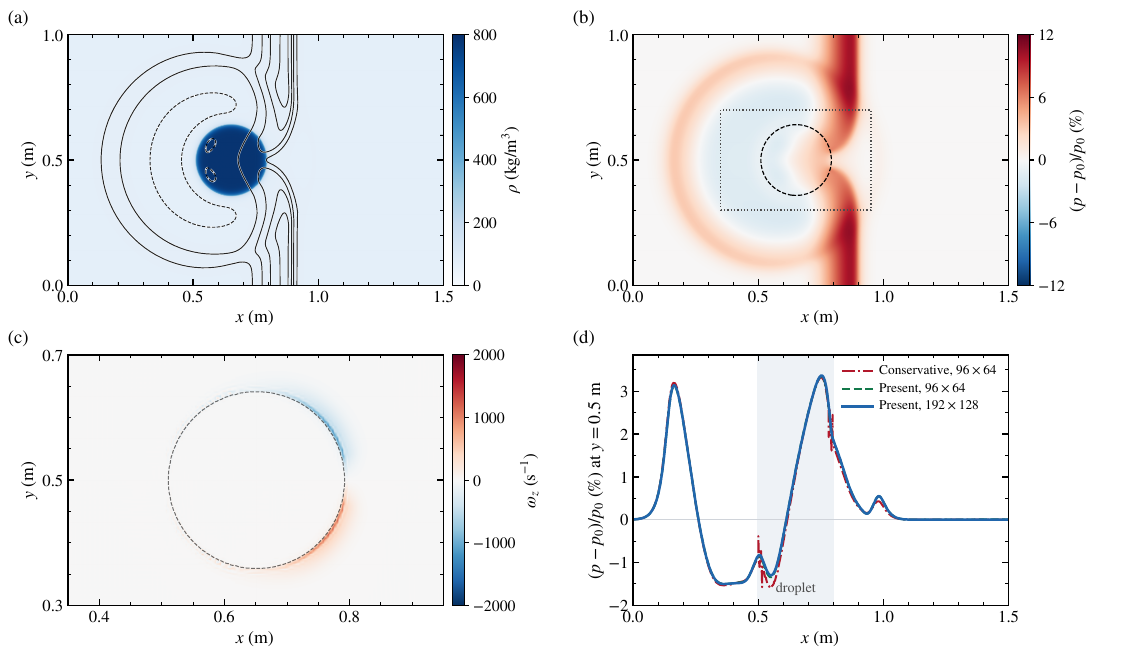}
\caption{Interaction of a planar $10\,\%$ acoustic compression wave with a circular \SI{100}{K} nitrogen droplet (radius \SI{0.15}{m}, rim width $\delta=\SI{0.018}{m}$) inside \SI{200}{K} nitrogen at $p_0=\SI{4}{MPa}$ and $t=\SI{2.10}{ms}$ (density ratio $10.5$, no limiter, $N=3$). (a) Density field on $192\times128$ elements with overlaid pressure-perturbation contours ($-1.4\,\%$ dashed, $2.0$, $4.5$, $7.0$, and $9.5\,\%$ solid). (b) Normalized pressure perturbation $(p-p_0)/p_0$ on $192\times128$ elements with the $\rho=\SI{430}{kg/m^3}$ droplet contour (dashed) and zoom window (dotted). (c) Close-up of the antisymmetric baroclinic vorticity sheets $\omega_z=\partial_x v-\partial_y u$ along the droplet rim on $192\times128$ elements. (d) Horizontal centerline pressure profiles along $y=\SI{0.5}{m}$ comparing the present scheme ($96\times64$ and $192\times128$) against the conservative baseline ($96\times64$).}
\label{fig:wavedrop2d}
\end{figure}

Figure~\ref{fig:wavedrop2d}(a), (b) displays the $192\times128$ wave pattern of the present scheme at $t=\SI{2.10}{ms}$. Impingement on the high-impedance cylinder scatters a cylindrical reflected compression arc ($+3.12\,\%$ on the centerline) followed by a rarefaction wake ($-1.50\,\%$) back into the upstream gas, while the faster sound speed inside the cold droplet accelerates the refracted internal front ($+3.37\,\%$ crest at $x=\SI{0.75}{m}$ and $+0.55\,\%$ transmitted precursor at $x=\SI{0.99}{m}$) ahead of the exterior diffracted flanks ($x\approx\SI{0.86}{m}$, up to $+10.52\,\%$). Along the upper and lower rims where $\nabla\rho$ and $\nabla p$ are misaligned, baroclinic torque deposits smooth, antisymmetric counter-rotating vorticity crescents $\omega_z$ free of grid-aligned oscillations (clockwise negative along the upper flank and counter-clockwise positive along the lower flank, reaching $\pm\SI{1.43e3}{s^{-1}}$ on $192\times128$, Fig.~\ref{fig:wavedrop2d}(c)), accompanied by transverse diffraction speeds up to \SI{12.1}{m/s}. Along the horizontal centerline $y=\SI{0.5}{m}$ (Fig.~\ref{fig:wavedrop2d}(d)), the $96\times64$ and $192\times128$ profiles of the present scheme are virtually indistinguishable and completely smooth across both pseudo-boiling rims, with $\max_i|T_{p,i}-T_{e,i}|$ dropping from \SI{2.02}{K} on $96\times64$ to \SI{0.60}{K} on $192\times128$, density bounded within $[73.86,785.90]$\,kg/m$^3$, $T_p\in[99.99,206.10]$\,K, $\mathcal{I}(E)$ conserved to $8.0\times10^{-16}$, and $\mathcal{I}(E^{\rm iso})$ shifting by only $+2\times10^{-6}$. By contrast, the fully conservative DGSEM on $96\times64$ develops sharp high-frequency pressure spikes across both the upstream ($x=\SI{0.50}{m}$) and downstream ($x=\SI{0.80}{m}$) pseudo-boiling rims (Fig.~\ref{fig:wavedrop2d}(d)), accompanied by a $19\,\%$ density undershoot down to \SI{60.6}{kg/m^3}, spurious hot spots reaching \SI{232.5}{K}, and parasitic vorticity streaks doubling $|\omega_z|_{\max}$ to \SI{2.34e3}{s^{-1}}. When $\delta$ is sharpened further to a sub-element discontinuity ($\delta=\SI{0.004}{m}$ with an $8\,\%$ pulse), the conservative baseline terminates immediately upon impact with negative EOS pressures at $t=\SI{0.91}{ms}$ on $96\times64$ and $t=\SI{1.00}{ms}$ on $144\times96$, whereas the present scheme with the TVB-MC limiter completes $t=\SI{2.10}{ms}$ cleanly on both $96\times64$ and $192\times128$ with zero positivity-safeguard activations.

\subsubsection{Kelvin--Helmholtz double shear layer}\label{sec:shear}

The transcritical double shear layer couples curved pseudo-boiling interfaces with vortical roll-up, intense braid stretching, and variable-property shear and heat conduction. On the periodic unit square $[0,1]^2$\,m discretized with $64\times64$ elements ($256\times256$ LGL nodes) at $p_0=\SI{4}{MPa}$, a cold dense core with $T(x,y,0)=125+25\tanh\big((|y-0.5|-0.25)/d\big)$\,K (\SI{100}{K} and \SI{785.5}{kg/m^3} in $|y-0.5|<0.25$\,m versus \SI{150}{K} and \SI{126.4}{kg/m^3} outside, density ratio 6.2) streams at $u(x,y,0)=-30\tanh\big((|y-0.5|-0.25)/d\big)$\,m/s, perturbed transversely by $v(x,y,0)=A\sin(2\pi x)\big[\exp\big(-((y-0.25)/(2d))^2\big)+\exp\big(-((y-0.75)/(2d))^2\big)\big]$. We examine both resolved diffusive layers without interface limiting ($d=\SI{0.03}{m}$, $A=\SI{2.5}{m/s}$, $F=3\times10^4$ and $10^5$) and a sharp high-Reynolds-number layer with unscaled nitrogen transport properties ($d=\SI{0.003}{m}$, $A=\SI{3.0}{m/s}$, $F=1$) where the TVB-MC limiter is active.

\begin{figure}[pos=htb]
\centering
\includegraphics[width=\textwidth]{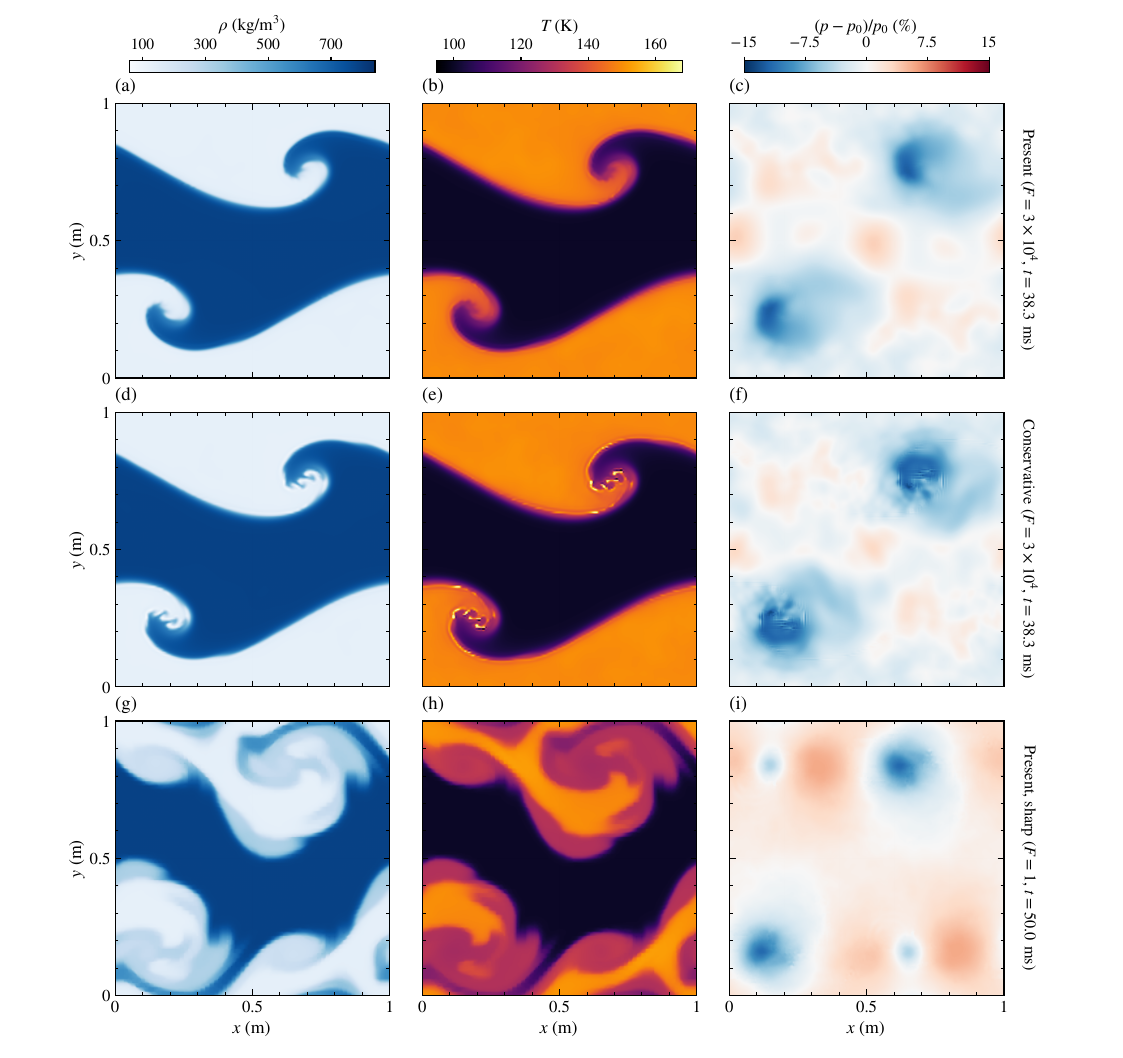}
\caption{Transcritical Kelvin--Helmholtz double shear layer on $64\times64$ cubic elements ($256\times256$ LGL nodes, $N=3$) at $p_0=\SI{4}{MPa}$, showing density (left), temperature ($T_p$ for the present scheme and $T_e$ for the conservative baseline, middle), and normalized pressure deviation (right) on common color scales. (a)--(c) Present scheme and (d)--(f) fully conservative DGSEM for the diffusive shear layer ($d=\SI{0.03}{m}$, $A=\SI{2.5}{m/s}$, $F=3\times10^4$, no limiter) at $t=\SI{38.3}{ms}$, immediately prior to negative-pressure failure of the conservative baseline at $t=\SI{38.57}{ms}$. (g)--(i) Present scheme with the TVB-MC limiter for the sharp real-property shear layer ($d=\SI{0.003}{m}$, $A=\SI{3.0}{m/s}$, $F=1$) at $t=\SI{50.0}{ms}$.}
\label{fig:shear}
\end{figure}

For the diffusive layer at $F=3\times10^4$ without limiting, shear rollup curls both interfaces into asymmetric Kelvin--Helmholtz hooks anchored by low-pressure vortex cores. As strain thins the curling braids, isochoric mixing errors in the fully conservative DGSEM amplify rapidly until negative EOS pressures terminate the run at $t=\SI{38.57}{ms}$. Immediately beforehand at $t=\SI{38.3}{ms}$ (Fig.~\ref{fig:shear}(d)--(f)), the conservative baseline exhibits jagged sawtooth breakdown along the inner vortex hooks, nonphysical hot-spot filaments where $T_e$ spikes to \SI{539.4}{K} (\SI{389}{K} above the warmer stream), density undershoots down to \SI{21.5}{kg/m^3} ($83\,\%$ below the gas stream), and grid-scale pressure checkerboarding down to $-18.6\,\%$. At the exact same instant and resolution without any limiter (Fig.~\ref{fig:shear}(a)--(c)), the present scheme resolves the curling hooks smoothly with zero hot spots or pressure stripes, keeping $p\in[0.876,1.036]\,p_0$ safely above $p_c=0.849\,p_0$, $\rho\in[117.97,786.05]$\,kg/m$^3$ inside the range $[116.46,786.05]$\,kg/m$^3$ spanned by the isentropes of the two streams over these pressures, $T_p\in[99.89,150.74]$\,K, and $\max_i|T_{p,i}-T_{e,i}|=\SI{1.84}{K}$, with mass and energy conserved to $7.5\times10^{-15}$ and $2.6\times10^{-15}$. Beyond $t\approx\SI{42}{ms}$ at $F=3\times10^4$, continued exponential braid thinning eventually under-resolves the unlimited discretization as well, whereas increasing the diffusivity factor to $F=10^5$ keeps the braids resolved without limiting through $t=\SI{40}{ms}$ ($\rho\in[120.3,785.2]$\,kg/m$^3$, $p\in[0.875,0.981]\,p_0$, and $\max_i|T_{p,i}-T_{e,i}|=\SI{1.67}{K}$) and completes $t=\SI{50}{ms}$ with conservation drifts below $9.8\times10^{-15}$.

Replacing $d=\SI{0.03}{m}$ by a sub-element initial thickness $d=\SI{0.003}{m}$ ($d/h=0.19$) with unscaled physical nitrogen viscosity and conductivity ($F=1$) yields an effectively inviscid high-Reynolds-number shear layer in which the conservative baseline fails with negative pressure at $t=\SI{9.86}{ms}$ ($p_{\min}=-0.005\,p_0$, $T_e$ up to \SI{882}{K}). With the TVB-MC limiter active, the present scheme integrates cleanly through $t=\SI{60.0}{ms}$ ($3.78\times10^4$ steps) with zero positivity-safeguard activations and only $199.4$ of the $4096$ elements ($4.9\,\%$) limited per step on average, conserving mass, momentum, and total energy to within $1.3\times10^{-14}$, $4.4\times10^{-13}$, and $7.0\times10^{-14}$. Figure~\ref{fig:shear}(g)--(i) shows the rolled-up state at $t=\SI{50.0}{ms}$, where both interfaces have wound into full multi-turn cat's-eye billows accompanied by secondary vortices and smooth circular low-pressure cores ($-11.7\,\%$) free of interfacial pressure stripes. Across the entire \SI{60}{ms} evolution, pressure remains strictly supercritical ($p\in[0.871,1.071]\,p_0$), while at $t=\SI{50.0}{ms}$ and $t=\SI{60.0}{ms}$ the density stays within $[123.2,786.6]$\,kg/m$^3$ and $[124.4,786.2]$\,kg/m$^3$ and $T_p$ within $[99.9,152.5]$\,K, preserving both stream bounds without smearing the gas-like vortex cores.

\subsection{Transcritical nitrogen jet}\label{sec:jet}

\subsubsection{Configuration}\label{sec:jet-setup}

We apply the method to the planar cryogenic nitrogen jet of Ma et al.~\cite{ma2017}. Nitrogen at $T_j=\SI{80}{K}$ and $p_j=p_0$ issues from a slot of height $h=\SI{1}{mm}$ into quiescent nitrogen at $T_a=\SI{300}{K}$ and $p_0=\SI{4}{MPa}$. The inlet and ambient densities are $\rho_j=\SI{910.9}{kg/m^3}$ and $\rho_a=\SI{45.5}{kg/m^3}$, giving a density ratio of 20 and an acoustic impedance ratio of 41. The physical domain is $[0,L]\times[0,16h]$ with $L=30h$. The slot occupies $|y-8h|<h/2$ on the upstream boundary, with weakly imposed no-slip wall segments on either side. These segments use the interior temperature and viscous energy-flux traces (Supplementary Material, Section~S1.1). The imposed streamwise velocity is uniform across the slot. It rises from rest as $u_{\rm in}(t)=\tfrac12 U[1-\cos(\pi t/\tau)]$ over $\tau=\SI{20}{\micro s}$ and equals $U$ thereafter.

Uniform meshes of $60\times32$, $90\times48$, and $120\times64$ cubic elements give two, three, and four elements per slot height. All present-scheme calculations use the TVB-MC limiter and the physical viscosity and thermal conductivity of nitrogen. At $U=\SI{100}{m/s}$ the slot Reynolds number based on inlet properties is $3.0\times10^5$. The long-time runs use two inlet speeds. The \SI{50}{m/s} jet probes mixing at supercritical pressure. The \SI{100}{m/s} jet retains the benchmark inlet speed and tests the numerical response to larger vortex pressure depressions in an under-resolved shear layer.

\subsubsection{Start-up dynamics}\label{sec:jet-startup}

\begin{figure}[pos=htbp]
\centering
\includegraphics[width=\textwidth]{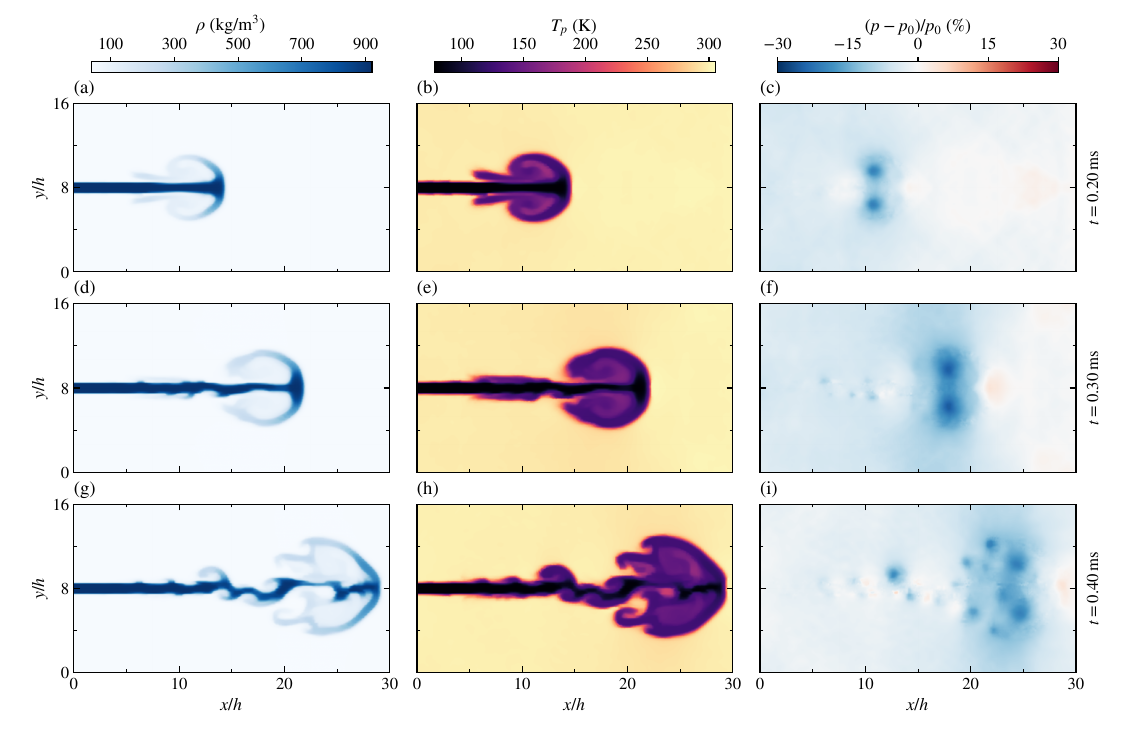}
\caption{Start-up of the planar cryogenic nitrogen jet (\SI{80}{K} at \SI{100}{m/s} into quiescent \SI{300}{K} nitrogen at $p_0=\SI{4}{MPa}$, periodic lateral boundaries, \SI{20}{\micro s} inflow ramp) on $120\times64$ cubic elements ($480\times256$ LGL nodes). Columns show density $\rho$, carried temperature $T_p$, and normalized pressure perturbation $(p-p_0)/p_0$ at (a)--(c) $t=\SI{0.20}{ms}$, (d)--(f) $t=\SI{0.30}{ms}$, and (g)--(i) $t=\SI{0.40}{ms}$.}
\label{fig:jetstartup}
\end{figure}

During start-up, the lateral boundaries are periodic, the pressure prescribed at $x=L$ is $p_0$, and $U=\SI{100}{m/s}$. Figure~\ref{fig:jetstartup} follows the dense jet head as it rolls into a counter-rotating vortex pair. A mushroom-shaped cap is visible by $t=\SI{0.20}{ms}$. Shear-layer waves grow behind the cap as it approaches the outlet near $t=\SI{0.40}{ms}$. The pressure minima follow the vortex cores, while the steep density gradients at the edge of the jet remain free of visible pressure stripes.

We define $x_{\rm head}$ as the furthest downstream position at which $\rho>(\rho_j+\rho_a)/2$. Between the first sampled crossings of $10h$ and $27h$, the head advances at 71.7, 74.7, and \SI{73.9}{m/s} on the three successively finer meshes (Fig.~\ref{fig:jetanalysis}(a)). The two finer meshes agree to about $1\,\%$.

A one-dimensional balance of the axial momentum fluxes in the frame of the head gives $\rho_j(U-V)^2=\rho_a V^2$, or
\begin{equation}\label{eq:head}
V=\frac{U}{1+\sqrt{\rho_a/\rho_j}}=\SI{81.7}{m/s}
\end{equation}
The two finer-grid speeds are about $9$--$10\,\%$ below this estimate. The one-dimensional balance omits the lateral motion visible in the rolling head.

All three present-scheme calculations reach $t=\SI{0.45}{ms}$, with final relative mass and total-energy balance residuals below $2\times10^{-14}$ and $1.2\times10^{-12}$, respectively. On the same $60\times32$ mesh and with the same inlet ramp, the conservative DGSEM baseline, run without an interface limiter, develops a negative EOS pressure at $t=\SI{4.24}{\micro s}$.

\subsubsection{Long-time open-boundary evolution}\label{sec:jet-long}

\begin{figure}[pos=!htbp]
\centering
\includegraphics[width=\textwidth]{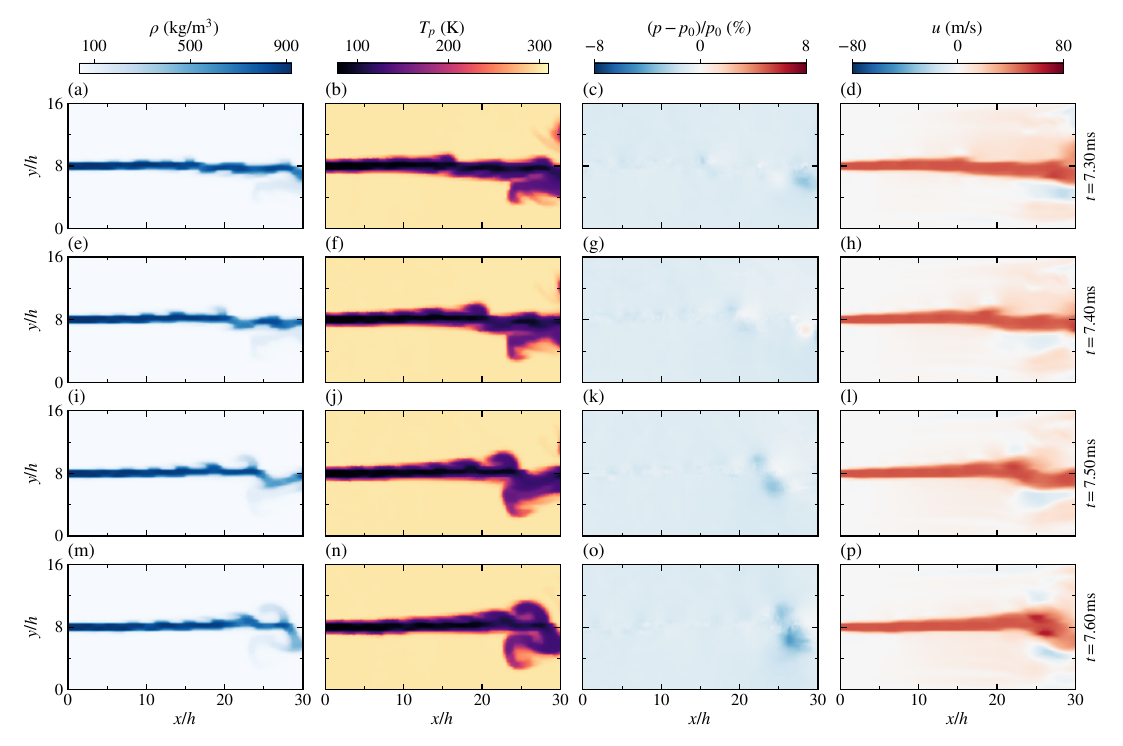}
\caption{Long-time evolution of the \SI{50}{m/s} planar nitrogen jet on $60\times32$ cubic elements in the physical domain, with open lateral boundaries and the slot excitation in Eq.~\eqref{eq:jet-pert}. Columns show density $\rho$, carried temperature $T_p$, pressure perturbation $(p-p_0)/p_0$, and streamwise velocity $u$. Rows show four successive saved fields at $t=7.30$, $7.40$, $7.50$, and \SI{7.60}{ms}, after twelve flow-through times $L/U$. The nominal pressure is $p_0=\SI{4}{MPa}$ and the inlet-to-ambient density ratio is 20.}
\label{fig:jetlong}
\end{figure}

\begin{figure}[pos=htbp]
\centering
\includegraphics[width=\textwidth]{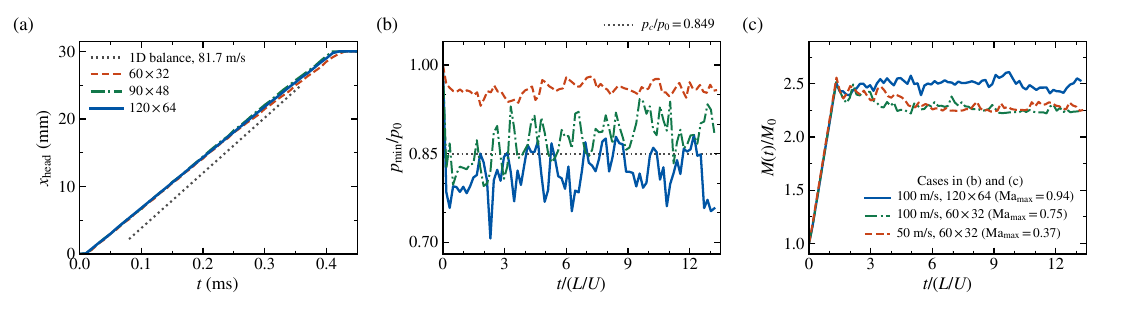}
\caption{Planar nitrogen jet on cubic elements. (a) Start-up head position for $U=\SI{100}{m/s}$ on three meshes. The dotted line gives the momentum-balance slope in Eq.~\eqref{eq:head}. (b) Minimum pressure in the physical domain, normalized by $p_0=\SI{4}{MPa}$, and (c) physical-domain mass relative to the initial ambient mass $M_0$. The histories in (b) and (c) use open boundaries and the two frequencies in Eq.~\eqref{eq:jet-pert}. Time is normalized by $L/U$ for each jet, and the dotted line in (b) marks the critical pressure.}
\label{fig:jetanalysis}
\end{figure}

Open lateral boundaries admit quiescent ambient nitrogen as the jet entrains fluid. A downstream buffer damps outgoing vortices before they reach the fixed-pressure outlet (Supplementary Material, Section~S1.2). To sustain shear-layer roll-up, we prescribe a transverse velocity that vanishes at the slot edges. With $\varepsilon=0.03$ and Strouhal numbers $(\mathrm{St}_1,\mathrm{St}_2)=(0.25,0.42)$, the imposed velocity is
\begin{equation}\label{eq:jet-pert}
v_{\rm in}(y,t)=\frac{\varepsilon}{2}\,u_{\rm in}(t)\cos\!\left(\frac{\pi(y-8h)}{h}\right)\left[\sin\!\left(2\pi\,\mathrm{St}_1\frac{Ut}{h}\right)+\sin\!\left(2\pi\,\mathrm{St}_2\frac{Ut}{h}\right)\right].
\end{equation}
The \SI{50}{m/s} run reaches \SI{8.00}{ms} on $60\times32$ physical elements. The \SI{100}{m/s} runs reach \SI{3.96}{ms} on both $60\times32$ and $120\times64$ elements. These times correspond to $13.3$ and $13.2\,L/U$, respectively. Flow fields and the histories in Fig.~\ref{fig:jetanalysis} refer to the physical domain.

Figure~\ref{fig:jetlong} follows the lower-speed jet over four successive outputs. The cold core remains narrow near the slot. Farther downstream, a deflection of the upper shear layer grows into a roll as it travels towards the outlet, with a pressure minimum and reduced streamwise velocity in the rolled-up region. The corresponding field sequence for the higher-speed jet is given in the Supplementary Material (Fig.~S2).

For the \SI{50}{m/s} jet the minimum recorded pressure is $0.931\,p_0$, above the critical pressure $p_c=0.849\,p_0$, and the peak local Mach number is 0.37 (Fig.~\ref{fig:jetanalysis}(b)). At \SI{100}{m/s}, the pressure minima reach $0.795\,p_0$ and $0.706\,p_0$ on the coarse and fine meshes, with peak recorded Mach numbers of 0.75 and 0.94. The isothermal derivative $(\partial p/\partial\rho)_T$ evaluated at $(\rho,T_p)$ is negative at some nodes at one of the 81 diagnostic times on the coarse mesh and at 11 of 81 on the fine mesh. Section~S2 of the Supplementary Material gives the spatial extent recoverable from the saved fields.

After two flow-through times the mass in the physical domain fluctuates between approximately $2.22$ and $2.61$ times its initial value across the three runs (Fig.~\ref{fig:jetanalysis}(c)). A separate balance covers the entire computational domain, including the buffer. Accounting for the numerical boundary fluxes and the integrated buffer energy source at every Runge--Kutta stage, the magnitudes of the final residuals are at most $3.2\times10^{-13}$ for mass and $3.9\times10^{-11}$ for total energy, relative to their respective initial totals.

\FloatBarrier
\section{Discussion}\label{sec:discussion}

With EOS-consistent data the continuous offset remains zero by Eq.~\eqref{eq:continuous-offset}. At the discrete level, mixing two equal-pressure, equal-velocity states places their conservative average on a chord of the isobar. Holding pressure fixed at the mixed density selects the energy on the isobar itself. Equation~\eqref{eq:mix-defect} quantifies the difference for this two-state example. In the DG method, redistribution represents the difference between the conserved and reconstructed energy densities as $E_i-E_i^{\rm iso}=d_K$ throughout each element. Equation~\eqref{eq:carried-global} identifies the corresponding domain-integrated difference as $\sum_K|K|d_K$. In the inviscid problem the pressure subsystem evolves independently of $E$. For the sharp translating interface on 32 elements, the energy reconstructed from that subsystem drifts by $2.61\,\%$ over 100 periods, while the relative drift of the independently transported energy is at most $3.7\times10^{-12}$ across the three meshes (Section~\ref{sec:res-1d}). The offset also contains spatial, temporal, quadrature, and limiting errors. Interpreting this offset as a physical mixing energy would require separating those numerical contributions.

The resolved tests show how the two energy descriptions approach one another. Refining the acoustic calculation from 32 to 256 elements reduces the maximum nodal difference between the EOS pressure and the carried pressure from $9.7\times10^{-4}\,p_0$ to $3.7\times10^{-6}\,p_0$. Over the same refinement, the maximum $|T_p-T_e|$ in the heat-conduction test falls from \SI{0.82}{K} to \SI{0.021}{K}. In the under-resolved jet, substantial differences persist in the downstream mixing region (Supplementary Material, Fig.~S1). At some nodes the conserved internal energy reaches or falls below the lowest value admitted by the EOS inversion at that density. The reported $T_e=\SI{1}{K}$ marks this inversion limit (Appendix~\ref{app:temperature}). Heat conduction and transport coefficients use $T_{\rm tr}$, bounded to within $1\,\%$ of $T_p$, which limits feedback from these nodes while preserving the conservative energy update.

The physical interpretation of the jet calculations assumes a mechanically stable single-phase EOS branch. A local pressure below $p_c$ can occur in a stable liquid or vapor. A negative $(\partial p/\partial\rho)_T$ identifies a mechanically unstable homogeneous state, while the positive thermal term in Eq.~\eqref{eq:sound} can still give $c^2>0$ and real acoustic speeds. The high-speed fields therefore characterize the numerical response to strong pressure excursions. Predicting phase separation would require a phase-equilibrium or phase-change closure. Extension to shocks would additionally require recovery of the conservative jump conditions.
\section{Conclusions}\label{sec:conclusions}

We developed a high-order discontinuous Galerkin spectral element method that preserves pressure equilibrium exactly and transports total energy conservatively in shock-free transcritical real-fluid flows. For locally conservative nodal DG schemes with pointwise EOS pressure recovery, parallel, distinct tangents on the same isobar preclude a shared, finite, consistent two-point face flux that preserves all advected equilibria. The element balance gives this obstruction at any polynomial degree for any volume discretization. To circumvent this obstruction, we evolve pressure and total energy independently while retaining continuous EOS consistency for smooth solutions on an invertible branch with compatible data. A node-wise double-flux residual preserves uniform pressure and velocity, and the real-fluid Gr\"uneisen coefficient couples viscous heating and heat conduction to pressure. Redistribution preserves the element energy integral and leaves a uniform energy-density offset $E_i-E_i^{\rm iso}=d_K$.

Periodic tests with Peng--Robinson nitrogen confirm pressure and velocity equilibrium and conservation of mass, momentum, and total energy to round-off. After 100 periods of sharp-interface advection, relative drift in the transported total energy remains below $3.7\times10^{-12}$ on all three meshes. The total energy reconstructed from the same pressure-based solution increases by $2.61\,\%$ on the 32-element mesh. Smooth inviscid tests confirm high-order spatial convergence and third-order time accuracy for the pressure subsystem. The acoustic and heat-transfer benchmarks reproduce wave transmission and thermal pressurization, and refinement reduces the measured thermodynamic discrepancies. The cryogenic jets sustain shear-layer roll-up at a density ratio of 20 in simulations spanning over thirteen flow-through times.
 
\appendix
\counterwithin*{equation}{section}
\counterwithin*{figure}{section}
\counterwithin*{table}{section}
\renewcommand{\theequation}{\thesection.\arabic{equation}}
\renewcommand{\thefigure}{\thesection.\arabic{figure}}
\renewcommand{\thetable}{\thesection.\arabic{table}}
\section{Thermodynamic and transport properties of nitrogen}\label{app:thermo}

This appendix collects the thermodynamic and transport relations of nitrogen used in the computations. They are the Peng--Robinson equation of state~\cite{peng1976} with its ideal-gas contribution, the derived quantities $c_v$, $(\partial p/\partial T)_\rho$, $(\partial p/\partial\rho)_T$, $c$, $\gamma^*$ and $G$, the iterations for the temperature, and the transport properties. All thermodynamic quantities are taken per unit mass.

\subsection{Equation of state}\label{app:eos}

The equation of state~\eqref{eq:pr} is evaluated with the parameters~\eqref{eq:pr-ab} and the constants of Table~\ref{tab:appA-constants}. With $a_c=0.457236\,R^2T_c^2/p_c$, so that $a(T)=a_c\,\alpha(T)$, the first and the second temperature derivative of $a$ are used in the forms
\begin{equation}\label{eq:appA-da}
a'(T)=-\frac{a(T)}{T}\,\frac{\kappa\sqrt{T/T_c}}{1+\kappa\big(1-\sqrt{T/T_c}\big)},\qquad
a''(T)=\frac{a_c\,\kappa(1+\kappa)}{2T\sqrt{T\,T_c}},
\end{equation}
which are the exact derivatives of Eq.~\eqref{eq:pr-ab}.

\begin{table}[pos=htbp]
\caption{Constants of nitrogen used in the computations. The critical density is used only in the transport properties.}
\label{tab:appA-constants}
\centering
\begin{tabular}{lll}
\toprule
Quantity & Symbol & Value \\
\midrule
Molar mass & $M$ & \SI{28.0134}{g/mol} \\
Universal gas constant & $R_u$ & \SI{8.314}{J/(mol\,K)} \\
Specific gas constant & $R=R_u/M$ & \SI{296.787}{J/(kg\,K)} \\
Critical temperature & $T_c$ & \SI{126.19}{K} \\
Critical pressure & $p_c$ & \SI{3.3958}{MPa} \\
Acentric factor & $\omega$ & 0.0372 \\
Critical density & $\rho_c$ & \SI{313.3}{kg/m^3} \\
\bottomrule
\end{tabular}
\end{table}

\subsection{Ideal-gas contribution}\label{app:idealgas}

The ideal-gas heat capacity is a polynomial in the NASA seven-coefficient form,
\begin{equation}\label{eq:appA-cp}
\frac{c_p^{\mathrm{ig}}(T)}{R}=A_1+A_2T+A_3T^{2}+A_4T^{3}+A_5T^{4},\qquad c_v^{\mathrm{ig}}=c_p^{\mathrm{ig}}-R,
\end{equation}
and the ideal-gas internal energy in Eq.~\eqref{eq:pr-e} is
\begin{equation}\label{eq:appA-eig}
e^{\mathrm{ig}}(T)=RT\Big(A_1-1+\frac{A_2T}{2}+\frac{A_3T^{2}}{3}+\frac{A_4T^{3}}{4}+\frac{A_5T^{4}}{5}+\frac{A_6}{T}\Big),
\end{equation}
with the coefficients of Table~\ref{tab:appA-nasa}. The constant $A_6$ fixes the reference of the energy and cancels in every difference of energies. The seventh coefficient of the NASA form belongs to the entropy and is not used.

The coefficients are those of nitrogen for the interval from 200 to \SI{1000}{K} in Table~II of McBride et al.~\cite[p.~39]{mcbride1993}. They are used at all temperatures that occur, including the liquid-like states below \SI{200}{K} and the floor temperature of Appendix~\ref{app:temperature}. Below \SI{200}{K} the polynomial is extrapolated, and it gives $c_p^{\mathrm{ig}}/R=3.519$ at \SI{80}{K}, 3.516 at \SI{100}{K} and 3.509 at \SI{150}{K}. These values differ by less than 0.6\,\% from the value $7/2$ of a diatomic ideal gas with frozen vibration.

\begin{table}[pos=htbp]
\caption{Coefficients of the ideal-gas heat capacity~\eqref{eq:appA-cp} and energy~\eqref{eq:appA-eig} of nitrogen~\cite{mcbride1993}.}
\label{tab:appA-nasa}
\centering
\begin{tabular}{c S[table-format=-1.9e-2,group-digits=none] c}
\toprule
Coefficient & {Value} & Unit \\
\midrule
$A_1$ &  3.531005280      & -- \\
$A_2$ & -1.236609870e-4  & \si{K^{-1}} \\
$A_3$ & -5.029994370e-7  & \si{K^{-2}} \\
$A_4$ &  2.435306120e-9  & \si{K^{-3}} \\
$A_5$ & -1.408812350e-12 & \si{K^{-4}} \\
$A_6$ & -1.046976280e3   & \si{K} \\
\bottomrule
\end{tabular}
\end{table}

\subsection{\texorpdfstring{Internal energy, derivatives, speed of sound, $\gamma^*$ and $G$}{Internal energy, derivatives, speed of sound, gamma* and G}}\label{app:derivatives}

With the density function
\begin{equation}\label{eq:appA-Lambda}
\Lambda(\rho)=\frac{1}{2\sqrt2\,b}\,\ln\frac{1+(1-\sqrt2)\,b\rho}{1+(1+\sqrt2)\,b\rho}<0,
\end{equation}
the internal energy~\eqref{eq:pr-e} reads $e(T,\rho)=e^{\mathrm{ig}}(T)+\big(a(T)-T\,a'(T)\big)\,\Lambda(\rho)$, and the isochoric heat capacity is
\begin{equation}\label{eq:appA-cv}
c_v(T,\rho)=\Big(\frac{\partial e}{\partial T}\Big)_{\rho}=c_v^{\mathrm{ig}}(T)-T\,a''(T)\,\Lambda(\rho).
\end{equation}
The partial derivatives of the pressure~\eqref{eq:pr} are
\begin{equation}\label{eq:appA-dp}
\begin{aligned}
\Big(\frac{\partial p}{\partial T}\Big)_{\rho}&=\frac{\rho R}{1-b\rho}-\frac{a'(T)\,\rho^{2}}{1+2b\rho-b^{2}\rho^{2}},\\
\Big(\frac{\partial p}{\partial \rho}\Big)_{T}&=\frac{RT}{(1-b\rho)^{2}}-\frac{2a(T)\,\rho\,(1+b\rho)}{\big(1+2b\rho-b^{2}\rho^{2}\big)^{2}}.
\end{aligned}
\end{equation}
With these derivatives, Eq.~\eqref{eq:sound} gives the speed of sound, and Eq.~\eqref{eq:gamma-G} gives the effective ratio $\gamma^*$ and the Gr\"uneisen coefficient $G$. The implementation evaluates Eq.~\eqref{eq:appA-dp} and $c^2$ in the specific volume $v=1/\rho$, with
\begin{equation*}
\Big(\frac{\partial p}{\partial v}\Big)_T=-\frac{RT}{(v-b)^2}+\frac{2a\,(v+b)}{(v^2+2bv-b^2)^2},\qquad
c^2=v^2\Big[-\Big(\frac{\partial p}{\partial v}\Big)_T+\frac{T}{c_v}\Big(\frac{\partial p}{\partial T}\Big)_v^2\Big],
\end{equation*}
which is Eq.~\eqref{eq:sound} written in $v$. In the scheme, all these quantities are evaluated at $(T_p,\rho)$, where $T_p$ is obtained from the carried pressure by the iteration of Appendix~\ref{app:temperature}, and $\gamma^*$ is formed with the carried pressure $p$ itself. The same holds for the internal energy in the isobaric energy $E^{\rm iso}$ of Eq.~\eqref{eq:redistribution}.

Since $a''>0$ and $\Lambda<0$, the departure part of $c_v$ in Eq.~\eqref{eq:appA-cv} is positive, and $c_v>c_v^{\mathrm{ig}}>0$ at the temperatures considered. The internal energy is therefore strictly increasing in $T$ at fixed density. For $0<b\rho<1$, Eq.~\eqref{eq:appA-dp} also gives $(\partial p/\partial T)_\rho>0$ whenever $a'(T)\le0$. For nitrogen this condition holds for $T\le(1+1/\kappa)^2T_c$, giving $G>0$ wherever $c_v>0$ on this branch.

At the critical point $(\partial p/\partial\rho)_T=0$, and Eq.~\eqref{eq:sound} gives $\gamma^*=T(\partial p/\partial T)_\rho^2/(\rho p c_v)$. A large $c_v$ can thus give an acoustic ratio close to or below one if the other factors remain finite and $\rho p$ stays positive. The implementation does not test the sign of $(\partial p/\partial\rho)_T$. Where $(\partial p/\partial\rho)_T<0$, in the region where the single-phase equation of state is mechanically unstable (Section~\ref{sec:discussion}), $c^2$ can remain positive. The scheme requires $p>0$ and $c^2>0$ at every node (Section~\ref{sec:properties}), and a computation is stopped if a nodal density or pressure is not positive.

The implementation adds the viscous contribution~\eqref{eq:pvisc} through the rate of the auxiliary energy,
\begin{equation}\label{eq:appA-viscous}
\dot E_{1,i}\mathrel{+}=\bm{u}_i\cdot\bm{f}_{v,i}+\frac{G_i}{\gamma^*_i-1}\big(W_i-\bm{u}_i\cdot\bm{f}_{v,i}\big),\qquad
\dot{\bm{m}}_i\mathrel{+}=\bm{f}_{v,i},
\end{equation}
and Eq.~\eqref{eq:prate} then gives exactly $\dot p_i\mathrel{+}=G_i\big(W_i-\bm{u}_i\cdot\bm{f}_{v,i}\big)$. A body force $\bm{f}$ adds $\bm{f}$ to $\dot{\bm{m}}$ and its work $\bm{f}\cdot\bm{u}$ to both $\dot E$ and $\dot E_1$, which leaves $\dot p$ unchanged. The implementation forms $E_1$ and $G/(\gamma_i^*-1)$ explicitly and stops the computation if $\gamma^*\le1$ at a node.

Eliminating $E_1$ gives a pressure residual with a continuous limit at $\gamma_i^*=1$. Equation~\eqref{eq:pvol} exhibits the cancellation in the volume. At a face, $\mathcal H$ in Eq.~\eqref{eq:hllc-energy} is affine in its energy arguments for fixed primitive states and wave speeds. Multiplying by $\gamma_M^*-1$ in the pressure residual replaces each auxiliary energy by the finite product $(\gamma_M^*-1)E_{1,K}^{(M)}=p_K+(\gamma_M^*-1)\rho_K|\bm u_K|^2/2$. The remaining face terms are already finite, as is the dissipative contribution~\eqref{eq:pvisc}. These expressions also apply for $0<\gamma^*<1$.

\subsection{Temperature from density and pressure or energy}\label{app:temperature}

The temperature $T_p=T(\rho,p)$ is computed at every node and stage by the Newton iteration
\begin{equation}\label{eq:appA-newton-p}
T^{(k+1)}=T^{(k)}-\frac{p^{\mathrm{PR}}\big(T^{(k)},\rho\big)-p}{(\partial p/\partial T)_\rho\big(T^{(k)},\rho\big)},
\end{equation}
where $p^{\mathrm{PR}}(T,\rho)$ denotes the right-hand side of Eq.~\eqref{eq:pr}. The iteration starts from the value of $T_p$ at the same node in the previous evaluation. A non-positive iterate is replaced by half of the preceding iterate. The iteration returns $T^{(k+1)}$ as soon as the correction is smaller than $10^{-11}\,T^{(k+1)}$, and it is limited to 40 iterations. Without convergence, a second Newton iteration on the same equation is started from the ideal-gas estimate $p/(\rho R)$. As long as a new iterate is not positive, its step is halved, at most ten times, after which the iteration stops. The fallback returns the last iterate when $|p^{\mathrm{PR}}-p|\le\SI{e-6}{Pa}$, the derivative is too small, the positivity safeguard ends the search, or 50 iterations have been used. The implementation does not flag a return that misses the residual tolerance.

The temperature $T_e=T(\rho,e)$ of the conserved state, with $e$ from Eq.~\eqref{eq:closure}, is computed by the analogous iteration
\begin{equation}\label{eq:appA-newton-e}
T^{(k+1)}=T^{(k)}-\frac{e\big(T^{(k)},\rho\big)-e}{c_v\big(T^{(k)},\rho\big)},
\end{equation}
started from the previous nodal value of $T_e$, with the same safeguard, tolerance and limit of 40 iterations. If it does not converge and $e\le e(T_{\rm floor},\rho)$ with $T_{\rm floor}=\SI{1}{K}$, the solver returns $T_{\rm floor}$. Since $c_v>0$, $e(T_{\rm floor},\rho)$ is the lowest energy that the equation of state attains at this density for $T\ge T_{\rm floor}$. The floor value thus marks a conserved energy at or below the lowest energy of the equation of state at the nodal density. This happens in numerically mixed regions (Section~\ref{sec:discussion}). Otherwise a second iteration is started from \SI{150}{K}, with the derivative replaced by a central difference with an increment of \SI{e-3}{K}. It stops when $|e(T,\rho)-e|\le\SI{e-6}{J/kg}$ or after 50 iterations, replaces a negative iterate by \SI{e-6}{K}, and does not check convergence. Equation~\eqref{eq:Ttr} limits the temperature supplied to the transport terms to within $1\,\%$ of $T_p$. Checks on the saved jet states are reported in Section~S2 of the Supplementary Material.

The density of initial and boundary states given by their temperature and pressure is obtained from the equation of state. The density wave of Section~\ref{sec:densitywave}, whose initial density is prescribed, takes its initial temperature from the second iteration for $T(\rho,p)$ described above. With $v=1/\rho$, Eq.~\eqref{eq:pr} is the cubic
\begin{equation}\label{eq:appA-cubic}
p\,v^{3}+(pb-RT)\,v^{2}+\big(a-3pb^{2}-2bRT\big)\,v+\big(pb^{3}+b^{2}RT-ab\big)=0,
\end{equation}
which is solved in closed form. Where the cubic has a single real root, this root is computed with Cardano's formula. This is the case for all states that the computations of Section~\ref{sec:results} prescribe by temperature and pressure, between 80 and \SI{300}{K} at \SI{4}{MPa} and between 100 and \SI{150}{K} at the pressure of about \SI{5.9}{MPa} of the reference solution of the channel (Section~\ref{sec:channel}). A pressure above the critical pressure does not guarantee a single real root. At \SI{4}{MPa}, the cubic has three real roots above \SI{327.1}{K}, two of them below $v=b$. This concerns the isobar of Section~\ref{sec:isobar} at densities below \SI{41.4}{kg/m^3}.
Where the cubic has three real roots, they are computed in trigonometric form, and the root with $v>b$ is returned. Should more than one root lie above $b$, the one with the lowest Gibbs energy is returned. This requires a subcritical pressure and does not occur for any state prescribed in Sections~\ref{sec:conflict} and~\ref{sec:results}.

\subsection{Transport properties}\label{app:transport}

The viscosity and the thermal conductivity follow the generalized correlations of Chung et al.~\cite{chung1988} for dense fluids, with the collision integral of Neufeld et al.~\cite{neufeld1972}. The dipole moment and the association factor of the correlations are set to zero for nitrogen. The properties are evaluated at $(T_{\rm tr},\rho)$ once per time step (Sections~\ref{sec:time} and~\ref{sec:defect}). In some verification cases of Section~\ref{sec:results}, they are multiplied by a constant factor.

\begin{table}[pos=htbp]
\caption{Coefficients $C_i=C_i^{(0)}+C_i^{(1)}\,\omega$ of the viscosity, $C^{\mu}_i$ in Eq.~\eqref{eq:appA-mu}, and of the thermal conductivity, $C^{\lambda}_i$ in Eq.~\eqref{eq:appA-lambda}.}
\label{tab:appA-chung}
\centering
\sisetup{group-digits=none}
\begin{tabular}{c S[table-format=-2.5] S[table-format=-3.4] S[table-format=-2.5] S[table-format=-3.5]}
\toprule
$i$ & {$C^{\mu,(0)}_i$} & {$C^{\mu,(1)}_i$} & {$C^{\lambda,(0)}_i$} & {$C^{\lambda,(1)}_i$} \\
\midrule
 1 &  6.324    &  50.412    &  2.4166  &  0.74824 \\
 2 & {$1.210\times10^{-3}$} & {$-1.154\times10^{-3}$} & -0.50924 & -1.5094 \\
 3 &  5.283    & 254.209    &  6.6107  &  5.6207  \\
 4 &  6.623    &  38.096    & 14.543   & -8.9139  \\
 5 & 19.745    &   7.630    &  0.79274 &  0.82019 \\
 6 & -1.900    & -12.537    & -5.8634  & 12.801   \\
 7 & 24.275    &   3.450    & 91.089   & 128.11   \\
 8 &  0.7972   &   1.1170   &          &          \\
 9 & -0.2382   &   0.0677   &          &          \\
10 &  0.06863  &   0.3479   &          &          \\
\bottomrule
\end{tabular}
\end{table}

The correlations use the molar mass $M$ in g/mol and the critical molar volume $V_c=1000\,M/\rho_c$ in cm$^3$/mol, with $\rho_c$ in kg/m$^3$ from Table~\ref{tab:appA-constants} rather than from the Peng--Robinson equation. With the density $\rho$ in kg/m$^3$, the correlations are built from
\begin{equation}\label{eq:appA-chung}
\begin{aligned}
&T^{\star}=1.2593\,\frac{T}{T_c},\qquad
F_c=1-0.2756\,\omega,\\
&\Omega_v=1.16145\,(T^{\star})^{-0.14874}+0.52487\exp(-0.77320\,T^{\star})\\
&\qquad\quad+2.16178\exp(-2.43787\,T^{\star}),\\
&\hat\rho=\frac{\rho\,V_c}{6000\,M},\qquad
\Gamma_1=\frac{1-\tfrac12\hat\rho}{(1-\hat\rho)^{3}},\\
&\Gamma_2(C)=\frac{C_1\big(1-\exp(-C_4\hat\rho)\big)/\hat\rho+C_2\,\Gamma_1\exp(C_5\hat\rho)+C_3\,\Gamma_1}{C_1C_4+C_2+C_3},
\end{aligned}
\end{equation}
where $C$ stands for the coefficients $C^{\mu}_i$ of the viscosity or $C^{\lambda}_i$ of the thermal conductivity. The viscosity is
\begin{equation}\label{eq:appA-mu}
\begin{aligned}
\mu^{\star\star}&=C^{\mu}_7\,\hat\rho^{2}\,\Gamma_2(C^{\mu})\exp\!\Big(C^{\mu}_8+\frac{C^{\mu}_9}{T^{\star}}+\frac{C^{\mu}_{10}}{(T^{\star})^{2}}\Big),\\
\mu^{\star}&=\frac{\sqrt{T^{\star}}}{\Omega_v}\,F_c\Big(\frac{1}{\Gamma_2(C^{\mu})}+C^{\mu}_6\,\hat\rho\Big)+\mu^{\star\star},\\
\mu&=36.344\,\mu^{\star}\,\frac{\sqrt{M\,T_c}}{V_c^{2/3}}\times10^{-7}\,\si{Pa.s}.
\end{aligned}
\end{equation}
The thermal conductivity is built on the low-pressure viscosity
\begin{equation}\label{eq:appA-mu0}
\mu^{\circ}=40.785\,\frac{F_c\sqrt{M\,T}}{V_c^{2/3}\,\Omega_v}\times10^{-7}\,\si{Pa.s}
\end{equation}
and reads, with $M'=M/1000$ in kg/mol,
\begin{equation}\label{eq:appA-lambda}
\lambda=\frac{31.2\,\mu^{\circ}\,\Psi}{M'}\Big(\frac{1}{\Gamma_2(C^{\lambda})}+C^{\lambda}_6\,\hat\rho\Big)+Q_\lambda\,C^{\lambda}_7\,\hat\rho^{2}\sqrt{\frac{T}{T_c}}\;\Gamma_2(C^{\lambda})\quad\si{W/(m.K)},
\end{equation}
where
\begin{equation}\label{eq:appA-psi}
\begin{aligned}
&\Psi=1+\alpha_\lambda\,\frac{0.215+0.28288\,\alpha_\lambda-1.061\,\beta_\lambda+0.26665\,Z_\lambda}{0.6366+\beta_\lambda Z_\lambda+1.061\,\alpha_\lambda\beta_\lambda},\\
&\alpha_\lambda=\frac{c_v^{\mathrm{ig}}(T)}{R}-\frac32,\qquad
\beta_\lambda=0.7862-0.7109\,\omega+1.3168\,\omega^{2},\\
&Z_\lambda=2+10.5\Big(\frac{T}{T_c}\Big)^{2},\qquad
Q_\lambda=3.586\times10^{-3}\,\frac{\sqrt{T_c/M'}}{V_c^{2/3}},
\end{aligned}
\end{equation}
and $c_v^{\mathrm{ig}}$ is that of Eq.~\eqref{eq:appA-cp}. The coefficients are $C_i=C_i^{(0)}+C_i^{(1)}\,\omega$ with the values of Table~\ref{tab:appA-chung}.
\section{Fluxes and viscous operators}\label{app:fluxes}

This appendix gives the volume and face terms of Sections~\ref{sec:volume} and~\ref{sec:interface} in the two-dimensional form in which they are implemented, the HLLC flux, and the viscous operators of Section~\ref{sec:viscous}.

\subsection{Two-point fluxes in two dimensions}\label{app:twopoint}

The volume terms act along the grid lines of an element. On a line in the coordinate direction $d\in\{x,y\}$, let $u_n$ be the velocity component along $d$ and $u_t$ the other component, and let $m_n$ and $m_t$ be the corresponding momentum components. In the $x$-direction, $(u_n,u_t)=(u,v)$ and $(m_n,m_t)=(m_x,m_y)$. In the $y$-direction, $(u_n,u_t)=(v,u)$ and $(m_n,m_t)=(m_y,m_x)$. For two nodes $i$ and $j$ on the line, with $\{a\}$ and $\rho e$ as in Section~\ref{sec:volume}, the two-point fluxes are
\begin{equation}\label{eq:appB-twopoint}
\begin{aligned}
f^{\rho}_{ij}&=\{\rho\}\{u_n\},\\
f^{m_n}_{ij}&=f^{\rho}_{ij}\{u_n\}+\{p\},\\
f^{m_t}_{ij}&=f^{\rho}_{ij}\{u_t\},\\
f^{E_1,(i)}_{ij}&=\tfrac12f^{\rho}_{ij}\,\bm{u}_i\cdot\bm{u}_j+\frac{\{p\}\{u_n\}}{\gamma^*_i-1}+\tfrac12\big(p_iu_{n,j}+p_ju_{n,i}\big),\\
f^{E}_{ij}&=\tfrac12f^{\rho}_{ij}\,\bm{u}_i\cdot\bm{u}_j+\{\rho e\}\{u_n\}+\tfrac12\big(p_iu_{n,j}+p_ju_{n,i}\big).
\end{aligned}
\end{equation}
For $j=i$, they reduce to the physical fluxes
\begin{equation}\label{eq:appB-physical}
\begin{gathered}
f^{\rho}=\rho u_n,\qquad f^{m_n}=\rho u_n^{2}+p,\qquad f^{m_t}=\rho u_nu_t,\\
f^{E}=u_n(E+p),\qquad f^{E_1}=u_n(E_1+p),
\end{gathered}
\end{equation}
where $E_1$ is formed by Eq.~\eqref{eq:E1} with the $\gamma^*$ of the node.

Let $(i,j)$ index the nodes of an element in $x$ and $y$, and let $f^{\phi}_x$ and $f^{\phi}_y$ denote the fluxes~\eqref{eq:appB-twopoint} in the $x$- and the $y$-direction, with $m_x$ and $m_y$ assigned to $m_n$ and $m_t$ as above. The volume part of the rate of $\phi\in\{\rho,m_x,m_y,E_1,E\}$ at node $(i,j)$ is
\begin{equation}\label{eq:appB-vol}
\dot\phi^{\,\rm vol}_{ij}=-\frac{2}{h_x}\sum_{m=0}^{N}2D_{im}\,f^{\phi}_x\big(\bm{U}_{ij},\bm{U}_{mj}\big)-\frac{2}{h_y}\sum_{m=0}^{N}2D_{jm}\,f^{\phi}_y\big(\bm{U}_{ij},\bm{U}_{im}\big).
\end{equation}
For $\phi=E_1$, both directions use the $\gamma^*_{ij}$ of the node being updated.

The implementation forms the pressure rate by Eq.~\eqref{eq:prate} from the rates of $\rho$, $\bm{m}$ and $E_1$, which include the face terms of~Appendix~\ref{app:interfaceflux}, and the viscous terms add Eq.~\eqref{eq:pvisc}. The computation of Section~\ref{sec:volume} applies in each direction, and the tangential terms cancel in the same way as the kinetic-energy terms. The volume part of the pressure rate therefore equals
\begin{equation}\label{eq:appB-pvol}
\begin{aligned}
\dot p^{\,\rm vol}_{ij}={}&-\frac{2}{h_x}\sum_{m=0}^{N}\Big[2D_{im}\{p\}\{u\}+\big(\gamma^*_{ij}-1\big)\,p_{ij}D_{im}u_{mj}\Big]\\
&-\frac{2}{h_y}\sum_{m=0}^{N}\Big[2D_{jm}\{p\}\{v\}+\big(\gamma^*_{ij}-1\big)\,p_{ij}D_{jm}v_{im}\Big],
\end{aligned}
\end{equation}
where the means are taken over the node pairs $(i,j),(m,j)$ in the first sum and $(i,j),(i,m)$ in the second. This is Eq.~\eqref{eq:pvol} in two dimensions.

\subsection{Face flux}\label{app:interfaceflux}

At a face between a left state $L$ and a right state $R$, with $u_L$ and $u_R$ the velocity components normal to the face, the HLLC solver~\cite{toro1994,toro2009} uses the wave speeds
\begin{equation}\label{eq:hllc-speeds}
\begin{aligned}
&S_L=\min\big(u_L-a_L,\;u_R-a_R\big),\qquad S_R=\max\big(u_L+a_L,\;u_R+a_R\big),\\
&a_K=\sqrt{\gamma^*_Kp_K/\rho_K},\\
&S^*=\frac{p_R-p_L+\rho_Lu_L(S_L-u_L)-\rho_Ru_R(S_R-u_R)}{\rho_L(S_L-u_L)-\rho_R(S_R-u_R)} .
\end{aligned}
\end{equation}
The mass and normal-momentum fluxes $F^{\rho}$ and $F^{m}$ are the standard HLLC fluxes with these speeds, and the tangential momentum flux is $F^{\rho}u_{t,K}$, with $K=L$ if $S^*\ge0$ and $K=R$ otherwise. The energy-like components differ only in the variable that is fluxed. For a pair of values $X_L$, $X_R$, let
\begin{equation}\label{eq:hllc-energy}
\mathcal{H}[X]=\begin{cases}
u_L(X_L+p_L), & 0\le S_L,\\
u_L(X_L+p_L)+S_L\big(X^*_L-X_L\big), & S_L<0\le S^*,\\
u_R(X_R+p_R)+S_R\big(X^*_R-X_R\big), & S^*<0<S_R,\\
u_R(X_R+p_R), & S_R\le0,
\end{cases}
\end{equation}
with
\begin{equation}\label{eq:hllc-star}
X^*_K=\frac{S_K-u_K}{S_K-S^*}\Big[X_K+\rho_K(S^*-u_K)\Big(S^*+\frac{p_K}{\rho_K(S_K-u_K)}\Big)\Big].
\end{equation}
The total-energy flux is $F^{E}=\mathcal{H}[E]$, and the two auxiliary-energy fluxes~\eqref{eq:double-flux} are $\mathcal{H}[E_1^{(L)}]$ and $\mathcal{H}[E_1^{(R)}]$. In two dimensions, these formulas apply with the velocity components normal to the face, as follows.

At a face normal to the direction $d$, let $L$ be the last node of the element on the side of smaller $d$ and $R$ the first node of the element on the other side. For $K\in\{L,R\}$, let $u_{n,K}$ and $u_{t,K}$ be the velocity components of the state $K$ normal and tangential to the face. The normal component $u_{n,K}$ is the velocity $u_K$ of Eqs.~\eqref{eq:hllc-speeds} and~\eqref{eq:hllc-energy}, and the auxiliary energies $E^{(M)}_{1,K}$, $M\in\{L,R\}$, of Eq.~\eqref{eq:double-flux} contain the kinetic energy with $|\bm{u}_K|^2=u_{n,K}^2+u_{t,K}^2$.

One set of wave speeds $S_L$, $S_R$ and $S^*$ is computed by Eq.~\eqref{eq:hllc-speeds}, and with it the star states of both sides. With the factor
\begin{equation}\label{eq:appB-chi}
\chi_K=\frac{S_K-u_{n,K}}{S_K-S^*},\qquad K\in\{L,R\},
\end{equation}
the star state of the side $K$ has the density, the normal momentum and the tangential momentum
\begin{equation}\label{eq:appB-star}
\rho^*_K=\chi_K\,\rho_K,\qquad m^*_{n,K}=\rho^*_K\,S^*,\qquad m^*_{t,K}=\rho^*_K\,u_{t,K},
\end{equation}
and, for every energy-like variable $X\in\{E,\,E^{(L)}_1,\,E^{(R)}_1\}$, the value $X^*_K$ of Eq.~\eqref{eq:hllc-star}. The star state thus moves with the normal velocity $S^*$ and keeps the tangential velocity of its own side.

All components of the face flux are evaluated in the same case. The implementation tests $S_L\ge0$, $S_R\le0$ and $S^*\ge0$ in this order. In the first case, every component is the physical flux~\eqref{eq:appB-physical} of the upwind state $K=L$, and in the second case that of $K=R$. In particular, the auxiliary-energy fluxes are then $F^{E_1,(M)}=u_{n,K}\big(E^{(M)}_{1,K}+p_K\big)$. In the third case, the star state of $K=L$ is used, and otherwise that of $K=R$. In these two star cases, the mass and the normal-momentum fluxes are
\begin{equation}\label{eq:appB-starflux}
\begin{aligned}
F^{\rho}&=\rho_Ku_{n,K}+S_K\big(\rho^*_K-\rho_K\big),\\
F^{m_n}&=\rho_Ku_{n,K}^{2}+p_K+S_K\big(m^*_{n,K}-\rho_Ku_{n,K}\big),
\end{aligned}
\end{equation}
and the energy-like fluxes $F^{E}$ and $F^{E_1,(M)}$ are the star branches of $\mathcal{H}$ in Eq.~\eqref{eq:hllc-energy} with $X=E$ and $X=E^{(M)}_1$ and the same $K$. This order of the tests coincides with the case structure of Eq.~\eqref{eq:hllc-energy} whenever $S_L\le S^*\le S_R$. The energy-like fluxes differ only in the variable that is fluxed. The flux $F^{E}$ is formed with the conserved energy, and $F^{E_1,(L)}$ and $F^{E_1,(R)}$ with the two auxiliary energies.

The tangential momentum flux $F^{m_t}=F^{\rho}u_{t,K}$, with $K=L$ for $S^*\ge0$ and $K=R$ for $S^*<0$, is used in all four cases. In the star cases, it is the standard tangential momentum flux of the HLLC solver~\cite{toro1994}, because $m^*_{t,K}=\rho^*_Ku_{t,K}$.

The face terms of Eq.~\eqref{eq:fd} add to the rates of the two nodes, with $h_d$ the element size in the direction $d$,
\begin{equation}\label{eq:appB-face}
\dot\phi_L\mathrel{-}=\frac{2}{h_dw_N}\big(F^{\phi}-f^{\phi}_L\big),\qquad
\dot\phi_R\mathrel{+}=\frac{2}{h_dw_0}\big(F^{\phi}-f^{\phi}_R\big),
\end{equation}
for $\phi\in\{\rho,m_n,m_t,E\}$, where $f^{\phi}_L$ and $f^{\phi}_R$ are the physical fluxes~\eqref{eq:appB-physical} of the two nodes, and
\begin{equation}\label{eq:appB-faceE1}
\begin{aligned}
\dot E_{1,L}&\mathrel{-}=\frac{2}{h_dw_N}\Big(F^{E_1,(L)}-u_{n,L}\big(E_{1,L}+p_L\big)\Big),\\
\dot E_{1,R}&\mathrel{+}=\frac{2}{h_dw_0}\Big(F^{E_1,(R)}-u_{n,R}\big(E_{1,R}+p_R\big)\Big).
\end{aligned}
\end{equation}
Here $E_{1,L}=E^{(L)}_{1,L}$ and $E_{1,R}=E^{(R)}_{1,R}$ are the auxiliary energies of the nodes themselves. The fluxes $F^{\rho}$, $F^{m_n}$, $F^{m_t}$ and $F^{E}$ are single-valued. The two fluxes of $E_1$ differ, and Eq.~\eqref{eq:prate} turns their contributions into pressure rates.

\subsection{Viscous operators}\label{app:viscous}

The viscous terms are discretized with the BR1 method~\cite{bassi1997}. Gradients are computed with the lifted derivative
\begin{equation}\label{eq:lifted}
(\partial_ha)_i=\frac{2}{h}\Big[\sum_{j=0}^{N}D_{ij}a_j+\frac{\delta_{iN}}{w_N}\big(a^*_{K+1/2}-a_N\big)-\frac{\delta_{i0}}{w_0}\big(a^*_{K-1/2}-a_0\big)\Big],\qquad a^*=\{a\},
\end{equation}
with the mean of the two face values as the trace. Applied to the nodal stresses and to $\bm{\tau}\bm{u}-\bm{q}$, the same operator gives the discrete viscous force $\bm{f}_v$ and the discrete divergence $W$ of $\bm{\tau}\bm{u}-\bm{q}$. With these central traces, the BR1 diffusion operator admits an additional non-decaying mode on the periodic meshes considered here for $N=2$, 3 and 4. An interior penalty suppresses this mode~\cite{arnold1982}. At every interior face, the trace of the viscous flux of $a\in\{u,v,T_{\rm tr}\}$ is augmented by
\begin{equation}\label{eq:penalty}
\eta\,\{k\}\,\frac{a_R-a_L}{h},\qquad \eta=2,
\end{equation}
with $k$ the corresponding diffusion coefficient, $\tfrac43\mu$ for the normal and $\mu$ for the tangential velocity component, and $\lambda$ for the temperature. The work of the penalty stress, taken with the mean velocity of the face, is added to the energy flux.
\section{Linear stability of an advected interface with node-level and element-frozen \texorpdfstring{$\gamma^*$}{gamma*}}\label{app:stability}

We compare node-level and element-frozen $\gamma^*$ for a one-dimensional nitrogen slab advected at uniform pressure and velocity. The element-frozen coefficient produces growing modes over a broad range of advection speeds on the meshes tested. With a node-level coefficient, sustained growth occurs on coarse meshes only in a narrow interval near the gas-side sound speed. The comparison below follows this mode as the density gradient in the prescribed base state is resolved.

\textbf{Setup.} The element-frozen variant uses at all nodes of $K$ the quadrature mean
\begin{equation}\label{eq:appD-gammaK}
\gamma^*_K=\frac{\sum_{i\in K}w_i\,\gamma^*(\rho_i,p_i)}{\sum_{i\in K}w_i}
\end{equation}
in Eq.~\eqref{eq:prate}, in the auxiliary energies of the volume and face fluxes, and in the wave speeds of Eq.~\eqref{eq:hllc-speeds}. Every other part of the discretization follows the present scheme, including the carried pressure and the re-evaluation of $\gamma^*$ before every Runge--Kutta stage. The base state has temperature $T=125+25\tanh\big(10(|x|-0.5)\big)$\,K on the periodic domain $[-1,1]$\,m, uniform pressure $p_0=\SI{4}{MPa}$, and uniform velocity $u_0$. It is computed with $N=3$ on $K=32$, $64$, and $128$ elements at $\mathrm{CFL}=0.4$, without viscous terms and without interface limiting. In inviscid flow, $E$ does not enter the evolution of $(\rho,\bm{m},p)$ (Section~\ref{sec:carried}) and is omitted from the linearized map.

\textbf{Method.} After one element-crossing period $t_h=h/u_0$, the exact profile has translated by one element. Let $\mathcal{P}$ advance a state over $t_h$ with Eq.~\eqref{eq:rk} and shift it back by one element. The eigenvalues $\mu$ of the Jacobian of $\mathcal{P}$ at the base state, the Floquet multipliers, define the growth rate
\begin{equation}\label{eq:appD-sigma}
\lambda_{\rm F}=\frac{\ln\max|\mu|}{t_h}.
\end{equation}
The Jacobian is formed by finite differences through the fully discrete map. Since uniform $u$ and $p$ remain uniform for any density profile, the Jacobian is block-triangular and its $(u,p)$ block governs pressure-equilibrium stability. On coarse meshes the base profile is only an approximate fixed point of $\mathcal{P}$ because its under-resolved density gradient diffuses slightly over one period. Growth rates were therefore also measured directly from nonlinear runs initialized with random nodal pressure perturbations of amplitude $10^{-11}\,p_0$, fitting a straight line to $\ln(\max_i|p_i-p_0|)$ per period between $10^{-9}\,p_0$ and $10^{-7}\,p_0$. Where the two measures differ on under-resolved grids, the direct measurement governs.

\begin{figure}[pos=htbp]
\centering
\includegraphics[width=\textwidth]{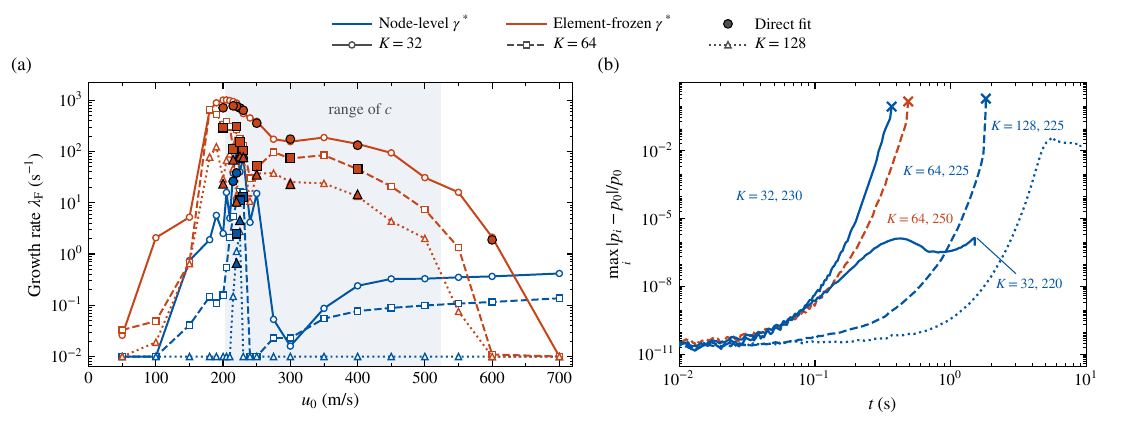}
\caption{Linear stability of the advected transcritical nitrogen slab ($N=3$, inviscid, no limiter). (a) Floquet growth rate~\eqref{eq:appD-sigma} against convective velocity $u_0$ for node-level $\gamma^*$ (blue) and element-frozen $\gamma^*$ (orange) on $K=32$, $64$, and $128$ elements (curves with open markers), alongside growth rates fitted from direct time-domain runs (filled markers). Rates below $10^{-2}$\,s$^{-1}$ are plotted at $10^{-2}$\,s$^{-1}$, and direct runs without sustained growth are omitted. The shaded band marks the physical sound-speed range of the base state (\SI{202.6}{m/s} to \SI{523.5}{m/s}). (b) Nonlinear pressure-perturbation envelopes $\max_i|p_i-p_0|/p_0$ from direct computations initialized with $10^{-11}\,p_0$ random noise, labeled by $(K,u_0)$ in m/s, with crosses marking run termination.}
\label{fig:stability}
\end{figure}

\textbf{Results.} With element-frozen $\gamma^*$, $\lambda_{\rm F}$ exceeds \SI{1}{s^{-1}} for $u_0$ between \SI{180}{m/s} and \SI{550}{m/s} on $K=64$ and between \SI{180}{m/s} and \SI{500}{m/s} on $K=128$, spanning the full frozen sound-speed band, with peak growth rates of $1012$, $651$, and \SI{124}{s^{-1}} on $K=32$, $64$, and $128$ (Fig.~\ref{fig:stability}(a)). With node-level $\gamma^*$, direct computations exhibit sustained growth only within $u_0\in[215,230]$\,m/s. This narrow band sits near the gas-side sound speed, which reaches its minimum of \SI{202.6}{m/s} at \SI{132.7}{K} and equals \SI{226.9}{m/s} at \SI{150}{K}. The interval is reported in dimensional velocity because the sound speed varies across the base state. At $u_0=\SI{225}{m/s}$, the direct growth rates drop to $73$, $11$, and \SI{4.6}{s^{-1}} on $K=32$, $64$, and $128$, compared with $706$, $154$, and \SI{80}{s^{-1}} for element-frozen $\gamma^*$. Unbounded growth terminates the $K=32$ and $K=64$ runs after $0.4$ to \SI{2}{s}, whereas on $K=128$ the perturbation saturates at $1$ to $4\,\%$ of $p_0$ (Fig.~\ref{fig:stability}(b)). The direct runs at other tested speeds show no sustained growth.

\textbf{Refinement.} The full width at half maximum of $|\mathrm{d}\rho/\mathrm{d}x|$ in the base state, \SI{0.0192}{m}, spans $0.92$, $1.84$, and $3.69$ nodes on $K=32$, $64$, and $128$ elements, and $7.38$ and $14.8$ nodes on $K=256$ and $512$ elements. On $K=256$, Floquet growth rates across eleven velocities between \SI{200}{m/s} and \SI{250}{m/s} remain below $10^{-3}$\,s$^{-1}$, and direct computations integrated for $4$ to \SI{6}{s} on $K=256$ and $512$ show zero growth. For this profile, the coarse-grid mode is no longer detectable in the direct runs once the gradient width spans about $7.4$ nodes. Lowering the CFL number to $0.2$ and $0.1$ alters the growth rates by at most $2.2\,\%$, indicating a spatial rather than temporal origin. Raising the polynomial degree at fixed total degrees of freedom or widening the HLLC wave-speed bounds does not eliminate the coarse-grid mode, which consists of two-element-wavelength acoustic oscillations concentrated in the gas-like stream.
 
\FloatBarrier
\section*{Data and code availability}

The Supplementary Material documents the boundary treatment and jet diagnostics. The solver, the scripts for the test cases and figures, and the data behind the figures will be made publicly available upon publication of this article.

\section*{Declaration of generative AI and AI-assisted technologies in the manuscript preparation process}

During the preparation of this work, the authors used large language model assistants (Anthropic Claude, OpenAI ChatGPT, and Google Gemini) to assist with \LaTeX{} typesetting, English prose editing, verification and figure-plotting scripts, and cross-checking of reported numerical values and bibliographic entries. All scientific figures were generated directly from numerical simulation and equation-of-state outputs, and no generative image model was used. After using these tools, the authors reviewed and edited the content as needed and take full responsibility for the content of the publication.
\FloatBarrier
\bibliographystyle{elsarticle-num}

\end{document}